\documentclass[10pt]{scrartcl}
    
\usepackage[utf8]{inputenc}
\usepackage[T1]{fontenc}
\usepackage[english]{babel}
\usepackage{bbold}
\usepackage{lmodern}
\usepackage{microtype}

\usepackage[symbol]{footmisc}

\newcommand{\email}[1]{\footnote{\texttt{#1}}}

\usepackage{amsmath,amssymb,amsfonts}
\usepackage{bm}
\usepackage{nicematrix}

\usepackage{graphicx}
\usepackage{hyperref}

\usepackage{geometry}
\usepackage{float}
\usepackage{xcolor}

\usepackage[format=plain,
            singlelinecheck=false,
            indention=0em,
            labelfont=bf]{caption}

\usepackage{indentfirst}
\usepackage{amsmath}
\usepackage{amssymb}
\usepackage{amsfonts}
\usepackage{amscd}
\usepackage{amsbsy}
\usepackage{amsthm}
\usepackage{latexsym}
\usepackage{graphicx,color} 
\usepackage[dvipsnames]{xcolor}
\usepackage{bbold}
\usepackage{lmodern}
\usepackage{microtype}
\usepackage[symbol]{footmisc}
\usepackage{bm}

\hypersetup{linkcolor=blue,citecolor=blue,urlcolor=blue}
\def\nn{\nonumber}       
\def\beq{\begin{eqnarray}}
\def\eeq{\end{eqnarray}}
\def\ln{\,\mbox{ln}\,}

\def\det{\,\mbox{det}\,}

\def\al{\alpha}
\def\be{\beta}

\def\ga{\gamma}
\def\de{\delta}

\def\la{\lambda}

\def\pa{\partial}

\def\si{\sigma}
\def\om{\omega}

\def\th{\theta}

\def\La{\Lambda}
\def\Si{\Sigma}

\usepackage[symbol]{footmisc} 
\usepackage{float} 
\usepackage{cite}  

\RedeclareSectionCommand[
  beforeskip=1.2em,
  afterskip=0.6em,
  font=\large\bfseries
]{section}

\RedeclareSectionCommand[
  beforeskip=1.0em,
  afterskip=0.4em,
  font=\normalsize\bfseries
]{subsection}

\RedeclareSectionCommand[
  beforeskip=0.8em,
  afterskip=0.3em,
  font=\normalsize\itshape
]{subsubsection}

\setkomafont{caption}{\small}
\setkomafont{captionlabel}{\bfseries}
\setcapwidth{0.90\textwidth}

\begin{document}

\begin{center}
    {\Large \textbf{Black-hole perturbations and stability in quadratic gravity} \\[1.2em]}
    {Radouane Gannouji$^{1, }$\email{radouane.gannouji@pucv.cl},
    Yolbeiker Rodríguez Baez$^{1, }$\email{yolbeiker.rodriguez@pucv.cl}, 
    Marcelo Rozas-Rojas$^{1,2 }$\email{marcelo.rozas@pucv.cl}\\[0.9em]}
{\small $^{1\,}$Instituto de Física, Pontificia Universidad Católica de Valparaíso Av. Brasil 2950, Valparaíso, Chile.\\
$^{2\,}$ Departamento de Física, Universidad Técnica Federico Santa María Casilla 110-V, Valparaíso, Chile.}
\end{center}

\vspace{1em}

\begin{abstract}

\noindent
We study linear perturbations of Einstein black holes in four-dimensional
quadratic gravity with both independent curvature-squared couplings and a
cosmological constant. Working directly with the higher-derivative metric
equations, we show that their characteristics coincide with the background null
cone for generic couplings. On Schwarzschild, the odd-parity quadratic action
separates into the Regge--Wheeler mode and two massive spin-$2$ ghost modes. A
positive conserved norm excludes growing odd-parity modes for $\ell\geq2$ and
$m_2^2>0$. We derive the odd-parity equations for general static, spherically
symmetric Einstein backgrounds. We compute quasinormal spectra for Schwarzschild
and Schwarzschild--AdS black holes and quasibound states for Schwarzschild. On
Schwarzschild--AdS, we find no growing odd-parity mode in the parameter ranges
studied.

The even-parity monopole sector generically propagates two modes, one of which is
a ghost. The scalaron and massive spin-$2$ equations decouple for generic
parameters. Where this diagonalization becomes singular, the system is triangular
and admits no exponentially growing monopole. The scalaron is stable for
$m_0^2>0$. On Schwarzschild, the massive spin-$2$ quasibound monopole is unstable
below the known threshold $r_{\mathrm H}m_2\simeq0.876$. On Schwarzschild--AdS, we
determine the marginal-stability curve for this monopole. At fixed $m_2^2>0$,
small black holes are unstable and large ones are stable. The critical radius
approaches $L/\sqrt{3}$ as $m_2^2\to0^+$, where $L$ is the AdS radius.

For $\ell\geq2$, the Zerilli mode decouples, while the scalaron and the three
even-parity polarizations of the massive spin-$2$ field obey four coupled wave
equations. In the eikonal limit, all radial and angular propagation speeds are
luminal, and the system admits no exponentially growing eigenmode.
\end{abstract}

\section{Introduction}
\label{Intro}

General relativity (GR) is perturbatively nonrenormalizable, and
therefore cannot be regarded as a complete quantum description of
gravity at arbitrarily high energies. The simplest local extension that
improves its ultraviolet behaviour is obtained by adding terms
quadratic in the curvature. In four spacetime dimensions, after
eliminating the Gauss--Bonnet invariant, the resulting theory
is described by the Einstein--Hilbert term supplemented by the
two independent operators $R^2$ and $R_{\mu\nu}R^{\mu\nu}$.
This theory, usually referred to as quadratic or fourth-order
gravity, is perturbatively renormalizable \cite{Stelle:1976gc}. Its
improved ultraviolet behaviour comes, however, with an important
cost: in addition to the massless graviton, the theory propagates a
massive scalar mode and a massive spin-$2$ mode with a
wrong-sign kinetic term.

The contribution of the ghost makes the Newtonian potential free
of singularity at $r=0$ \cite{Stelle:1977ry}. On the other hand, the
presence of this ghost is a fundamental difficulty if quadratic
gravity is interpreted as a fundamental quantum theory. The same
is true even for the semiclassical theory, that is for a quantum
theory of matter fields on a classical curved background. The
renormalizability of such a theory requires the same four-derivative
terms in the vacuum sector, and this may lead to instabilities of
classical solutions \cite{Woodard:2006nt,Woodard:2015zca}. One possible way out is
to postulate that the higher-derivative terms should be treated as
small perturbations, such that the ``zero-order'' gravitational
action consists of the Einstein-Hilbert term
\cite{Simon:1990ic,Parker:1993dk}. The disadvantages of this simplified
effective approach include its \textit{ad hoc} origin and also
the existing ambiguities, as discussed, for instance, in Ref. \cite{Buchbinder:2021wzv}.

A particularly important feature of quadratic gravity is that Einstein
geometries remain exact solutions of the modified field equations
\cite{Frolov:2009qu}. Thus, Schwarzschild, Schwarzschild--de Sitter
and Schwarzschild--anti-de Sitter (SAdS) black holes continue to
exist in the theory. In addition, quadratic gravity admits
non-Schwarzschild static black-hole solutions, whose existence
was established numerically in
Refs.~\cite{Lu:2015cqa,Lu:2015psa,Kokkotas:2017zwt}. The
Schwarzschild solution is therefore not the only asymptotically flat
black-hole geometry of the theory, even though it remains an exact
solution for arbitrary values of the quadratic couplings. The study
of its stability is consequently not only a perturbative question: it
is also related to the structure of the different black-hole branches
admitted by the theory.

Let us briefly describe the previous works on the stability in the
gravity theory with higher derivatives.
The stability of the Schwarzschild solution in fourth-order gravity
was first investigated in detail
in Ref.~\cite{Whitt:1985ki}. In that analysis, the theory was
characterized in terms of the additional massive scalar and massive
spin-$2$ excitations, and Schwarzschild was found to be classically
stable when both additional modes are non-tachyonic. The problem
was later revisited after the discovery that a massive spin-$2$ field
on a Schwarzschild background possesses an unstable spherically
symmetric mode. In Ref.~\cite{Babichev:2013una,Brito:2013wya}, this instability was
identified for massive spin-$2$ perturbations and interpreted as the
four-dimensional counterpart of the Gregory--Laflamme instability.
Its realization in fourth-order gravity was subsequently emphasized
in Ref.~\cite{Myung:2013doa}, where the Schwarzschild solution
was shown to be unstable below a critical value of the mass of the
additional spin-$2$ mode. The same instability is closely related
to the bifurcation between the Schwarzschild and non-Schwarzschild
branches. More recently, the stability of both spherically symmetric
branches was studied in Ref.~\cite{Held:2022abx}, showing that the
long-wavelength instability occurs below the critical horizon radius
at which the two branches meet.

Most of the listed stability studies concern the spherically symmetric
sector, where the instability can be observed in an equation for the
massive spin-$2$ monopole mode. The nonspherical perturbation
problem is considerably richer. Already in the odd-parity sector, the
perturbations contain the usual massless Regge--Wheeler mode together
with additional degrees of freedom associated with the massive
spin-$2$ field. In the even-parity sector, the general theory contains
the massless graviton, the spin-0 mode (scalaron) and three
polarizations of the
massive spin-$2$ field, which form a coupled system for generic
multipole number. Metric perturbations of Schwarzschild black holes
were recently studied directly from the second-order perturbed action
in quadratic Weyl gravity \cite{DeFelice:2023kpl}. The odd-parity
sector was found to contain three propagating modes, at least one of
which is a ghost, whereas the even-parity sector contains four
propagating modes and develops high-frequency Laplacian instabilities
in the Weyl-dominated regime. The analysis is restricted to
Einstein--Weyl theory and to the WKB regime relevant to propagation
speeds and short-wavelength instabilities.
A complementary analysis was performed in
Ref.~\cite{Antoniou:2024jku}, where axial perturbations of
Schwarzschild and non-Schwarzschild black holes in Einstein--Weyl
gravity were studied using an auxiliary-field representation. That
work determined the axial quasinormal-mode (QNM) spectrum and
showed that, in addition to the general-relativistic modes,
Schwarzschild black holes possess new quasinormal frequencies
associated with the massive spin-$2$ field. No axial instability
was found in the region investigated there.

The purpose of the present work is to develop the perturbation
theory and stability analysis in the original metric
formulation of general four-dimensional quadratic gravity. We retain
both independent quadratic couplings and allow for a cosmological
constant. This consideration is important for two reasons. First, the
original higher-derivative formulation makes the ghost content of
the metric perturbations explicit without relying on the introduction
of an auxiliary massive spin-$2$ tensor. Second, away from the
Einstein--Weyl case the scalar mode is present together with the
massive spin-$2$ mode, and the structure of the even-parity
perturbations must be derived in the full theory before one can
identify which parts of the known stability results remain generic.
A further objective is to derive a closed equation-level formulation
of the even-parity sector for $\ell\geq2$ and to clarify how the
additional curvature modes are separated from the ordinary massless
Zerilli sector.

The paper is organized as follows. Sec.~\ref{sec2} contains a brief
list of the results, to assist the reader in the rest of the manuscript.
In Sec.~\ref{sec3} we introduce the theory, describe the
Einstein black-hole backgrounds and the field content of quadratic
gravity. In Sec.~\ref{sec4} we discuss the auxiliary-field
representation and the domain in which it is equivalent to the
original formulation. In Sec.~\ref{sec5} we analyze the
characteristics of the linearized equations. Section~\ref{sec6} is
devoted to odd-parity perturbations, both at the level of the
quadratic action and of the field equations. In Sec.~\ref{sec7}
we study even-parity perturbations, including the monopole sector
and the derivation of the $\ell\geq2$ coupled system. The numerical
stability analysis of Schwarzschild and SAdS black holes is
presented in Sec.~\ref{sec8}. Although the perturbation equations also apply to Schwarzschild–de Sitter backgrounds, we restrict the spectral analysis to Schwarzschild and SAdS. The de Sitter problem requires a separate analysis with ingoing conditions at the black-hole horizon and outgoing conditions at the cosmological horizon. Technical expressions and relations
between the different perturbation formulations are collected in
the appendices. Finally, in Sec.~\ref{sec9} we draw our conclusions
and discuss possible further developments.

Throughout this paper, we use the metric signature $(-,+,+,+)$
and follow the convention where the Riemann tensor
is defined by
\begin{align}
(\nabla_\mu\nabla_\nu-\nabla_\nu\nabla_\mu)v_\rho
=R_{\mu\nu\rho}{}^\sigma v_\sigma
\end{align}
for any covector $v_\rho$. The Ricci tensor and Ricci scalar
are defined as
\begin{align}
R_{\mu\nu}=R_{\mu\rho\nu}{}^\rho,
\qquad
R=g^{\mu\nu}R_{\mu\nu}.
\end{align}

\section{The brief survey of the main results}
\label{sec2}

In the first sections of our paper, we study the characteristic
structure of the linearized  equations around generic Einstein
backgrounds. By introducing a tensorial perturbation variable built
from the perturbed Ricci tensor, we show that, independent of the
values of the couplings, the characteristic hypersurfaces coincide
with the null cone of the background metric.
Thus, although the theory has higher derivatives and contains a
ghost degree of freedom, its linearized characteristic hypersurfaces
coincide with the null cone of the background metric. This conclusion
is independent of the sign of the lower-derivative mass terms and
therefore does not exclude tachyonic instabilities.

We then analyze the odd-parity perturbations. For the Schwarzschild
background, we expand the original quadratic-gravity action to second
order in the metric perturbations and reduce it to a system of
propagating fields. This calculation displays directly, within the
metric formulation, the decoupled Regge--Wheeler mode and the two
coupled odd-parity modes belonging to the massive spin-$2$ sector,
with their ghost kinetic sign. We also derive the equations
for the odd-parity perturbations for a general static
spherically symmetric Einstein background. In the specific
Schwarzschild case, we
compute the QNM and quasibound-state (QBS) spectra, while for
SAdS we determine the vector-sector QNM spectrum and follow the
massive branches in the limit in which the spin-$2$ mass vanishes.

The even-parity sector is investigated separately. For the spherical
mode $\ell=0$, we derive the quadratic action in terms of
gauge-invariant metric variables and determine the number and
nature of the propagating degrees of freedom for generic couplings
and for special choices of the couplings. At the level of the field
equations, the monopole system can generically be separated into
a scalaron and the spin-$2$ mode with the mass $m_2$.
Assuming
$m_0^2>0$, the scalaron potential is positive for Schwarzschild
and SAdS backgrounds and does not generate an instability. The
nontrivial stability problem is therefore governed by the massive
spin-$2$ monopole mode. For Schwarzschild spacetime, we recover the known unstable
quasibound-state branch and its critical threshold,
\beq
r_{\mathrm H}m_2 \simeq 0.876,
\label{threshold}
\eeq
where $r_{\mathrm H}$ is the event-horizon radius and $m_2$
is the massive spin-$2$ mass parameter defined in Eq.~\eqref{eq:def-m2}.
This threshold agrees with the massive spin-$2$ instability found in Refs.~\cite{Brito:2013wya,Myung:2013doa}. For
SAdS spacetime, the massive spin-$2$ monopole
sector was previously studied in the Einstein--Weyl theory in
Ref.~\cite{Myung:2013bow}, and its relation with thermodynamic
instability was discussed in Ref.~\cite{Myung:2013uka}. Here we
obtain the marginal stability curve in the general quadratic theory.
In the limit $m_2^2\rightarrow0^{+}$, its endpoint is obtained
analytically and occurs at ($\ga$ is defined in (\ref{actionHD}))
\beq
r_{\mathrm H}=\sqrt{-\frac{\gamma}{\Lambda}}
= \frac{L}{\sqrt{3}},
\label{limit}
\eeq
where $\gamma=(16\pi G)^{-1}$ is the coefficient of the
Einstein--Hilbert term and $L$ is the AdS radius. For finite $m_2^2$, the curve is
determined numerically. This endpoint agrees with the limiting value
suggested by the AdS black-string instability studied in \cite{Hirayama:2001bi}, while the finite-mass curve shows
that the dynamical instability occupies only a subregion of the
thermodynamically unstable small-black-hole branch.

Finally, we extend the analysis to even-parity perturbations with
$\ell\geq2$. In addition to the usual Zerilli mode, this sector
contains the scalaron and the three even-parity polarizations of
the massive spin-$2$ field. We derive a closed system of four
coupled wave equations governing these additional degrees of
freedom and bring it locally to a canonical matrix wave equation
with a standard principal part. In the variables used here, the scalaron and the three even-parity polarizations of the massive spin-2 field satisfy a coupled system.

\section{Background theory and field content}
\label{sec3}

Quadratic gravity \cite{Stelle:1976gc} incorporates the leading
local curvature-squared corrections to the Einstein--Hilbert action
\begin{align}
S =  \int d^4x \sqrt{-g} \left( \gamma R
- 2 \Lambda - \alpha R_{\mu\nu}R^{\mu\nu}+ \beta R^2
+ \delta R_{\mu\nu\rho\sigma}R^{\mu\nu\rho\sigma}\right)
\label{actionHD}
\end{align}
Since the Gauss-Bonnet combination
$R^2 - 4 R_{\mu \nu} R^{\mu \nu}
+ R_{\mu \nu \rho \sigma} R^{\mu \nu \rho \sigma}$ is a topological
invariant in four dimensions, one of the quadratic curvature terms in
the action can be eliminated. As a result, the action can be rewritten
as (where the coefficients $\alpha$ and $\beta$ have been redefined)
\begin{align}
\label{Stelle_action}
S= \int d^4x \sqrt{-g} \left( \gamma R - 2 \Lambda
- \alpha R_{\mu\nu}R^{\mu\nu}+ \beta R^2\right)
\end{align}
From Eq.~\eqref{Stelle_action}, we derive the equations of motion
\begin{align}
 \begin{split}
 \label{EOM}
 \mathcal{E}_{\mu\nu}
 &\equiv \gamma\Bigl( R_{\mu\nu} -\frac{1}{2} R g_{\mu\nu} \Bigr)
 + \Lambda g_{\mu\nu}+ 2\beta R \Bigl(R_{\mu\nu}
 -\frac{1}{4} R g_{\mu\nu}\Bigr)
 - \alpha \Box \Bigl(R_{\mu\nu}-\frac{1}{2} R g_{\mu\nu} \Bigr)
 \\
 &
 + (2\beta - \alpha)
 \big(g_{\mu\nu} \Box - \nabla_\mu\nabla_\nu \big) R
 - 2\alpha \Bigl( R_{\mu\rho\nu\sigma}
 -\frac{1}{4} g_{\mu\nu} R_{\rho\sigma}\Bigr) R^{\rho\sigma}=0,
\end{split}
\end{align}
Taking the trace of Eq.~\eqref{EOM}, we obtain
\begin{align}
\label{EOM_R}
2(3 \beta - \alpha)\Box R- \gamma  R + 4\Lambda=0
\end{align}
Due to the presence of higher-derivative terms, additional degrees
of freedom (dof) propagate on top of the background solution. In
general, there are eight dof: two from the massless graviton, five
from a massive spin-$2$ mode introduced by the
$R_{\mu \nu} R^{\mu \nu}$ term, and one additional spin-$0$
mode arising from the $R^2$ term -- often referred to as the
scalaron, particularly in $f(R)$ theories. Using the Regge-Wheeler
\cite{Regge:1957td} and Zerilli \cite{Zerilli:1970se} decomposition
of perturbations, and after gauge fixing, these eight dof are found
to split into three dof in the vector (odd-parity or axial) sector and
five dof in the scalar (even-parity or polar) sector. From the
massive spin-$2$ mode in higher-derivative gravity, a ghost
inevitably appears, indicating a fundamental issue with unitarity
at the quantum level. However, in this work, we treat quadratic
gravity as a classical higher-derivative theory and focus on the
linear stability of its Einstein black-hole solutions. The quantum
unitarity problem associated with the massive spin-$2$ ghost is
logically distinct from the question of whether a given background
admits exponentially growing classical perturbations. Our main
objective is therefore to identify the propagating degrees of freedom
and determine whether they generate classical instabilities of the
background solutions.

Equation \eqref{EOM} admits the same spherically symmetric solutions
as GR, namely the Schwarzschild solution for $\Lambda=0$ and
 Schwarzschild-dS/AdS solutions for $\Lambda \neq 0$. We shall
 name these solutions as ``standard backgrounds''. 
These backgrounds have the line element
\begin{align}
ds^2=-A(r)\,dt^2+\frac{dr^2}{A(r)}+r^2d\Omega^2,
\qquad
A(r)=1-\frac{r_s}{r}-\frac{\Lambda r^2}{3\gamma},
\end{align}
where $d\Omega^2$ is the metric on the unit two-sphere,
$r_s$ is a constant mass parameter, and
$\gamma=(16\pi G)^{-1}$. The event-horizon radius
$r_{\mathrm H}$ is determined by $A(r_{\mathrm H})=0$, giving
\begin{align}
r_s=r_{\mathrm H}
\left(1-\frac{\Lambda r_{\mathrm H}^2}{3\gamma}\right).
\end{align}
For Schwarzschild spacetime, $\Lambda=0$ and
$r_s=r_{\mathrm H}=2GM$, where $M$ is the ADM mass.
For Schwarzschild--AdS, defining the AdS radius by
$L^2=-3\gamma/\Lambda$, we instead have
$r_s=r_{\mathrm H}(1+r_{\mathrm H}^2/L^2)$.
There is also
 another branch of solutions, derived in
 \cite{Lu:2015cqa,Lu:2015psa,Kokkotas:2017zwt}, which does not
exist in GR. In this paper, our main interest is the stability properties
of the standard backgrounds in the presence of the additional
higher-derivative operators in  \ref{EOM}, rather than studying new
solutions. For this reason, we will focus exclusively on the solutions
 already known from GR.

\section{On the equivalence of the theory with auxiliary fields}
\label{sec4}

The higher-derivative theory can be usually mapped onto
an equivalent model with auxiliary fields which is usually easier to
study. The detailed discussion of this approach applied to black
holes can be found in \cite{SebaBF}. We show here the equivalence
and when it can be used. Starting from the action
\eqref{Stelle_action} we first introduce the Weyl curvature which
is conformally invariant for later calculations.
\begin{align}
S = \int d^4x \sqrt{-g} \left( \ga R - 2 \La - \frac{\al}{2}
C_{\mu\nu\rho\sigma}C^{\mu\nu\rho\sigma}
+ \frac{\gamma}{6m_0^2} R^2\right)\,,
\qquad
m_0^2 = \frac{\gamma}{2(3\beta-\alpha)}
\label{actiongamma}
\end{align}
Introducing a scalar field $\phi$, this action is equivalent to
\begin{align}
S = \int d^4x \sqrt{-g} \left[ \gamma
\Bigl(1+\frac{\phi}{3m_0^2}\Bigr) R
- \frac{\gamma}{6m_0^2}\phi^2 - 2 \Lambda
- \frac{\al}{2} C_{\mu\nu\rho\sigma}C^{\mu\nu\rho\sigma}
\right]
\end{align}
We now perform a conformal transformation \cite{Dabrowski:2008kx}
\begin{align}
g_{\mu\nu}\rightarrow \tilde{g}_{\mu\nu}
=2\gamma\Bigl(1+\frac{\phi}{3m_0^2}\Bigr)g_{\mu\nu}
\label{conftrans}
\end{align}
to obtain
\begin{align}
\label{eq:stelle2}
S = \int d^4x \sqrt{-\tilde{g}} \left[ \frac{\tilde{R}}{2}
- \frac{1}{2}\tilde{g}^{\mu\nu}\partial_\mu\psi\partial_\nu\psi
- V(\psi)
- \frac{\al}{2} \tilde{C}_{\mu\nu\rho\si}\tilde{C}^{\mu\nu\rho\si}
\right]\,,
\end{align}
with
\begin{align}
V(\psi)
\,=\, \frac{3\ga m_0^2}{2}
\Big(\frac{1}{2\ga}
- e^{- \frac{2\psi}{\sqrt{6}}}\Big)^2
\,+\,2\Lambda e^{-\frac{4\psi}{\sqrt{6}}}\,,
\end{align}
where we redefined the scalar field
\begin{align}
\psi \,=\, \sqrt{\frac{3}{2}}\,\,\ln\Big[2 \gamma
\Bigl(1+\frac{\phi}{3m_0^2}\Bigr)\Big]
\label{redefscal}
\end{align}
Assuming $\ga > 0$ and $m_0^2>0$, the actions \eqref{Stelle_action} and
\eqref{eq:stelle2} are equivalent if
the curvature scalar fulfils the condition
\begin{align}
R > - \,3m_0^2 .
\label{restri}
\end{align}
In theories with a SAdS background, where
$R=4\Lambda/\gamma$ with $\Lambda=-3\gamma/L^2$ and
$L$ the AdS radius, the condition translates into
\begin{align}
L > \frac{2}{m_0}\,.
\end{align}
We note also that only for $R>-3\,m_0^2$ (assuming $\gamma>0$) the
potential $V(\psi)$ has a minimum. When this condition is violated,
the potential is always increasing with $\psi$.

Replacing $C_{\mu\nu\rho\sigma}C^{\mu\nu\rho\sigma}$ by
$2\big(R_{\mu\nu}R^{\mu\nu} - \frac13 R^2\big)$ and introducing
the auxiliary field $f_{\mu\nu}$ requires no further
discussion. The resulting action \eqref{eq:stelle2} is equivalent to
\begin{align}
S = \int d^4x \sqrt{-\tilde{g}} \left[ \frac{\tilde{R}}{2}
- \frac{1}{2}\tilde{g}^{\mu\nu}\partial_\mu\psi\partial_\nu\psi
- V(\psi) + f^{\mu\nu}G_{\mu\nu}
+\frac{1}{4\alpha}\Bigl(f^{\mu\nu}f_{\mu\nu}
-f^2\Bigr)\right]\,.
\end{align}

There are relevant details worth mentioning.  The conformal
transformation (\ref{conftrans}) requires the conformal factor to be
positive. Using the auxiliary-field equation
$\phi = R$, and assuming $\ga >0$, this gives the restriction
(\ref{restri}). At the marginal value $R = - 3m_0^2$, the conformally
transformed metric becomes degenerate with the scalar redefinition
(\ref{redefscal}) singular. This means that the Einstein-frame
representation does not provide  a globally equivalent description
of the full configuration space of the original higher-derivative
theory. This restriction provides a strong motivation to work
directly with the original action \eqref{Stelle_action}.

\section{Characteristics}
\label{sec5}

Characteristics are geometric objects determined by the principal
part of a partial differential equation. They identify which
hypersurfaces can serve as Cauchy surfaces and determine the
propagation of wavefronts. A hypersurface $\Sigma$ is said to be
characteristic if, when initial data are prescribed on $\Sigma$, the
principal symbol fails to determine uniquely the highest-order
derivatives.
Characteristics can be analyzed using several equivalent methods.
In what follows we employ the Hadamard discontinuity (jump) method \cite{Hadamard:1923,CourantHilbert,Choquet-Bruhat:2009xil}, although
an equivalent WKB or eikonal analysis could also be performed.

Let us consider linear perturbations about an Einstein
background $g_{\mu\nu}= \bar g_{\mu\nu} + h_{\mu\nu}$,
with the background metric satisfying the condition
\begin{align}
\bar R_{\mu\nu}=\frac{\Lambda}{\gamma}\,\bar g_{\mu\nu}\,,
\end{align}
and introduce the variable
\begin{align}
\label{def:Hmunu}
H_{\mu\nu}
= \delta R_{\mu\nu}
-\frac{1}{6}\,\bar g_{\mu\nu}\,\delta R
-\frac{\Lambda}{\gamma}\,h_{\mu\nu}\,.
\end{align}
Here and below, an overbar denotes background quantities or objects
constructed
from the background metric. Other authors often work with different
combinations, such as $\delta G_{\mu\nu}$ and $\delta R$
\cite{Bueno:2016ypa,Myung:2013bow}. Our choice corresponds to a
shifted version of the Schouten tensor and has the advantage that the
equations can be written solely in terms of $H_{\mu\nu}$ for generic
couplings of the theory.
We note that  the highest-order derivatives are of the second order
for $H_{\mu\nu}$, that corresponds to the fourth derivatives for
the metric.

Linearizing $\mathcal{E}_{\mu\nu}$ in Eq. \eqref{EOM}, we obtain
\begin{align}
\label{eq:Hp}
\delta\mathcal{E}_{\mu\nu}
&=
\Bigl(
\gamma
+ \frac{8\beta\Lambda}{\gamma}
- \frac{2\alpha\Lambda}{\gamma}
- \alpha\bar\square \Bigr) H_{\mu\nu}
+ (2\beta-\alpha)
\Bigl( \bar g_{\mu\nu}\bar\Box
-\bar \nabla_{\mu\nu} \Bigr)\delta R
\nonumber
\\
&\quad
-\,2\al \bar R_{\mu}{}^{\rho}{}_{\nu}{}^{\sigma} H_{\rho\sigma}
+ \frac{\alpha}{3}\,\bar g_{\mu\nu}\bar\Box\, \delta R
-\frac{1}{3}\,\bar g_{\mu\nu}\,\delta R
\Big(\ga + \frac{2\be-\al}{\ga}\,\La \Big).
\end{align}

Using the Bianchi identity, after a small algebra, we arrive at
\begin{align}
\label{eq:HR}
\bar\nabla^\rho H_{\rho\sigma}
=\frac{1}{3}\,\bar\nabla_\sigma\delta R,
\end{align}
which implies
\begin{align}
\label{eq:boxRp}
\bar\Box\delta R
&=
3\,\bar\nabla^{\rho\sigma} H_{\rho\sigma},
\\
\bar\nabla_{\mu\nu}\delta R
&=
3\,\bar\nabla_{(\mu} \bar\nabla^\rho H_{\nu) \rho}.
\end{align}

From the trace equation \eqref{EOM_R}, we further obtain
\begin{align}
\label{eq:deltaRp}
\delta R
=
\frac{6}{\gamma}\,(3\beta-\alpha)\,
\bar\nabla^{\rho\sigma} H_{\rho\sigma}.
\end{align}

Substituting \eqref{eq:boxRp} and \eqref{eq:deltaRp} into \eqref{eq:Hp}, we arrive at
\begin{align}
\label{eq:pertH}
\delta\mathcal{E}_{\mu\nu}
&
= \Bigl(
\gamma
+ \frac{8\beta\Lambda}{\gamma}
-\frac{2\alpha\Lambda}{\gamma}
-\alpha\bar\Box
\Bigr) H_{\mu\nu}
-2\alpha\,\bar R_{\mu}{}^{\rho}{}_{\nu}{}^{\sigma} H_{\rho\sigma}
\nonumber
\\
&\quad
- \frac{2\Lambda}{\gamma^2}\,(3\beta-\alpha)(2\beta-\alpha)
\bar g_{\mu\nu}\,\bar\nabla^{\rho\sigma} H_{\rho\sigma}
-3(2\beta-\alpha)\,
\bar\nabla_{(\mu} \bar\nabla^\rho H_{\nu)\rho}.
\end{align}

This can be written compactly as
\beq
\delta\mathcal{E}_{\mu\nu}
&=&
\alpha \Big(\Delta_L + m_2^2-\frac{2\Lambda}{\gamma}\Big)H_{\mu\nu}
- \frac{2\Lambda}{\gamma^2}\,
(3\beta-\alpha)(2\beta-\alpha)
\bar g_{\mu\nu}\,\bar\nabla^{\rho\sigma} H_{\rho\sigma}
-\,\,3(2\beta-\alpha)\,
\bar\nabla_{(\mu} \bar\nabla^\rho H_{\nu)\rho},
\label{compeq}
\eeq
where the Lichnerowicz operator is defined as
\begin{align}
\Delta_L H_{\mu\nu}
=
-\bar\Box H_{\mu\nu}
-2\bar R_{\mu\rho\nu\sigma} H^{\rho\sigma}
+\bar R_{\mu\rho} H^\rho{}_\nu
+\bar R_{\nu\rho} H^\rho{}_\mu.
\end{align}

In the Einstein-Weyl case,
$\alpha=3\beta$, Eq.~\eqref{eq:deltaRp} gives $\delta R=0$,
and the equations reduce to
\begin{align}
\label{eq:charWeyk}
\delta\mathcal{E}_{\mu\nu}
\,=\,
\alpha \Big(
\Delta_L + m_2^2 - \frac{2\Lambda}{\gamma}\Big) H_{\mu\nu},
\end{align}
which is a wave equation for a massive spin-$2$ field, with the
effective mass parameter
\cite{Tekin:2016vli}
\begin{align}
m_2^2
& =
\frac{\gamma}{\alpha}
- \frac{2\Lambda}{\gamma}\Bigl(1 - \frac{4\beta}{\alpha}\Bigr)\,.
\label{eq:def-m2}
\end{align}
Eq.~(\ref{eq:charWeyk}) has the standard wave part
$\alpha\bar\Box H_{\mu\nu}$, hence its characteristics coincide
with the null cone of the background metric. This conclusion
differs from the negative or complex squared propagation speeds
obtained from the even-parity WKB reduction of
Ref.~\cite{DeFelice:2023kpl}.

Let us describe the characteristic structure. Let $\Sigma$ be a
wavefront with normal covector $k_\mu$. We assume that
$H_{\mu\nu}$ and $\delta R$ are continuous across $\Sigma$,
while their first derivatives may be discontinuous.
It is useful to introduce a notation for the jump of a function $X$
across the wavefront,
\beq
\left[ X \right]\,=\, \left[ X \right]_\Sigma
\,=\, X\Big|_{\Sigma^{+}} - X\Big|_{\Sigma^{-}}\,.
\label{jump}
\eeq
The corresponding quantity for $H_{\mu\nu}$ can be denoted
as follows,
\begin{align}
\left[\bar\nabla_\lambda H_{\mu\nu}\right]
= k_\lambda a_{\mu\nu},
\qquad
\left[\bar\nabla_\lambda \delta R\right]
= k_\lambda r \,.
\end{align}
This means,  although $H_{\mu\nu}$ itself is continuous across
$\Si$, its first derivatives  can have a discontinuity. Since all
tangential derivatives of a continuous field agree on the two sides,
the discontinuity in its gradient must point in the direction normal
to $\Si$. Thus, $a_{\mu\nu}$ is the tensor amplitude of the
discontinuity. In the second equation, $r$ is the scalar jump
amplitude.

From \eqref{eq:HR}, we obtain
\begin{align}
\label{eq:charac1}
k^\rho a_{\rho\sigma}
= \frac{1}{3}\,k_\sigma r,
\end{align}
which implies
\begin{align}
\label{eq:charac2}
k^\rho k^\sigma a_{\rho\sigma} = \frac{1}{3}\,k^2 r,
\qquad
k^2\equiv\bar g^{\mu\nu}k_\mu k_\nu.
\end{align}
Thus, the principal part of \eqref{eq:pertH} can be cast in the form
\begin{align}
- \alpha\bar\Box H_{\mu\nu}
- 3(2\beta-\alpha)\bar\nabla_{(\mu} \bar\nabla^\rho H_{\nu)\rho}
- \frac{2\Lambda}{\gamma^2}\,(3\beta-\alpha)(2\beta-\alpha)\,
\bar g_{\mu\nu}\,\bar\nabla^{\rho\sigma} H_{\rho\sigma}.
\end{align}
Taking the discontinuity of the principal part yields
\beq
\label{eq:charac3}
&&
\alpha k^2 a_{\mu\nu}
+3(2\beta-\alpha)k_{(\mu} k^\rho a_{\nu) \rho}
+2C\,\bar g_{\mu\nu} k^\rho k^\sigma a_{\rho\sigma}
=0,
\qquad
C = \frac{\Lambda}{\gamma^2}\,(3\beta-\alpha)(2\beta-\alpha)\,.
\eeq
Using \eqref{eq:charac1} and \eqref{eq:charac2}, this reduces to
\begin{align}
\label{eq:charr}
\alpha k^2 a_{\mu\nu}
+(2\beta-\alpha)k_\mu k_\nu r
+\frac{2C}{3}\,\bar g_{\mu\nu}k^2 r
=0.
\end{align}

Contracting with $k^\mu k^\nu$ gives
\begin{align}
\frac{2}{3}\,(3\beta-\alpha+C)\,(k^2)^2\,r
=0.
\end{align}

For generic couplings with $\alpha\neq0$ and $3\beta-\alpha+C\neq0$,
assuming $k^2\neq0$ implies $r=0$, which together with
\eqref{eq:charac1} gives $k^\mu a_{\mu\nu}=0$. Equation
\eqref{eq:charac3} then reduces to $\alpha k^2 a_{\mu\nu}=0$,
so $a_{\mu\nu}=0$. Therefore, no nontrivial derivative jump exists
when $k^2\neq0$, and $\Sigma$ is not characteristic. Nontrivial
wavefronts require
\begin{align}
k^2=0.
\end{align}
Thus, the characteristics coincide with the null cone of the
background metric: no superluminal propagation arises at the
linear level.

The special case $\alpha=0$ is trivial, corresponding to the
Starobinsky model. A second nontrivial case occurs when
\begin{align}
(3\beta-\alpha)\Big(1 \,+\, \frac{2\beta-\alpha}{\ga^2}\,\Lambda
\Big)=0.
\end{align}
The first branch $3\beta-\alpha=0$ corresponds to Einstein-Weyl
gravity and has already been discussed. In the second branch,
\begin{align}
1+(2\beta-\alpha)\frac{\Lambda}{\gamma^2}=0,
\end{align}
the scalar trace equation \eqref{EOM_R} gives
\begin{align}
2(3\beta-\alpha)k^2 r=0.
\end{align}
Since $3\beta-\alpha\neq0$, nontrivial $r$ again requires $k^2=0$.
The full system therefore still propagates on the background null
cone. What changes in this branch is that the $H_{\mu\nu}$ system
alone loses one principal constraint, so longitudinal characteristic
information cannot be inferred from the $H$-equation alone and
the trace equation must be kept explicitly.

The analysis above governs the additional curvature modes. The
ordinary massless Einstein branch satisfies the linearized Einstein
equations, which imply
\begin{align}
\delta R=0,
\qquad
\delta R_{\mu\nu}
= \frac{\Lambda}{\gamma}\,h_{\mu\nu},
\end{align}
and therefore
\begin{align}
H_{\mu\nu}=0.
\label{Zeril}
\end{align}
After the usual gauge fixing, these massless perturbations also
propagate on the null cone of the background metric. Hence the
complete linearized theory has no characteristic cone distinct
from that of the background geometry.

\section{Vector perturbations}
\label{sec6}

We consider linear metric perturbations
$g_{\mu\nu}=\bar g_{\mu\nu}+h_{\mu\nu}$ of a static, spherically
symmetric background. On $S^2$, there is no independent
transverse-traceless tensor-harmonic sector. Metric perturbations
are therefore decomposed into scalar-type (even-parity) and
vector-type (odd-parity) sectors. In this section, we focus on the vector sector. For generic
couplings and $\ell\geq2$, this sector propagates one massless
gravitational mode and two polarizations of the massive spin-$2$
field. We follow the notation of Ref.~\cite{Gannouji:2025ynu}, which provides
the detailed harmonic decomposition.

\subsection{Action-level analysis}
\label{sec61}

As a starting point, we decompose the perturbation using vector
spherical harmonics, adopting the Regge-Wheeler gauge
\cite{Regge:1957td}. In summary, we have two vector perturbations
\begin{align}
h_{0i} &=\sum_{\ell m}h_{\ell m}^{(0)}(t,r)E_{ij}\partial^j
Y_\ell^{m}\,,\qquad 
h_{1i} =\sum_{\ell m}h_{\ell m}^{(1)}(t,r)E_{ij}\pa^jY_\ell^{m}\,,
\label{eq:pertV2}
\end{align}
where $E_{ij}=\sqrt{\det \gamma}~ \epsilon_{ij}$, $\gamma_{ij}$ is
the two-dimensional metric on the sphere, $\epsilon_{ij}$ is the
Levi-Civita symbol with $\epsilon_{23}=1$, and
$Y_\ell^{m} =Y_\ell^{m} (\theta,\varphi)$ are usual spherical
functions. We can assume without loss of generality that $m=0$ due
to the spherical symmetry of the background. For simplicity, we
denote $h_{\ell m}^{(0)}$ by $h_0$ and $h_{\ell m}^{(1)}$ by $h_1$.

In this first part, we take Schwarzschild as the background solution,
and thus work with $\Lambda = 0$. By expanding the action
\eqref{Stelle_action} to second order in perturbations around the
Schwarzschild background and integrating over the sphere
$(\theta,\varphi)$, we obtain
\begin{align}
\label{Stelle_2ord}
S^{(2)}_{odd}=\frac{\ell(\ell+1)}{2 \ell +1}
\int  \mathrm{d}t\,\mathrm{d}r\,\,\mathcal{L}^{(2)}_{\text{odd}}\,,
\end{align}
where the second-order Lagrangian density of the perturbations
is given by
\begin{align}
\label{L1}
\mathcal{L}^{(2)}_{odd}
=  a_1 F_0^2+a_2 F_1^2+a_3 F_2^2+a_4 h_0^2+a_5 h_1^2+ a_6 q^2,
\end{align}
with all coefficients $(a_1,a_2,a_3,a_4,a_5,a_6)$ specified in
Appendix~\ref{Appendix-vectorial}. The variable $q$ is the
master function appearing in the Regge-Wheeler equation for GR,
\beq
q \, \equiv \,
 - \, h^{\prime}_0 \,+\, \frac{2 h_0}{r}\,+\, \dot{h}_1\,,
\label{eq:q}
\eeq
while $F_0$, $F_1$, and $F_2$ are defined as
\begin{align}
F_0&\equiv \frac{(\lambda -2) h_0}{2 r^2}
- \left(\frac{r_s}{2 r}-\frac{1}{2}\right)
q^{\prime}-\left(\frac{r_s}{r^2}-\frac{1}{r}\right) q\,,
\nn
\\
F_1&\equiv \frac{(\lambda -2) h_1}{2 r^2}
+ \frac{r\dot{ q}}{2 \left(r-r_s\right)}\,,
\nn
\\
\label{eq:F3}
F_2&\equiv \frac{r_s
\left(r_s-r\right) h_1}{2 r^2 \left(r-r_s\right)}
- \frac{\left(r-r_s\right) h_1^{\prime}}{2 r}
+\frac{r \dot{h}_0}{2 \left(r-r_s\right)}\,,
\end{align}
with $\lambda \equiv \ell(\ell+1)$. Note that the functions
$(F_0,F_1,F_2)$ are related to components of the Ricci tensor
at first order
\begin{align}
\delta R_{03} &=F_0\sin{\theta}\,\frac{d}{d\theta}
P_l(\cos{\theta})
\nn
\\
\delta R_{13}
&=F_1\sin{\theta}\,\frac{d}{d\theta}\,P_l(\cos{\theta})
\nn
\\
\label{R23}
\delta R_{23}
&=F_2\,\Bigl[\la\sin{\theta}
\,P_l(\cos{\theta}) + 2\cos{\theta} \,\frac{d}{d\theta}
P_l(\cos{\theta})\Bigr]\,.
\end{align}
The Lagrangian \eqref{L1} contains second derivatives of $h_0$ and $h_1$ through the combinations $F_0$ and $F_1$. To reduce the derivative order, we introduce independent auxiliary fields $(\psi_0,\psi_1,\psi_2,\psi_3)$ and enforce the relations $\psi_0=q$ and $\psi_{i+1}=F_i$, with $i=0,1,2$, using Lagrange multipliers $(\lambda_0,\lambda_1,\lambda_2,\lambda_3)$. This yields the equivalent Lagrangian:
\beq
\label{L2}
{L}^{(2)}_{\text{odd}}
&=&
a_1 \psi_1^2+a_2 \psi_2^2+a_3 \psi_3^2+a_4 h_0^2+a_5 h_1^2+ a_6 \psi_0^2 + \lambda_0(q-\psi_0)+\lambda_1(F_0-\psi_1)
\nn
\\
&&
+\,\,\lambda_2(F_1-\psi_2)+ \lambda_3(F_2-\psi_3)\,,
\eeq
where $(q,F_0,F_1,F_2)$ are defined in equations
(\ref{eq:q})--(\ref{eq:F3}). Variation with respect to the Lagrange
multipliers $\lambda_{0..3}$ recovers Eq.~\eqref{L1}. Instead of
reverting to the same Lagrangian, we vary with respect to
$(\psi_1,\psi_2,\psi_3)$ and solve for $(\la_1,\la_2,\la_3)$.
In the next step, we vary with respect to $(h_0,h_1,\psi_0)$ and
solve for these variables. We obtain
\beq
\label{L4}
{L}^{(2)}_{\text{odd}}
&=&
b_1\psi_1^2+b_2\psi_2^2+b_3\psi_2 \psi_3+b_4\psi_3^2+b_5\lambda_0^2+b_6\psi_1'^2+b_7\psi_2
\psi_3'+b_8\psi_3'^2
\nonumber
\\
&&
\,\,+\,\,b_9\lambda _0'^2
+ b_{10}\psi_3 \dot{\psi}_1+b_{11}\psi_1
   \dot{\psi}_2+b_{12}\psi_1'
   \dot{\psi}_2+b_{13}\dot{\psi}_2^2
   +b_{14}\dot{\psi}_3^2+b_{15}\dot{\lambda}_0^2\,.
\eeq
We can form the following square
\begin{align}
b_{13} \Bigl(
\dot{\psi}_2-\psi_1^{\prime}+\frac{2}{r} \psi_1\Bigr)^2
\end{align}
and thus we can define an equivalent Lagrangian by introducing
a new field $\psi_4$ such that
\begin{equation}
b_{13}\Bigl[
2 \psi_4 \left(\dot{\psi}_2-\psi_1'
+\frac{2}{r} \psi_1\right)-\psi_4^2
\Bigr]
\end{equation}
Variation of the new Lagrangian with respect to $\psi_4$ yields
Eq.~(\ref{L4}). Varying with respect to $(\psi_1,\psi_2)$ and
solving, we obtain the final Lagrangian
\begin{align}
\mathcal{L}^{(2)}_{\text{odd}}&=
c_8\dot{\psi}_3^2+c_9\dot{\psi}_4^2
+c_{10}\dot{\lambda}_0^2+c_7\psi_4\dot{\psi}_3+
c_4\psi_3'^2 + c_5\psi_4'^2+c_6\lambda_0'^2+
c_1\psi_3^2+c_2\psi_4^2+c_3\lambda _0^2\,.
\end{align}
The coefficients $c_8$ and $c_9$ become singular when
$\gamma  r^2+\alpha  (\lambda -2)=0$. Thus, for any large mode
$\ell$, or $\lambda$, the equations may become singular. To avoid
this, we impose $\alpha>0$, which is consistent with the positivity
of the mass squared of the spin-2 field around flat space:
$m_2^2=\gamma/\alpha$ \cite{Stelle:1977ry}. While one could
consider $\gamma<0$, this would result in a tachyonic graviton.

To cast all fields into canonical form, we make the following
redefinitions:
\begin{align}
\psi_3 &= \sqrt{\frac{\gamma r^2
+ \alpha (\lambda-2)}{2\alpha^2 (\lambda-2)}}\Psi_1\,,
\qquad
\psi_4 = \sqrt{\frac{\gamma [\gamma r^2
+ \alpha (\lambda-2)]}{2\alpha^3 r^2}}\Psi_2\,,
\qquad
\lambda_0 = \frac{\sqrt{8\gamma (\lambda-2)}}{r} Q\,.
\end{align}
For the Schwarzschild background introduced in Sec.~3,
we define the tortoise coordinate by
$dr^\ast/dr=A(r)^{-1}$, which gives
\beq
r^\ast=r+r_s\ln\left|\frac{r}{r_s}-1\right|,
\qquad r_s=2GM.
\eeq
In these coordinates, the quadratic action becomes
\begin{align}
S^{(2)}_{\text{odd}}
=
\frac{\ell(\ell+1)}{2 \ell +1} \int  \mathrm{d}t \mathrm{d} r^*
\Bigl[\dot Q^2-Q^{'2} - V_{\text{RW}} Q^2 -\dot \Psi_1^2 + \Psi_1^{'2}
+\,\, V_{1}\Psi_1^2 -\dot \Psi_2^2 +\Psi_2^{'2} +V_{2}\Psi_2^2
+ 2V_{\text{int}} \Psi_2 \dot{\Psi}_1\Bigr]\,,
\label{eq:actionRWplus}
\end{align}
where primes denote derivatives with respect to the tortoise
coordinate. The variable $Q$ corresponds to the same perturbation
as in GR, with potential
\begin{align}
\label{RWmode}
V_{\text{RW}}=\Bigl(1-\frac{r_s}{r}\Bigr)
\Bigl(\frac{\lambda}{r^2} - \frac{3r_s}{r^3}\Bigl)\,.
\end{align}
This mode is well known to be stable, and since it decouples from the
other modes, we do not consider it further. The two remaining modes
are coupled and appear as ghosts. The corresponding potentials are
\begin{align}
&
V_1 \,=\,
\frac{r - r_s}{r\, \left[r^2 \gamma + \alpha (\lambda-2 )\right]^2}
\biggl\{
\frac{\lambda-2 }{r^2}
\Big[
4 r r_s \alpha \gamma + 3 r^4 \gamma^2
+ r^2 \alpha \gamma ( 3 \lambda-7)
+ \alpha^2 \lambda(\lambda-2) \Big]
+ r r_s \gamma^2
+ \frac{r^4 \gamma^3}{\alpha}\biggr\}\,,\label{eq:V1-2}
\\
&V_2 \,=\,
V_1 + 3\Bigl(1-\frac{r_s}{r}\Bigr)
\frac{2 \gamma r^3 - 3 \gamma r_s r^2
-  \al r_s (\la - 2)}{r^3 \big[\ga r^2 + \alpha (\la-2)\big]}\,,\label{eq:V2-2}
\\
&V_{\text{int}} =2\Bigl(1-\frac{r_s}{r}\Bigr)
\frac{\sqrt{\al \ga (\la - 2)}}{\ga r^2 + \al (\la - 2)}\,.\label{eq:Vint-2}
\end{align}
Variation of (\ref{eq:actionRWplus}) with respect to $\Psi_1$
and $\Psi_2$ yields
\begin{align}
\label{eq_H3_vec}
- \frac{\partial^2 \Psi_1}{\partial t^2}
+ \frac{\partial^2 \Psi_1}{\partial r_*^2}
+ V_{\text{int}} \frac{\partial \Psi_2}{\partial t}-V_1 \Psi_1=0\,,
\\
\label{eq_H4_vec}
- \frac{\partial^2 \Psi_2}{\partial t^2}
+ \frac{\partial^2 \Psi_2}{\partial r_*^2}
- V_{\text{int}} \frac{\partial \Psi_1}{\partial t}-V_2 \Psi_2=0\,.
\end{align}
These are the new propagating modes compared to GR, arising
from the massive tensor mode.

For $\alpha>0$, $\gamma>0$ and $\ell\ge2$, the coupled
Schwarzschild odd-parity equations admit an analytical
stability argument. The potentials $V_1$ and $V_2$ are positive outside
the horizon. We therefore define the positive quadratic norm
\begin{align}
E(t)=\frac12\int_{-\infty}^{+\infty}dr_*
\sum_{i=1}^{2}
\left(
|\dot{\Psi}_i|^2
+|\partial_{r_*}\Psi_i|^2
+V_i|\Psi_i|^2
\right).
\label{eq:odd_positive_norm}
\end{align}
Multiplying Eqs.~\eqref{eq_H3_vec},\eqref{eq_H4_vec} by
$\dot{\Psi}_1^*$ and $\dot{\Psi}_2^*$, respectively,
taking the real part and integrating by parts gives
\begin{align}
\frac{dE}{dt}
=
\operatorname{Re}\left[
\sum_{i=1}^{2}
\dot{\Psi}_i^*\partial_{r_*}\Psi_i
\right]_{-\infty}^{+\infty}.
\label{eq:odd_norm_flux}
\end{align}
The contributions proportional to $V_{\mathrm{int}}$
cancel because the coupling is antisymmetric.

For an exponentially growing mode
$\Psi_i=e^{-i\omega t}\psi_i(r_*)$ with
$\operatorname{Im}\omega>0$, the ingoing horizon condition
and the outgoing or decaying condition at infinity imply
spatial decay at both ends. The boundary term therefore
vanishes. However, such a mode would satisfy
$E(t)=e^{2\operatorname{Im}\omega t}E(0)$,
which contradicts conservation of the positive norm.
Hence the coupled massive sector admits no exponentially
growing finite-energy mode, independently of the frequency
content of the initial perturbation.

The norm $E$ is proportional to minus the canonical energy
of the isolated massive sector; the two modes retain their
ghost kinetic sign.

\subsection{Equation-level analysis}
\label{sec62}

As shown in the previous section, the vector sector contains a ghost.
However, generalizing this analysis to other perturbations at the
action level is challenging. For this reason, in this section, we
analyze the same sector at the level of the equations of motion.
We will work in the general case, including a cosmological constant
and a general background.
\begin{align}
ds^2\,=\, - A(r)dt^2 + \frac{dr^2}{B(r)} + r^2d\Omega^2\,.
\label{AB}
\end{align}
To derive the perturbation equations, it is convenient to work with
mixed indices, such that Eq.~(\ref{EOM}) takes the form
$\mathcal{E}^\mu_{\ \nu} = 0$. From the previous action-level
analysis, it is useful to treat the Ricci tensor as one of the
variables. We define
\begin{align}
\delta R^0_{3}& = G_0 \sin \theta \, \frac{d}{d\th} P_l(\cos{\th})\,,
\nn
\\
\delta R^1_{3}& = G_1 \sin{\th}\,\frac{d}{d\th}P_l(\cos{\th})\,,
\nn
\\
\delta R^2_{3} &= G_2 \Big[
\lambda\sin{\theta}\,P_l(\cos{\theta})
\,+\,2\cos{\theta} \frac{d}{d\theta}P_l(\cos{\theta})\Big]\,,
\end{align}
where the functions are given by
\begin{align}
G_0 &=\frac{r B A'-A \left(r B'+2 B+\lambda -2\right)}{2 r^2 A^2}h_0
+\frac{A B'-B A'}{4 A^2} h_0'
+ \frac{r B A'-A \left(r B'+4 B\right)}{4 r A^2} \dot{h}_1
+\frac{B}{2 A} h_0''-\frac{B}{2 A}\dot{h}_1'   \,,
\\
G_1 &=\frac{B}{r A}\dot{h}_0-\frac{B}{2 A} \dot{h}_0'
+ \frac{B}{2 A} \ddot{h}_1 +\frac{(\lambda -2) B }{2 r^2}h_1 \,,
\\
G_2 &=-\frac{B A'+A B'}{4 r^2 A} h_1
+\frac{1}{2 r^2 A}\dot{h}_0-\frac{B}{2 r^2}h_1' \,.
\end{align}
These variables are not independent, but instead satisfy the relation
\begin{align}
\dot G_0 = \Big(
\frac{B'}{2B}-\frac{A'}{2A}-\frac{2}{r}\Big)G_1
- G_1'-(\lambda -2) G_2\,,
\end{align}
implying that only two of the three functions are independent. The third
variable is $h_1$. By combining the equations, one obtains a closed system. To cast the equations in canonical form and using the tortoise coordinate $r_*$, we redefine the variables as
\begin{align}
G_1= \sqrt{\frac{B}{A}} \Phi_2\,,\quad
G_2= \frac{1}{r} \Phi_3\,,\quad
h_1= \frac{r}{\sqrt{AB}}\Phi_1\,.
\end{align}
The resulting system can be written compactly as
\beq
\label{eq-lvl-matrix}
- \ddot{\bm{\Phi}} + \bm{\Phi}'' + \mathbf{D}\, \bm{\Phi}'
- \mathbf{V}\, \bm{\Phi} = 0
\eeq
where $\bm{\Phi}^T = (\Phi_1, \Phi_2, \Phi_3)$ and
$\mathbf{D}, \mathbf{V}$ are $3 \times 3$ matrices.
Matrix $\mathbf{D}$ has the form
\begin{align}
\label{eq:Dmatrix}
\mathbf{D}
\,=\, \begin{pmatrix}
         0 & 0 & 2A\\
         0 & 0 & 0 \\
         \frac{A}{r}\bigl(\frac{B}{A}\bigr)' & 0 & 0
\end{pmatrix}
\end{align}
and the potential matrix $\mathbf{V}$ has the components
\begin{align}
V_{11} & = A \Bigl[\frac{\lambda}{r^2}
                +\frac{4(B-1)-rB'-r\frac{B}{A}A'}{2 r^2}\Bigr]\,,
\qquad
V_{12} = -\frac{2}{r}A\,,
\nn \\
V_{13} &= \frac{2}{r}\sqrt{A B} (A-r A')\,,
\qquad
V_{21} = A \frac{\lambda-2}{2 r^3}
\Bigl[ rB'+2B-2-\frac{(r^2A^{'2} B/A)'}{2A'} \Bigr]\,,
\nn \\
V_{22} & = A\biggl\{\frac{\la + 4B}{r^2}
+ \frac{\gamma}{\alpha}
+\frac{B}{A}A''+\Bigl(\frac{B}{A}A'\Bigr)'
-\frac{\be}{\al}\Bigl[\frac{4}{r^2}(rB'+B-1)
+\frac{(r^4BA^{'2}/A)'}{r^4 A'}\Bigr]\biggr\}\,,
\nn \\
V_{23} & = \frac{\lambda-2}{r^2}\sqrt{A B} \big(2A-r A'\big)
\,,
\qquad
V_{32} = \frac{2}{r^2}\sqrt{AB}\,,
\nn \\
V_{31} & = \sqrt{AB}\biggl\{
\frac{2(1-B)}{r^3}
-\biggl[\frac{rB'+B-1}{r^2}
+\frac{\sqrt{B}}{2r^2\sqrt{A}}
\Bigl(r^2\sqrt{\frac{B}{A}}A'\Bigr)'\biggr]'
+\frac{1}{r} \Bigl(\frac{B}{A}A'\Bigr)'
\nn \\
&
\qquad
+ \frac{\beta}{\alpha}\biggl[\frac{2(rB'+B-1)}{r^2}
+ \frac{\sqrt{B}}{r^2\sqrt{A}}
\Bigl(r^2\sqrt{\frac{B}{A}}A'\Bigr)'\biggr]'\biggr\}\,,
\label{Vs}
\\
V_{33} &= A \biggl\{
\frac{\la - 2}{r^2}
+ \frac{\gamma}{\alpha}+\frac{B'}{2r}
+ \frac{(r^5BA^{'2}/A)'}{2 r^5 A'}
- \frac{\be}{\al}\biggl[\frac{4(rB'+B-1)}{r^2}
+ \frac{(r^4 B A^{'2}/A)'}{r^4 A'}\biggr]\biggr\}\,.
\nn
\end{align}
Interestingly, in the limit $\alpha, \beta \rightarrow 0$ with
$\be / \al$ finite and $\ga$ fixed, the potentials $V_{22}$ and
$V_{33}$ diverge, implying that $\Phi_2, \Phi_3 \rightarrow 0$.
This decouples them from $\Phi_1$, which then satisfies the
Regge-Wheeler equation.

\section{Scalar perturbations}
\label{sec7}

In this section, we study the $\ell=0$ sector, which contains the
known spherically symmetric instability \cite{Held:2022abx}.
We generalize the analysis to include a cosmological constant.

\subsection{\texorpdfstring{Action-level analysis of spherical mode $\ell=0$}{Action-level analysis of spherical mode ℓ=0}}
\label{sec71}

For this particular mode, the scalar sector is significantly simpler
due to the absence of angular dependence. Only the following
metric perturbations remain
\begin{align}
h_{00} & =A(r) H_0(t, r)\,,
\qquad
h_{01}  =h_{10}=H_1(t, r)\,,
\qquad
h_{11}  =\frac{H_2(t, r)}{B(r)}\,,
\qquad
h_{i j}  =K(t,r) g_{i j} \,.
\label{hs}
\end{align}
Although one can fix partially a gauge, for instance $K = 0$ as
in~\cite{Gannouji:2021oqz}, in this section we adopt a
gauge-invariant formalism and define the gauge-invariant variables.
Following the gauge-invariant formulation of perturbations of
spherically symmetric spacetimes and its extension to the low
multipoles \cite{Moncrief:1974am,Gerlach:1979rw,Nakamura:2021mfv},
we introduce the following gauge-invariant combinations adapted
to the scalar sector
\begin{align}
\psi_1 & = K'+\Bigl(\frac{1}{r}-\frac{B'}{2B}\Bigr)K-\frac{H_2}{r}\,,
\label{gaugeinv1}
\\
\psi_2 & = H_0'-\frac{2}{A}\dot H_1+\frac{A'}{2A}H_2+\frac{r}{2B}\Bigl[\Bigl(\frac{BA'}{A}\Bigr)'
-\frac{A'B'}{2A}\Bigr]K+\frac{r}{AB}\ddot K\,,
\label{gaugeinv2}
\end{align}
where $A(r)=B(r)$ is given by the SAdS metric. We obtain the
following Lagrangian at second order
\begin{align}
\mathcal{L}_{\ell=0}
\,\,=\,\,\,
& d_1\,\psi_1^2
+ d_2\,\psi_1\,\psi_2
+ d_3\,\psi_2^2 + d_4\,(\psi_1')^2
+ d_5\,\psi_1\,\psi_2' + d_6\,\psi_1'\,\psi_2'
\nonumber
\\
&\quad
+ d_7\,(\dot{\psi}_1)^2+ d_8\,\psi_2\,\ddot{\psi}_1
+ (2\beta-\alpha)\frac{r^4}{A^2}\Big(\ddot{\psi}_1
- \frac{A^2}{r}\,\psi_2' \Big)^2 \,,
\label{Lscalar}
\end{align}
with
\begin{align}
& d_1=\gamma r^2 A
+\alpha\Big( A^2+4rAA'-6A-r^2A'^2+3rA'-1
+\frac{3r^3A'^3}{4A}
-\frac{r^2A'^2}{2A}
-\frac{r^4A'^4}{16A^2} \Big)
\nonumber  \\
&\qquad
+ \, \beta \Big(
-2A^2-8rAA'+16A+4r^2A'^2-12rA'+2
-\frac{3r^3A'^3}{A}
+\frac{r^2A'^2}{A}
+\frac{r^4A'^4}{8A^2}
\Big),
\nn
\end{align}
\begin{align}
& d_2 = -\, 2 \ga r^2 A - \al \Big(4 A^2+3 r A A^{\prime}
-8 A-r^2 A^{\prime 2}
+3 r A^{\prime}+\frac{3 r^3 A^{\prime 3}}{4 A}\Big)
\nonumber
\\
&
\qquad
+ \beta \Big(16 A^2
+ 18rAA^{\prime}-32 A - 4 r^2 A^{\prime 2}
+ 6 r A^{\prime} + \frac{3 r^3 A^{\prime 3}}{2 A}\Big),
\nn \\
&
d_3 = -\, 2 \alpha+\frac{r_s(3 \alpha-4 \beta)}{r}+4 \beta
+\frac{r_s^2(-7 \alpha+6 \beta)}{4 r^2}
+\frac{r r_s(7 \alpha-12 \beta) \Lambda}{3 \gamma}
+\frac{r^2(-3 \alpha+2 \beta) \Lambda}{3 \gamma}
+\frac{2 r^4 \alpha \Lambda^2}{9 \gamma^2},
\nn\\
& d_4=(8\beta-3\alpha)r^2A^2,
\qquad
d_5=(2\beta-\alpha)\frac{r}{2}\left(r^2 A'^2+4A-4A^2\right),
\nn\\
& d_6=2(\alpha-4\beta)r^2 A^2,
\qquad 
d_7=(5\alpha-8\beta)r^2+3r^3\frac{A'}{A}(\alpha-4\beta)
- \frac{2r^2}{A}(\alpha-2\beta)-\frac{r^4 A'^2}{2 A^2}(\alpha-2\beta),
\nn \\
& d_8=2(\alpha-4\beta)r^2+3(\alpha-2\beta)r^3\frac{A'}{A},
\end{align}
where
\begin{align}
A\,=\,1\,-\,\frac{r_s}{r}\,-\,\frac{\Lambda}{3\gamma}\,r^2\,.
\label{Ar}
\end{align}
The number of local propagating degrees of freedom can be inferred
directly from the time-derivative structure of (\ref{Lscalar}).
The crucial term is
\begin{align}
\label{higherderiv}
(2\beta-\alpha)\frac{r^4}{A^2}
\left(\ddot{\psi}_1-\frac{1}{r}A^2\psi_2' \right)^2 .
\end{align}
If \ $2\beta-\alpha\neq 0$, the Lagrangian depends quadratically on
$\ddot{\psi}_1$. Hence the Euler--Lagrange equation for $\psi_1$ is
fourth order in time. By contrast, there is no term containing
$\ddot{\psi}_2^2$ or $\dot{\psi}_2^2$, so $\psi_2$ is not an
independent dynamical variable in time. Its equation of motion plays
the role of a constraint equation, although in general it is a
differential constraint in the radial coordinate $r$ rather than an
algebraic one. This means that one cannot, in general, eliminate
$\psi_2$ algebraically from the action, but this does not modify
the counting of time-propagating degrees of freedom.

A convenient way to make the dof counting explicit is to introduce
an auxiliary field $q$ and rewrite the Lagrangian as
\begin{align}
\mathcal{L}\,=\,& d_1\,\psi_1^2
+ d_2\,\psi_1\,\psi_2
+ d_3\,\psi_2^2 + d_4\,(\psi_1')^2
+ d_5\,\psi_1\,\psi_2' + d_6\,\psi_1'\,\psi_2'
+ d_7\,(\dot{\psi}_1)^2
\nonumber\\
&\qquad
+q \ddot \psi_1
+\frac{d_9}{2 d_{10}}(q-d_8 \psi_2) \psi_2'
-\frac{1}{4 d_{10}}(q-d_8 \psi_2)^2
\label{eq:L100}
\end{align}
with
\begin{align}
d_9=-2(2\beta-\alpha)r^3
\,,\qquad
d_{10}=(2\beta-\alpha)\frac{r^4}{A^2}\,.
\end{align}
Varying with respect to $q$ reproduces the original Lagrangian.
In order to simplify the expression, we perform the field redefinition
\begin{align}
q\,=\, - \,2 \left(\phi+d_6 \psi_1'+d_5 \psi_1\right)\frac{d_{10}}{d_9} \,.
\end{align}
After the field redefinition, $\psi_2$ becomes algebraic up to the
boundary terms. The terms in Eq.~\eqref{eq:L100} involving
$\psi_2$ can be written as
\begin{align}
\mathcal{C}(r)\psi_2^2
+ \Big[d_2\psi_1+ \phi' -\frac{d_8}{d_9}
\left(\phi+d_6\psi_1'+d_5\psi_1 \right) \Big]\psi_2,
\end{align}
where
\begin{align}
\mathcal{C}(r)
& = d_3 - \frac{d_8^2}{4d_{10}}
+ \left(\frac{d_9d_8}{4d_{10}}\right)'
= \,\frac{2\alpha(\alpha-3\beta)}{2\beta-\alpha}A^2.
\end{align}
Therefore, for $\alpha(3\beta-\alpha)(2\beta-\alpha)\neq 0$,
the  $\psi_2$ can be eliminated algebraically, yielding
\begin{align}
\psi_2
&=
\frac{1}{2\mathcal{C}(r)}
\left[
\frac{d_8}{d_9}
\left(
\phi+d_6\psi_1'+d_5\psi_1
\right)
-\phi'-d_2\psi_1
\right].
\label{psi2scalar}
\end{align}
Substituting this expression back into the action gives the reduced
two-field Lagrangian. The cases $\alpha=0$, $\alpha=3\beta$, and
$\alpha=2\beta$ are degenerate and must be treated separately.
It is worth noting that the first two of these special cases
correspond to degenerate versions of the theory (\ref{actionHD}),
and all three cases are nonrenormalizable \cite{Buchbinder:2021wzv}.
Assuming that none of these conditions holds and that
(\ref{psi2scalar}) is valid, we can recast the Lagrangian in the
form
\begin{align}
\mathcal{L} = -\dot{\Phi}^T K \dot{\Phi}+\Phi^{\prime\,T}
G \Phi^{\prime}+\Phi^T A \Phi^{\prime}+\Phi^T M \Phi\,,
\quad \text{with} ~~\mathbf{\Phi}^T=\left(\psi_1~~\phi\right)
\end{align}
where the kinetic matrix is given by
\begin{align}
    K_{11}  = r^2\left(2(8\beta-3\alpha)+3r(4\beta-\alpha)\frac{A'}{A}\right)\,, \qquad
    K_{12}  =K_{21}= \frac{r}{2 A^2}\,,\qquad
    K_{22} & = 0\,.
\end{align}
Its determinant is
\begin{align}
\det K = -\frac{r^2}{4A^4}<0.
\end{align}
Therefore, in the generic case, the two eigenvalues of the kinetic matrix have opposite signs. It follows that one of the two propagating monopole modes necessarily carries a wrong-sign kinetic term, and is thus a ghost.

Notice, that the vanishing of $K_{22}$ is structural rather than a coincidence of these particular coefficients: $\phi$ enters the Lagrangian only through the term generated by integrating $q \ddot{\psi}_1$ by parts in time, so no $\dot{\phi}^2$ term can be produced at any stage of the reduction.

If $\alpha=2\beta$ the theory reduces to
\begin{align}
S= \int d^4x \sqrt{-g} \left( \gamma R - 2 \Lambda - 2\beta G_{\mu\nu}R^{\mu\nu}\right)
\end{align}
the higher-derivative square \eqref{higherderiv} vanishes identically, and also $d_5=0$. The coefficients relevant for the time-derivative structure reduce to
\begin{align}
d_4=2\beta r^2A^2,\qquad
d_6=-4\beta r^2A^2,\qquad
d_7=2\beta r^2\left(1-3r\frac{A'}{A}\right),\qquad
d_8=-4\beta r^2.
\end{align}
Therefore the reduced Lagrangian becomes
\begin{align}
\mathcal{L}_{\ell=0}^{(\alpha=2\beta)}
&
= \tilde d_1\,\psi_1^2
+\tilde d_2\,\psi_1\psi_2
+\tilde d_3\,\psi_2^2
+2\beta r^2A^2(\psi_1')^2
-4\beta r^2A^2\psi_1'\psi_2'
+2\beta r^2\left(1 - \frac{3r}{A}A'\right)(\dot\psi_1)^2
-4\beta r^2\psi_2\ddot\psi_1,
\end{align}
where $\tilde d_1,\tilde d_2,\tilde d_3$ denote the corresponding
values of $d_1,d_2,d_3$ at $\alpha=2\beta$.

Integrating the last term by parts in time, one gets
\begin{align}
\mathcal{L}_{\ell=0}^{(\alpha=2\beta)}
& \,=\,
\tilde d_1\,\psi_1^2
+\tilde d_2\,\psi_1\psi_2
+\tilde d_3\,\psi_2^2
+2\beta r^2A^2(\psi_1')^2
-4\beta r^2A^2\psi_1'\psi_2'
+2\beta r^2\left(1 - \frac{3r}{A}A'\right)(\dot\psi_1)^2
+4\beta r^2\dot\psi_1\dot\psi_2 .
\end{align}
This equation is second order in time, but it is not
degenerate. Indeed, if we denote
\begin{align}
q^I=(\psi_1,\psi_2),
\end{align}
the Hessian with respect to the velocities is
\begin{align}
H_{IJ}\equiv \frac{\partial^2\mathcal{L}}{\partial \dot q^I \partial \dot q^J}
\,=\,
\begin{pmatrix}
4\beta r^2 \left(1-\frac{3r}{A}A'\right) & 4\beta r^2\\
4\beta r^2 & 0
\end{pmatrix}.
\end{align}
Its determinant is
\begin{align}
\det H
=
-16\beta^2 r^4.
\end{align}
Hence, for $\beta\neq 0$, the Hessian is non-degenerate and has
eigenvalues of opposite signs. Therefore the $\ell=0$ sector still
propagates two local degrees of freedom, one of them is
a ghost. Also there is no primary constraint associated with the
time-derivative sector. Equivalently, both velocities can be solved
in terms of the canonical momenta. Indeed,
\begin{align}
\pi_1&=\frac{\partial \mathcal{L}}{\partial \dot\psi_1}
=
4\beta r^2 \left(1 - \frac{3r}{A}A'\right)
\dot\psi_1+4\beta r^2\dot\psi_2,
\qquad
\pi_2
=\frac{\partial \mathcal{L}}{\partial \dot\psi_2}
= 4\beta r^2\dot\psi_1,
\end{align}
so that
\begin{align}
\dot\psi_1&=\frac{\pi_2}{4\beta r^2},\qquad
\dot\psi_2=\frac{\pi_1}{4\beta r^2}
-\left(1 - \frac{3r}{A}A' \right)\frac{\pi_2}{4\beta r^2}.
\end{align}
Thus $\psi_2$ is not a constraint variable for these parameter values: after
integrating by parts, it carries a genuine canonical momentum
and becomes dynamical together with $\psi_1$. In conclusion,
for $\alpha=2\beta$ with $\beta\neq 0$, the disappearance
of the explicit term quadratic in $\ddot\psi_1$ does not reduce the
number of propagating degrees of freedom. Hence we have still
two degrees of freedom and one of them is a ghost.

On the other hand, for $\alpha=0$ or $\alpha=3\beta$, the number
of dof is reduced. For example in the case $\alpha=3\beta$, one has
\begin{align}
d_4& = -\,\beta r^2A^2,
\qquad
d_5 = -\,\frac{\beta r}{2}\left(r^2A'^2+4A-4A^2\right),
\qquad
d_6 = -\,2\beta r^2A^2,
\nn
\\
d_7&=\beta\left(7r^2-3r^3\frac{A'}{A}-\frac{2r^2}{A}
- \frac{r^4A'^2}{2A^2}\right),
\qquad
d_8=\beta r^2 \left(- 2 + \frac{3r}{A} A' \right),
\label{ddd}
\end{align}
and the higher-derivative term becomes
\begin{align}
-\,b
\left(\ddot\psi_1-\frac{A^2}{r}\psi_2'\right)^2 \,,
\qquad
b \equiv \frac{\beta r^4}{A^2}.
\end{align}
Introducing an auxiliary field $Q$ through
\begin{align}
-\,\frac{\beta r^4}{A^2}
\left(\ddot\psi_1-\frac{A^2}{r}\psi_2'\right)^2
\;\longrightarrow\;
b\,Q^2-2b\,Q\left(\ddot\psi_1-\frac{A^2}{r}\psi_2'\right).
\end{align}
After integrating by parts in time, the Lagrangian takes the form
\begin{align}
\mathcal L
= \mathcal L_0
+d_7\,\dot\psi_1^{\,2}
-d_8\,\dot\psi_1\dot\psi_2
+2b\,\dot Q\,\dot\psi_1 ,
\end{align}
with
\begin{align}
\mathcal L_0
&
\,=\,
\hat d_1\,\psi_1^2
+\hat d_2\,\psi_1\psi_2
+\hat d_3\,\psi_2^2
-\beta r^2A^2(\psi_1')^2
-\frac{\beta r}{2}\left(r^2A'^2+4A-4A^2\right)\psi_1\psi_2'
\nn
\\
&
\qquad
-2\beta r^2A^2\psi_1'\psi_2'
+bQ^2+2\beta r^3Q\psi_2' ,
\end{align}
where $\hat d_i$  denotes  $d_i$  evaluated at $\al = 3\be$.

The canonical momenta are
\begin{align}
\pi_1&=2d_7\dot\psi_1-d_8\dot\psi_2+2b\dot Q,
\qquad
\pi_2= -\,d_8\dot\psi_1,
\qquad
\pi_Q=2b\dot\psi_1.
\end{align}
Hence there is a primary constraint
\begin{align}
\Phi_1\equiv \pi_2+\eta\,\pi_Q\approx 0,
\qquad
\eta\equiv \frac{d_8}{2b}
=\frac{A(3rA'-2A)}{2r^2}.
\end{align}
The canonical Hamiltonian is
\begin{align}
H_c=\int dr\left(
\frac{\pi_1\pi_Q}{2b}
-\frac{d_7}{4b^2}\pi_Q^2
-\mathcal L_0
\right),
\end{align}
and preservation of $\Phi_1$ gives the secondary constraint
\begin{align}
\Phi_2
\equiv
\{\Phi_1,H_c\}
= \frac{\delta \mathcal L_0}{\delta \psi_2}
+\eta\,\frac{\delta \mathcal L_0}{\delta Q}
\approx 0 .
\end{align}
Explicitly,
\begin{align}
\Phi_2
 &\,=\,
\hat d_2\,\psi_1
+2\hat d_3\,\psi_2
-\left[2\beta r^3Q
-\frac{\beta r}{2}\left(r^2A'^2+4A-4A^2\right)\psi_1
-2\beta r^2A^2\psi_1'
\right]'
+d_8 Q
+\frac{A^2}{r}d_8\,\psi_2' .
\end{align}
Now the crucial point is that for $\alpha=3\beta$ the explicit
coefficients satisfy the two conditions
\beq
&&
\frac{A^2}{r}\,d_8-2\beta r^3\eta  = 0,\qquad
2\hat d_3-\bigl(2\beta r^3\eta\bigr)'+d_8\eta  = 0.
\eeq
These are not generic identities as they are special to the case
$\alpha=3\beta$. Because of them, the action of the primary
constraint on the fields,
\begin{align}
\delta_{\varepsilon}\psi_2=\varepsilon,
\qquad
\delta_{\varepsilon}Q=\eta\,\varepsilon,
\end{align}
leaves $\Phi_2$ invariant:
\begin{align}
\delta_{\varepsilon}\Phi_2=0
\qquad\Longrightarrow\qquad
\{\Phi_2,\Phi_1\}=0.
\end{align}
Therefore the Dirac algorithm does not stop at the secondary level.
One gets a tertiary constraint
\begin{align}
\Phi_3\equiv \{\Phi_2,H_c\}\approx 0.
\end{align}
Moreover, by the Jacobi identity,
\begin{align}
\{\Phi_3,\Phi_1\}
=
\{\{\Phi_2,H_c\},\Phi_1\}
=
-\{\{H_c,\Phi_1\},\Phi_2\}
-\{\{\Phi_1,\Phi_2\},H_c\}
=
\{\Phi_2,\Phi_2\}=0,
\end{align}
so the chain continues once more and produces a quaternary constraint
\begin{align}
\Phi_4\equiv \{\Phi_3,H_c\}\approx 0.
\end{align}
At this stage the chain closes generically, since
\beq
&&
\{\Phi_4,\Phi_1\}
=
\{\{\Phi_3,H_c\},\Phi_1\}
= -\{\{H_c,\Phi_1\},\Phi_3\}
-\{\{\Phi_1,\Phi_3\},H_c\}
= \,\,\{\Phi_2,\Phi_3\}= 6 \gamma A^3 \neq 0\,,
\eeq
for generic background values, see
Appendix~\ref{app:constraint-bracket}. This single condition is in
fact sufficient, not merely necessary: writing
$C_{i j} \equiv\left\{\Phi_i, \Phi_j\right\}$, the vanishing of
$C_{12}$ and $C_{13}$ already forces
$\operatorname{det} C=\left(C_{14} C_{23}\right)^2$ independently of
$C_{24}$ and $C_{34}$, and $C_{14}= -\left\{\Phi_2, \Phi_3\right\}$
by the same Jacobi argument, so det $C=\left\{\Phi_2, \Phi_3\right\}^4$ :
checking this one bracket already certifies the whole matrix is
invertible.
All in all, there are the following four second-class constraints:
\begin{align}
\Phi_1,\qquad \Phi_2,\qquad \Phi_3,\qquad \Phi_4.
\end{align}
The phase space contains three canonical pairs,
\begin{align}
(\psi_1,\pi_1),\qquad (\psi_2,\pi_2),\qquad (Q,\pi_Q),
\end{align}
hence six phase-space variables. The number of propagating
degrees of freedom is therefore
\begin{align}
N_{\text{dof}} = \frac{6-4}{2} = 1.
\label{Nl0}
\end{align}
The remaining degree of freedom in the Einstein–Weyl case $\alpha=3\beta$ is the spherically symmetric ($\ell=0$) polarization of the massive spin-$2$ field. Although it belongs to the scalar-type decomposition under spherical symmetry, it is distinct from the scalaron, which is the independent spin-$0$ excitation of the general quadratic theory. Indeed, for these parameter values the linearized trace equation imposes $\delta R=0$, so the scalaron is absent. In vacuum GR, spherically symmetric metric perturbations have no propagating degree of freedom and reduce, up to gauge transformations, to an infinitesimal variation of the background mass parameter. The additional massive spin-$2$ polarization therefore introduces a dynamical monopole sector absent in GR, whose stability is investigated below.

\subsection{\texorpdfstring{Equation-level analysis of spherical mode $\ell=0$}{Equation-level analysis of spherical mode ℓ=0}}
\label{secl=0}

Having determined the propagating degrees of freedom from the
quadratic action, we now analyze the monopole sector directly at the
level of the linearized field equations. We consider the same
Schwarzschild--(A)dS background and metric perturbations introduced
in the previous subsection. The equation-level formulation allows us
to separate the scalaron and massive spin-$2$ sectors and is more
convenient for the subsequent stability analysis.

Since we are working with the field equation (\ref{EOM_R}),
we have to include the perturbation of the Ricci scalar, $\de R$,
related to the previous gauge-invariant variables through
\begin{align}
\delta R
\,=\, A \psi_2'+\Bigl(\frac{2A}{r}+\frac{3A'}{2}\Bigr)\psi_2
- \frac{r}{A}\ddot \psi_1-2 A \psi_1'
+ \Bigl(\frac{rA^{'2}}{4A}-3A'-4\frac{A}{r}-\frac{r}{2}A''
\Bigr)\psi_1\,.
\end{align}
On the other hand, the equation for $\delta R$ follows directly
from Eq.~(\ref{EOM_R}), and reads
\begin{align}
\label{eq:dR}
-\,\frac{\pa^2}{\pa t^2}\delta R
+ \frac{A}{r^2}\partial_r\Bigl(A r^2 \partial_r \delta R\Bigr)
-\frac{\gamma A}{2 (3\beta-\alpha)}\delta R = 0\,.
\end{align}
Introducing the field redefinition $\chi_1 = r \delta R$ and
switching to the tortoise coordinate, this equation becomes
\begin{align}
- \, \frac{\partial^2 \chi_1}{\partial t^2}
+\frac{\partial^2 \chi_1}{\partial r_\star^2}-V_1(r) \chi_1=0
\,,\quad \mbox{where} \quad
V_1(r) = A(r)\Big(m_0^2+\frac{A'(r)}{r}\Big)\,.
\end{align}
Since $m_0^2>0$, the potential is everywhere positive, for
Schwarzschild and Schwarzschild-AdS spacetime. This sector is
therefore stable and will not be considered further.

To reduce the order of derivatives in the second mode, we
define a new variable $\phi$ via
\begin{align}
\label{eq:gauge3}
\psi_2 \,=\,
-\frac{r(2\beta-\alpha)}{\alpha A} \delta R
+\Big(1+\frac{3r}{2}\frac{A'}{A}\Big)\psi_1+r \psi_1'+\phi\,.
\end{align}
The field equations impose the relation
\begin{align}
\psi_1 \,=\, \frac{3\ga r}{3  \alpha \ga r_s +  \Xi r^3 }
\Big[2 r(3\beta-\alpha) \delta R
- r\alpha A \phi'-\alpha \Big(2A + \frac{r}{2} A' \Big)\phi\Big]\,,
\end{align}
where we defined $ \Xi = 3\gamma^2+8\Lambda (3\beta-\alpha)$.
Finally, performing a change of variables and using
Eq.~(\ref{eq:dR}), we define (for $\Xi\neq 0$)
\begin{align}
\label{transformationXi}
\phi \,=\,
\frac{\Xi r^3 +3 \alpha \gamma r_s}{3\gamma r^3 A}
\Bigl[
\chi_2-\frac{2\gamma (3\beta-\alpha) r}{\alpha \Xi}\delta R\Bigr]\,.
\end{align}
This leads to the following equation in tortoise coordinates
\begin{align}
\label{eq:chi2master}
-\frac{\partial^2 \chi_2}{\partial t^2}
+ \frac{\partial^2 \chi_2}{\partial r_\star^2} - V_2(r) \chi_2 = 0\,,
\end{align}
where the potential is given by
\beq
\label{eq:V2AdS}
&&
V_2(r)
\,=\, \frac{A}{3 r^3 \alpha \ga \left(3 r_s \al \ga + r^3\Xi\right)^2}
\big[ r^9 \Xi^3
+18 r^7 \alpha \gamma \Xi^2
+9 r_s \alpha \gamma \left(4\alpha\Lambda-3\Xi\right)\Xi r^6
\nn
\\
&&
\qquad \qquad
-\,108 r_s \alpha^2 \gamma^2 \Xi r^4
+27 r_s^2 \alpha^2 \gamma^2 \left(3\Xi-2\alpha\Lambda\right) r^3
+27 r_s^3 \alpha^3 \gamma^3\big]\,.
\eeq
The decoupling of the two modes $(\delta R,\chi_2)$
assumes
\begin{align}
\Xi \,=\, 3\gamma^2+8\Lambda(3\beta-\alpha)\,\neq \,0 .
\label{eq:Xi}
\end{align}
The exceptional case $\Xi=0$, corresponding to
$3\beta-\alpha=-3\gamma^2/(8\Lambda)$, makes the
transformation~\eqref{transformationXi} singular. The monopole equations
for these parameter values are analyzed separately in
Appendix~\ref{app:Xi-zero}.

\subsection{\texorpdfstring{Even-parity modes with $\ell\geq 2$}{Even-parity modes with ℓ ≥ 2}}
\label{sec:even-parity}

A generic even-parity metric perturbation contains seven amplitudes.
After fixing the gauge, it can be parametrized by four functions
$h_{0,1,2,3}(t,r)$ as follows:
\begin{align}
h_{\mu\nu}
\,=\,
\begin{pmatrix}
A(r)h_0(t,r) & h_1(t,r) & 0 & 0 \\
h_1(t,r) & A(r)^{-1}h_2(t,r) & 0 & 0 \\
0 & 0 & r^2h_3(t,r) & 0 \\
0 & 0 & 0 & r^2h_3(t,r)\sin^2\theta
\end{pmatrix}
P_\ell(\theta).
\label{eq:even-metric-ansatz}
\end{align}
As in Sec.~\ref{sec61}, spherical symmetry allows us to set
$m=0$ without loss of generality. The spherical harmonics
are then proportional to the Legendre polynomials
$P_\ell(\cos\theta)$, with the normalization absorbed into
the perturbation amplitudes. The functions
$h_{0,1,2,3}(t,r)$ depend on $\ell$, but we suppress this
index for simplicity.

The corresponding even-parity decomposition of the tensor
$H_{\mu\nu}$ defined in Eq.~\eqref{def:Hmunu} is
\begin{align}
H_{00} &= P_0(t,r)P_\ell(\theta),
\qquad
H_{01} = P_1(t,r)P_\ell(\theta),
\nonumber\\
H_{02} &= \rho_0(t,r)P_\ell'(\theta),
\qquad
H_{11} = P_2(t,r)P_\ell(\theta),
\nonumber\\
H_{12} &= \rho_1(t,r)P_\ell'(\theta),
\qquad
H_{22} = K(t,r)P_\ell(\theta)
       +G(t,r)P_\ell''(\theta),
\nonumber\\
H_{33} &=
\big[
K(t,r)P_\ell(\theta)
+G(t,r)\cot\theta\,P_\ell'(\theta)
\big]\sin^2\theta .
\label{eq:even-H-decomposition}
\end{align}
Thus, $H_{\mu\nu}$ is initially described by seven amplitudes,
$(P_0,P_1,P_2,\rho_0,\rho_1,K,G)$, which satisfy the differential
identity \eqref{eq:HR}. Its radial component,
$\bar\nabla^\mu H_{\mu r}=\frac13\partial_r\delta R$,
and its angular component,
$\bar\nabla^\mu H_{\mu\theta}=\frac13\partial_\theta\delta R$,
give, respectively,
\begin{align}
\partial_t P_1 ={}&
\partial_r P_0-\frac{A'}{2A}P_0
+A\left(\frac{A'}{2}+\frac{2A}{r}\right)P_2
-\frac{A\lambda}{r^2}\rho_1-\frac{A}{r^2}\left(2\partial_r K-\lambda\partial_r G\right)
+\frac{A}{r^3}(2K-\lambda G),
\\
\partial_t\rho_0 ={}&
P_0-A^2P_2+A^2\partial_r\rho_1
+A\left(A'+\frac{2A}{r}\right)\rho_1
+\frac{A}{r^2}(G-K),
\end{align}
where $A'=dA/dr$ and $\lambda=\ell(\ell+1)$. The angular
relation follows by projecting onto
$\partial_\theta P_\ell(\cos\theta)$. These relations express
$\partial_t P_1$ and $\partial_t\rho_0$ entirely in terms of
$(P_0,P_2,\rho_1,K,G)$. Substituting them into the remaining
evolution equations yields a closed system for these five
amplitudes.

It is convenient to replace $(K,P_0)$ by the combinations
\begin{align}
\mathcal{M}
&=
\frac{1}{3}
\Big(AP_2-\frac{P_0}{A}
+\frac{2K}{r^2}
-\frac{\lambda G}{r^2}\Big),
\qquad
Y
 =
\frac{(\alpha-6\beta) A}{\alpha r^2} (\la G - 2K)
+\frac{2(\alpha-3\beta)}{\alpha} ( P_0 - A^2 P_2),
\label{eq:even-MY-definitions}
\end{align}
where $\lambda=\ell(\ell+1)$,
and to introduce the normalized variables
\begin{align}
\mathcal{M}=\frac{T}{r},
\qquad
G=rQ,
\qquad
Y=\frac{A}{r}H,
\qquad
\rho_1=\frac{W}{A},
\qquad
P_2=\frac{F}{rA^2}.
\label{eq:even-normalized-variables}
\end{align}
The variable $T$ corresponds to the scalaron perturbation
$T = r\delta R/9$. In terms of
\begin{align}
\bm{\Phi}=(T,Q,H,W,F)^T,
\end{align}
the field equations take the form
\begin{align}
-\bm{K}\,\partial_t^2\bm{\Phi}
+\partial_{r_*}^2\bm{\Phi}
+A(r)\bm{C}\,\partial_{r_*}\bm{\Phi}
-A(r)\bm{M}\bm{\Phi}
=0,
\label{eq:even-five-field-system}
\end{align}
where $dr_*/dr=A^{-1}$. The matrices appearing in
Eq.~\eqref{eq:even-five-field-system} are given explicitly in
Appendix~\ref{app:even-parity-coefficients}.

The five equations in Eq.~\eqref{eq:even-five-field-system} do not
describe five independent propagating degrees of freedom. They must
be supplemented by a radial constraint originating from the $(00)$
component of the linearized field equations. The evolution equations
preserve this constraint, so it is sufficient to impose it on the
initial data.

For $\ell\geq2$, and hence $\lambda(\lambda-2)\neq0$, the constraint
can be used to eliminate $Q$ in the exterior static region, where $A(r)>0$.
This gives a closed system for
\begin{align}
\bm{\Psi}=(T,H,W,F)^T
\end{align}
of the form
\begin{align}
-\widetilde{\bm K}\,\partial_t^2\bm{\Psi}
+\widetilde{\bm P}\,\partial_{r_*}^2\bm{\Psi}
+A(r)\widetilde{\bm C}\,\partial_{r_*}\bm{\Psi}
-A(r)\widetilde{\bm M}\bm{\Psi}
=0.
\label{eq:even-four-field-system}
\end{align}
The explicit constraint and the coefficient matrices of
Eq.~\eqref{eq:even-four-field-system} are collected in
Appendix~\ref{app:even-parity-coefficients}.

The reduction from five amplitudes to four reflects the physical
dof content of the $H_{\mu\nu}$ formulation. The four
propagating modes consist of the scalaron and the three even-parity
polarizations of the massive spin-$2$ field. The massless even-parity
gravitational mode is not the fifth mode removed by the constraint.
Instead, the ordinary Zerilli sector satisfies (\ref{Zeril}), that is
$H_{\mu\nu}=0$, and therefore lies in the kernel of the map
(\ref{def:Hmunu}) from $h_{\mu\nu}$ to
$H_{\mu\nu}$. It is consequently absent from the curvature-based
system \eqref{eq:even-five-field-system} from the outset.

The principal part of the four-field system can be diagonalized by
defining
\begin{align}
\widehat F
&=
F-\frac{9(\alpha-2\beta)}{2\alpha}\,
r\,\partial_{r_*}T,
\qquad
\widehat W
=
W+\frac{r}{2\lambda}\,\partial_{r_*}H
-\frac{9(\alpha-2\beta)}{2\alpha\lambda}\,
r\,\partial_{r_*}T\,.
\label{eq:even-hatted-variables}
\end{align}
Using the column
\begin{align}
\widehat{\bm\Psi}=(T,H,\widehat W,\widehat F)^T,
\end{align}
the equations become
\begin{align}
-\partial_t^2\widehat{\bm\Psi}
+\partial_{r_*}^2\widehat{\bm\Psi}
+A(r)\widehat{\bm C}\,
 \partial_{r_*}\widehat{\bm\Psi}
-A(r)\widehat{\bm M}\widehat{\bm\Psi}
=0.
\label{eq:even-unit-principal-system}
\end{align}
The remaining first-derivative terms may be removed locally by a
radial transformation
\begin{align}
\widehat{\bm\Psi}=\bm S(r)\bm\chi,
\qquad
2\bm S'(r)+\widehat{\bm C}(r)\bm S(r)=0,
\label{eq:even-S-equation}
\end{align}
where a prime denotes differentiation with respect to $r$. This
produces the matrix wave equation
\beq
&& -\,\partial_t^2\bm\chi
+\partial_{r_*}^2\bm\chi
-A(r)\bm V(r)\bm\chi \,=\, 0,
\label{eq:even-canonical-system}
\\
&&
\mbox{with}
\qquad
\bm V \,=\,
\bm S^{-1}
\left[\widehat{\bm M}\bm S
-A'\bm S'
-A\bm S''
-A\widehat{\bm C}\bm S' \right].
\label{eq:even-potential-matrix}
\eeq
An explicit solution for $\bm S$ is presented in
Appendix~\ref{app:even-parity-coefficients}. The transformation
\eqref{eq:even-S-equation} is singular at the horizon,
since
\begin{align}
\det\bm S=\frac{A(r)}{r^2}.
\end{align}
Equation~\eqref{eq:even-canonical-system} should therefore be
regarded as a local canonical representation in the exterior static
region rather than as a horizon-regular formulation.

We note that the resulting potential matrix $\bm V$ is not
symmetric. No constant positive-definite symmetrizer exists. The obstruction is already present in the massive spin-2 subsystem: the symmetrizer equations force a diagonal entry to vanish at a nondegenerate horizon, contradicting positive definiteness. Consequently, the standard stability criterion based on a positive symmetric potential cannot be applied directly to this representation. This result does not exclude alternative master variables involving derivatives. A numerical analysis of this system should
be performed to study the stability of these perturbations.

\section{Stability analysis}
\label{sec8}

In this section, we analyze numerically the stability of the modes
identified previously by searching for QNMs and QBSs. We begin
with the case of a single equation; the generalization to coupled
systems follows the same logic. Consider the equation
\begin{align}
-\,\ddot\Phi+\Phi''-V(r)\Phi = 0\,,
\end{align}
where the potential vanishes at the horizon, $V(r_{\mathrm H}) = 0$,
and asymptotically approaches a constant at large $r$,
\begin{align}
\label{eq:potV0}
V(r)=V_0+\frac{V_1}{r}+\mathcal{O}\Bigl(\frac{1}{r^2}\Bigr)
\end{align}
The constant $V_0$ may vanish, but when it does not, it allows the
existence of QBSs, in contrast to the $V_0 = 0$ case. We decompose the perturbation
into frequency modes via $\Phi(t,r) = e^{-i\omega t}\, \phi(r)$, which
leads to the radial equation
\begin{align}
    \frac{d^2 \phi}{dr_*^2}+\Bigl(\omega^2-V\Bigr)\phi=0
\end{align}
Near the horizon, where $V(r_{\mathrm H}) = 0$, the solution behaves
as $\phi = e^{-i\omega r_*}$, corresponding to an ingoing wave, since
nothing escapes the horizon. At infinity, assuming the metric
functions in (\ref{AB}) fall off as
\begin{align}
A &=1-\frac{2M}{r}+\mathcal{O}\Bigl(\frac{1}{r^2}\Bigr)\,,
\qquad
B =1-\frac{2M}{r}+\mathcal{O}\Bigl(\frac{1}{r^2}\Bigr)\,,
\end{align}
The solution takes the form
\beq
&&
\phi(r) \,\simeq\,
a_1 e^{\sqrt{V_0-\omega^2}\,r} r^\tau
+ a_2 e^{- \sqrt{V_0-\omega^2}\,r} r^{-\tau}\,,
\qquad
\tau = 2M\sqrt{V_0-\omega^2} + \frac{V_1}{2\sqrt{V_0-\omega^2}} \,.
\eeq
For $V_0 = 0$, requiring an outgoing mode at infinity imposes
$a_2 = 0$. When $V_0 \neq 0$, two options arise: setting $a_2 = 0$
defines a QNM, while setting $a_1 = 0$, which gives exponential
decay, defines a QBS. In this work, we investigate both types of
solutions.

Factorizing the behavior at the horizon and at infinity, we define
\begin{align}
\label{eq:factor1}
\phi(r)
\,=\,
\Big(1 - \frac{2M}{r}\Big)^{-2i\omega M}
e^{\epsilon \sqrt{V_0-\omega^2}\,r} r^{\epsilon \tau}\,\psi(r)\,,
\end{align}
where $\epsilon=+1$ corresponds to QNMs and $\epsilon=-1$ to QBS.

In asymptotically AdS spacetimes, the potential behaves at infinity as
$V(r) \simeq A(r) V_0$, with
$A = B \simeq  -\Lambda r^2 /(3\gamma)\equiv r^2 / L^2$. The radial
solution then scales as
$\phi(r)\simeq a_+ r^{\Delta_+} + a_- r^{\Delta_-}$
where $\Delta_\pm$ are solutions of
\begin{align}
\Delta(\Delta+1) = V_0 L^2\,.
\end{align}
We impose the faster-decaying asymptotic branch at the AdS
boundary by setting $a_+=0$, so that
$\phi(r)\sim a_-r^{\Delta_-}$ as $r\to\infty$.
For $V_0\geq 0$, this condition is equivalent to
$\phi(\infty)=0$. Therefore, for the AdS case, we factorize
only the behavior at the horizon by defining
\begin{align}
\label{eq:factor2}
\phi(r) = (r-r_{\mathrm H})^{-i\Omega }\psi(r)\,,
\quad \mbox{where} \,\,\quad
\Omega = \omega
\frac{r_{\mathrm H}}{1+3 \frac{r_{\mathrm H}^2}{L^2}}\,.
\end{align}
All these boundary conditions generalize straightforwardly to systems
of coupled equations.

Finally, the instability of the black hole can be studied from a
different perspective. An instability is signalled by a change of
sign in the imaginary part of the frequency $\omega$. At the
marginal point, where $\operatorname{Im}(\omega)=0$, asymptotically
flat backgrounds typically also satisfy $\operatorname{Re}(\om)=0$.
Therefore, in a theory containing additional parameters, such as a
coupling $\alpha$, one may set $\omega=0$ from the outset and scan
the parameter space. The goal is then to search for static solutions
satisfying the same boundary conditions as the perturbation problem.
The existence of such a solution would identify the corresponding
value of $\alpha$ as the threshold separating the stable and unstable
regimes.

\subsection{Numerical approach}
\label{sec81}

We compute the frequencies using several numerical methods, described below. Their convergence properties differ across parameter space, but their results agree within the estimated numerical uncertainties where comparisons are available. After factoring out the asymptotic behaviour specified in Eq. \eqref{eq:factor1} or Eq. \eqref{eq:factor2}, the remaining function satisfies
\begin{align}
\label{eq:LLr}
\mathcal{L}[\psi](r ; \omega)=0
\end{align}
where $\mathcal{L}$ is a differential operator that depends
parametrically on the complex frequency $\omega$. The frequency
$\omega$ is then obtained using one of the numerical methods
described in the following.

\subsubsection{Chebyshev (pseudospectral) collocation methods}
\label{section:chebyshev}

In all our numerical methods, we first map the physical domain to
the standard Chebyshev interval $x \in[-1,1]$. For that we use the
transformation
\begin{align}
x=1-2\Bigl(\frac{r_{\mathrm H}}{r}\Bigr)^n
\end{align}
where $r_{\mathrm H}$ is the horizon and $n$ is a free parameter.
Usually, $n=1$ provides a suitable compactification. However, in some
cases we found improved numerical convergence for $n<1$; in particular,
we used $n=1/2$ for most computations. This choice redistributes the
collocation points in the physical radial coordinate, increasing the
effective resolution in the asymptotic region. The function $\psi(x)$
is then written as a truncated sum over Chebyshev polynomials of the
first kind
\begin{align}
\psi(x) \approx \sum_{n=0}^N a_n T_n(x)
\end{align}
where $T_n(x)$ denotes the $n$-th Chebyshev polynomial, and $a_n$
are the spectral coefficients. We enforce the differential equation at a
discrete set of collocation points given by the
Chebyshev-Gauss-Lobatto nodes
\begin{align}
x_j=\cos \left(\frac{\pi j}{N}\right), \quad j=0, \ldots, N
\end{align}
The differential operator (\ref{eq:LLr}) acting on $\psi(x)$ is
represented by differentiation matrices acting on the vector
$\psi_j=\psi\left(x_j\right)$. After discretization, the problem
reduces to a generalized eigenvalue problem or more specifically
a nonlinear spectral problem because of the non-linearities in
$\omega$
\begin{align}
\label{det:A}
\mathbf{A}(\omega) \cdot \bm{\psi}=0
\end{align}
where $\mathbf{A}(\omega)$ is an $(N+1) \times (N+1)$
matrix depending on $\omega$.

We numerically search for the complex frequencies $\omega$ at which
the determinant of $\mathbf{A}(\omega)$ vanishes, signaling the
presence of a nontrivial solution. To do this, we define a grid in
the complex $\omega$-plane and compute the determinant at each
grid point. We then identify the locations where both the real and
imaginary parts of the determinant vanish.

As an alternative approach, we compute the eigenvalues of
$\mathbf{A}(\omega)$ across the grid. For each value of $\omega$,
we extract the eigenvalue with the smallest magnitude and then
identify the global minimum among these.

\begin{figure}[H]
\centering
\includegraphics[width=0.95\linewidth]{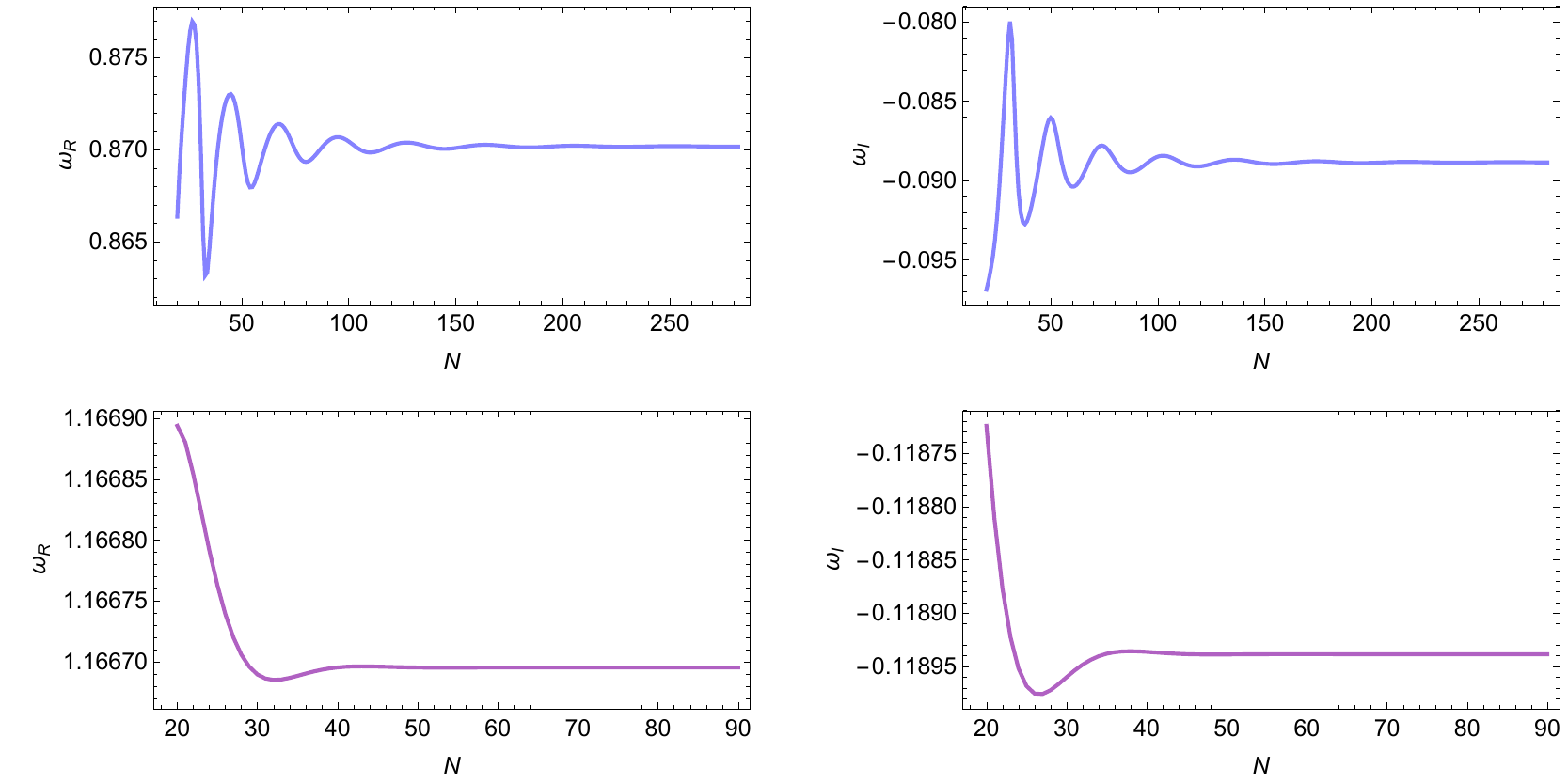}
\caption{Convergence of the real and imaginary parts of the QNM
frequencies as a function of $N$, the number of collocation points.
The top and bottom panels correspond to the two different
fundamental modes.}
\label{fig:convergence}
\end{figure}

In Fig.~(\ref{fig:convergence}) we show the convergence test for
the determinant method as a function of the number of collocation
points. The two fundamental modes show a different convergence
pattern. As usual, the modes with the smallest imaginary part tend
to converge more slowly. In the next section, we have adapted the
values of $N$ to obtain a convergence at least of $10^{-3}$.

\subsubsection{Series method}
\label{section:series}

A method with significantly slower convergence is an adaptation of
Leaver's
method \cite{Leaver:1985ax,Leaver:1990zz}. This technique is based
on a series expansion of equation~(\ref{eq:LLr}) near the horizon,
written as
\begin{align}
\psi(r)= \sum_{n=0}^{N} a_n\Bigl(1-\frac{r_{\mathrm H}}{r}\Bigr)^n
\end{align}
Due to the linearity of the differential equation, the initial coefficient
$a_0$ can be chosen arbitrarily, and because of the boundary
conditions all higher-order coefficients $a_n$ are determined by
$a_0$ only. Even though the differential equation is second order,
the ingoing boundary condition at the horizon effectively suppresses
one of the two independent solutions, so only $a_0$ needs to be
specified. The remaining coefficients $a_n$ are then uniquely
determined by the recurrence relation. In GR, this typically leads
to a three-term recurrence relation, which can be solved efficiently
via continued fraction methods. However, in our case, the equations
are generally coupled and lead to an $m$-term recurrence relation,
with $m$ often being 7 or 9. Instead of applying the more involved
continued fraction approach, we used a simpler strategy: we computed
the coefficients $a_n$ directly from the recurrence relation. These
coefficients depend on $\omega$, and imposing the condition
$a_N=0$ yields a discrete set of frequencies that converge as $N$
increases.

In this section, we present the generalization of the method to a
system of two coupled equations, as it required a specific
adaptation of the previously discussed procedure in order to
achieve fast numerical convergence. We consider the following
system:
\begin{align}
\label{eq:diff2}
\Phi_i''(r) + f_{ij}(r)\Phi_j'(r) + V_{ij}(r)\Phi_j(r) = 0\,,
\quad i = 1,2\,.
\end{align}
As before, we expand the solutions near the horizon using a power
series in $(1 - r_{\mathrm H}/r)$
\begin{align}
\Phi_1(r) &= \sum_{n=0}^{N} a_n
\left(1 - \frac{r_{\mathrm H}}{r}\right)^n\,,
\qquad
\Phi_2(r) = \sum_{n=0}^{N} b_n
\left(1 - \frac{r_{\mathrm H}}{r}\right)^n\,.
\end{align}
Inserting these expansions into Eq.~\eqref{eq:diff2} yields
recurrence relations for the coefficients, which can be expressed
as linear combinations of the initial values \(a_0\) and \(b_0\)
\begin{align}
a_n = a_0 A_n + b_0 B_n\,, \qquad b_n = a_0 C_n + b_0 D_n\,.
\end{align}
Imposing the boundary conditions \(a_N = b_N = 0\) leads to
the system
\begin{align}
a_0 A_N + b_0 B_N = 0\,, \qquad a_0 C_N + b_0 D_N = 0\,,
\end{align}
which admits a non-trivial solution only if the determinant condition
\begin{align}
    A_N D_N - B_N C_N = 0
\end{align}
is satisfied. This equation determines the discretized spectrum of
the system. However, in practice, it proved more accurate and
efficient to proceed numerically by evaluating the coefficients
\(a_N\) and \(b_N\) for two linearly independent initial conditions.
First, we set \(a_0 = 1\), \(b_0 = 0\), yielding a solution
\((a_N^{(1)}, b_N^{(1)})\); second, we take \(a_0 = 0\),
\(b_0 = 1\), obtaining \((a_N^{(2)}, b_N^{(2)})\). The general
solution is then expressed as
\begin{align}
a_N = a_0 a_N^{(1)} + b_0 a_N^{(2)}\,,
\qquad
b_N = a_0 b_N^{(1)} + b_0 b_N^{(2)}\,.
\end{align}
The condition for the existence of a non-trivial solution reduces to
\begin{align}
    a_N^{(1)} b_N^{(2)} - a_N^{(2)} b_N^{(1)} = 0\,,
\end{align}
which yields discrete mode frequencies.

\subsubsection{Series method for the AdS case}
\label{section:seriesAdS}

In the Schwarzschild-AdS case, we also employ a series expansion
near the horizon. To facilitate this, we first introduce the change of
variables $z=1-r_{\mathrm H}/r$ which maps the horizon to $z=0$
and the boundary to $z=1$. The solution is then expanded as
\begin{align}
\psi(z)= \sum_{n=0}^{N} a_n z^n
\end{align}
The coefficients $a_n$ are determined recursively from the
differential equation. The QNM frequencies are obtained by
imposing the Dirichlet boundary condition at infinity, which
translates into the condition
\begin{align}
\psi(z=1) = \sum_{n=0}^{N} a_n = 0
\end{align}
Of course, this method can be applied only if the radius of convergence of the series is larger than $z=1$.

\subsection{Stability of the odd-parity perturbations}
\label{sec86}

In all this section, all variables are normalized such that we can consider $\gamma=1$ and $r_s=1$. Considering Eqs.(\ref{eq_H3_vec},\ref{eq_H4_vec}) and modes of the form $e^{-i\omega t}$, we obtain
\begin{align}
\frac{d^2 \Psi_1}{d r_*^2}+\left(\omega^2-V_1\right)
\Psi_1 -i \omega V_{\text{int}} \Psi_2=0\,,
\nn
\\
\frac{d^2 \Psi_2}{d r_*^2}+\left(\omega^2-V_2\right)
\Psi_2+ i \omega V_{\text{int}} \Psi_1=0\,.
\end{align}
At the horizon, $V_1=V_2=V_{\text{int}}\simeq 0$ which gives
\begin{align}
\Psi_j\simeq e^{-i\omega r_*}\,,~~j=1,2
\end{align}
where we have selected only the ingoing wave. But at infinity, we
obtain $V_1=V_2\simeq \gamma/\alpha\equiv m_2^2$ and
$V_{\text{int}}\simeq 0$ providing a solution
\begin{align}
\label{eq:decay}
\Psi_j\simeq e^{\pm \sqrt{m_2^2-\omega^2}\, r_*}\,,~~j=1,2\,,
\end{align}
which allows the existence of QNM as well as QBS depending on the
boundary condition at infinity. Following Eqs.~(\ref{eq:potV0} and
\ref{eq:factor1}), we obtain at infinity
\begin{align}
\label{eq:V1V2}
V_1=V_2=m_2^2\Bigl(1-\frac{r_s}{r}\Bigr)
+\mathcal{O}\left(\frac{1}{r^2}\right)\,.
\end{align}

Following a similar approach to \cite{Macedo:2013jja}, without loss
of generality we can  consider that the real part of
$k\equiv \sqrt{m_2^2-\omega^2}$ is positive while the imaginary
part has the same sign as $-\omega_R\omega_I$. This means that, at
infinity, the solution becomes
\begin{align}
e^{-i(\omega_R t-\epsilon \,\text{Im}(k)\, r_*)}
\,e^{\epsilon \text{Re}(k)\, r_*} \, e^{\omega_I t}\,.
\end{align}
This implies that if the mode is stable $\omega_I<0$, we need to
consider $\epsilon=+1$ to have an outgoing wave at infinity, but if
we want to look at QBS, $\epsilon=-1$ in order to have the
exponential decay at infinity $e^{\epsilon \text{Re}(k)\, r_*}$.
These are the boundary conditions considered in the next sections.
More precisely, we transform our perturbations $\psi_i$ as performed
in \eqref{eq:factor1} with $V_0$ and $V_1$ given by \eqref{eq:V1V2}.

\subsubsection{Quasinormal modes for Schwarzschild background}
\label{sec87}

The perturbative analysis of the Schwarzschild background can be
performed either using Eqs.~\eqref{eq_H3_vec} and
\eqref{eq_H4_vec}, or, equivalently, using the formulation of
Eq.~\eqref{eq-lvl-matrix}. We have verified numerically that they
yield the same QNM spectrum. Nevertheless, the analytical structure
of the problem is more transparent in the formulation based on
Eqs.~\eqref{eq_H3_vec}, \eqref{eq_H4_vec}.

\begin{figure}[H]
\centering
\includegraphics[width=0.85\linewidth]{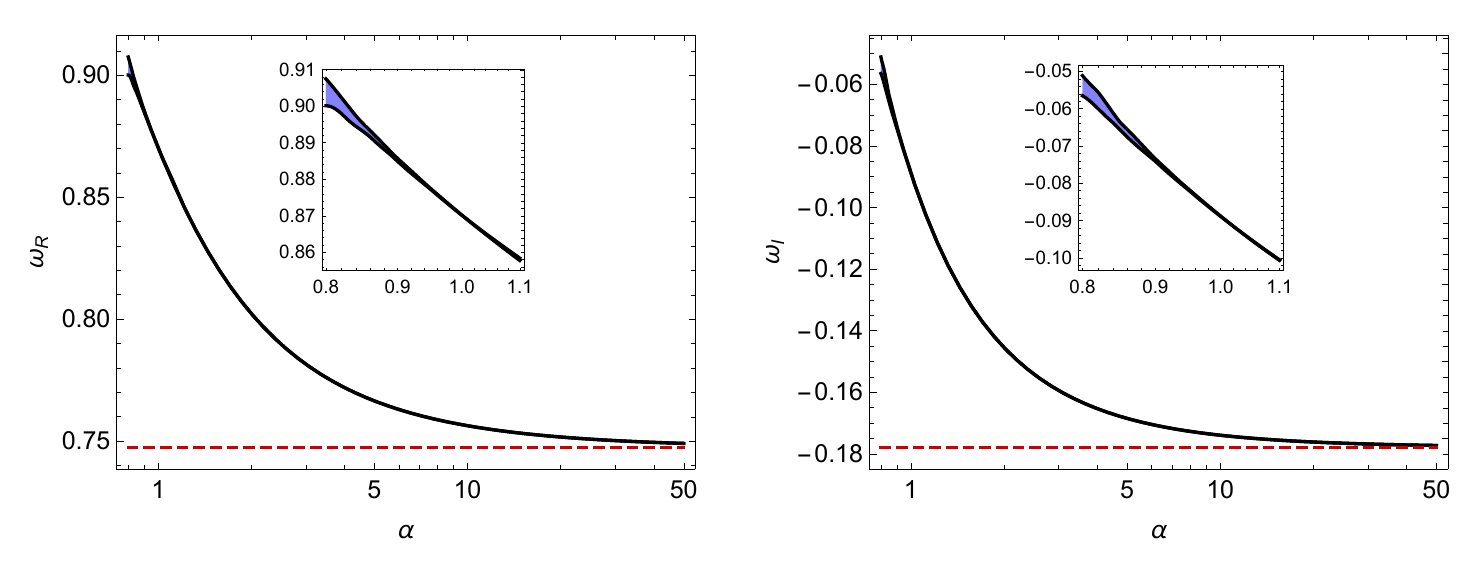}
\caption{Real and imaginary parts of the spin-$2$ vector mode of the
massive graviton as functions of $\alpha$ for $\ell=2$. The blue error
bars increase as $\alpha$ decreases. The dashed red lines indicate the
fundamental quasinormal frequency of the massless spin-$2$ mode
obtained from the Regge--Wheeler equation. In the large-$\alpha$
limit, the massive mode approaches this massless spin-$2$ frequency.}
\label{fig:vecSmode1}
\end{figure}

\begin{figure}[H]
\centering
\includegraphics[width=0.85\linewidth]{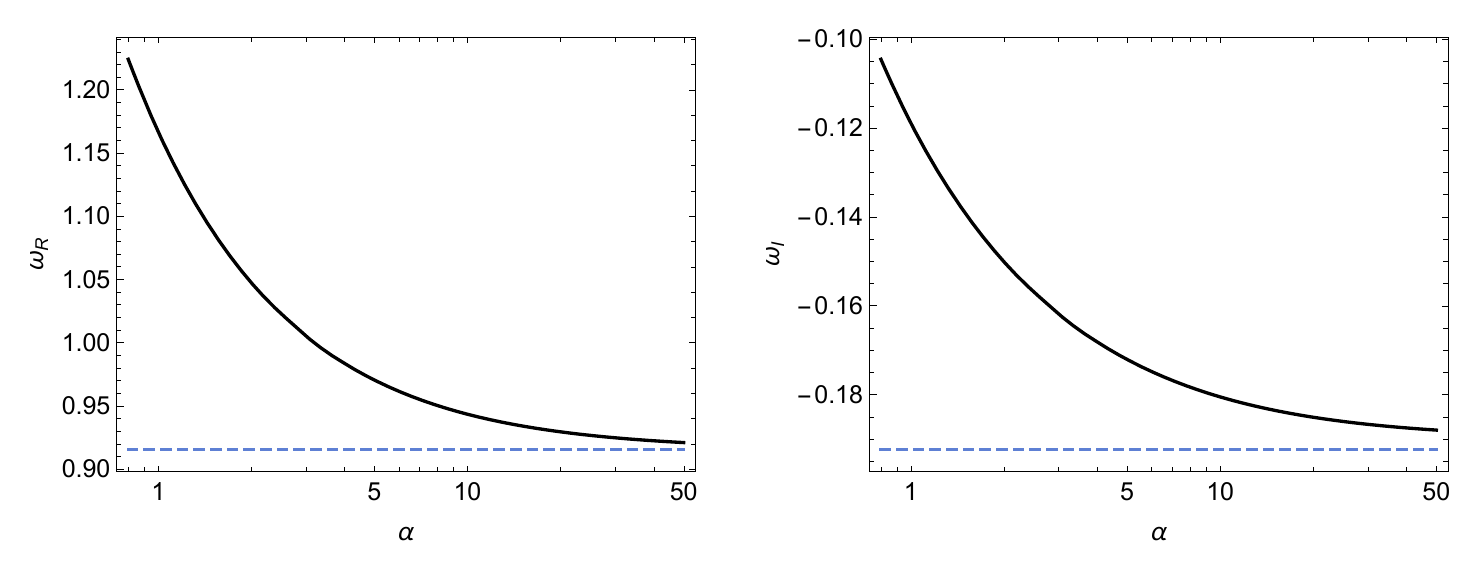}
\caption{Real and imaginary parts of the spin-$1$ vector mode of the
massive graviton as functions of $\alpha$ for $\ell=2$. The dashed
blue lines indicate the fundamental quasinormal frequency of the
corresponding massless spin-$1$ field. In the large-$\alpha$ limit,
the massive mode approaches this massless spin-$1$ frequency.}
\label{fig:vecSmode2}
\end{figure}

In this formulation, one of the three vector-sector modes decouples
for arbitrary values of $\alpha$. Its effective potential is given by
Eq.~\eqref{RWmode} and coincides with the Regge--Wheeler potential
describing the massless spin-$2$ mode of general relativity. The
remaining two modes depend on $\alpha$ and correspond to the
spin-$2$ and spin-$1$ components of the massive gravitational
mode in the vector sector. Their quasinormal frequencies are shown
in Figs.~\ref{fig:vecSmode1} and \ref{fig:vecSmode2}, respectively.
In both cases, the imaginary part of the frequency remains negative
throughout the explored range of $\alpha$, indicating linear stability.

The interpretation of these two massive modes becomes manifest
in the large-$\alpha$ limit. In this regime, Eqs.~\eqref{eq_H3_vec}
and \eqref{eq_H4_vec} reduce to two decoupled wave equations,
\begin{align}
&-\frac{\partial^2 \Psi_1}{\partial t^2}
+\frac{\partial^2 \Psi_1}{\partial r_*^2}
-\Bigl(1-\frac{r_s}{r}\Bigr)\frac{\ell(\ell+1)}{r^2} \Psi_1=0\,,
\nn
\\
&-\frac{\partial^2 \Psi_2}{\partial t^2}
+\frac{\partial^2 \Psi_2}{\partial r_*^2}
-\Bigl(1-\frac{r_s}{r}\Bigr)\Bigl[\frac{\ell(\ell+1)}{r^2}
-\frac{3 r_s}{r^3}\Bigr] \Psi_2=0\,.
\end{align}
Indeed, a massless field of helicity $s=0,1,2$ propagating on a
fixed Schwarzschild background obeys the one-dimensional
wave equation \cite{Bardeen:1973xb}
\begin{align}
- \frac{\partial^2 \Psi}{\partial t^2}
+ \frac{\partial^2 \Psi}{\partial r_*^2}
- \Bigl(1-\frac{r_s}{r}\Bigr)
\Bigl[\frac{\ell(\ell+1)}{r^2}
+ (1-s^2)\frac{r_s}{r^3}\Bigr] \Psi=0\,.
\end{align}
Therefore, in the large-$\alpha$ limit, the two massive branches
reduce to the massless spin-$2$ and spin-$1$ spectra. More precisely,
the mode shown in Fig.~\ref{fig:vecSmode1} approaches the massless
spin-$2$ quasinormal frequency, whereas the mode shown in
Fig.~\ref{fig:vecSmode2} approaches the massless spin-$1$ frequency.

For large values of $\alpha$, where the equations decouple, the
corresponding QNM frequencies were obtained using the WKB
approximation. For finite values of $\alpha$, the frequencies were
determined independently using the pseudospectral collocation method
described in Sec.~\ref{section:chebyshev} and the series method
described in Sec.~\ref{section:series}. Starting from the large-$\al$
limit, we continuously decreased $\alpha$ and searched in the
$(\omega_R,\omega_I)$ plane for the continuation of each previously
identified mode. This procedure allows the two massive branches to
be tracked throughout the finite-$\alpha$ regime.

Since $m_2^2= \gamma/\alpha$,
decreasing $\alpha$ corresponds to increasing the mass of the
massive tensor mode.
For both massive branches, the real part of the quasinormal
frequency increases as $\alpha$ decreases, while the magnitude
of its imaginary part decreases. Thus, as the massive graviton
becomes heavier, these modes oscillate with a shorter period and
decay more slowly.

As can be seen most clearly for the spin-$2$ massive branch, the
numerical uncertainty increases as $\alpha$ decreases, precisely in
the regime that is most relevant from the perspective of an effective
field theory (EFT). In this range, directly determining whether
$\operatorname{Im}(\omega)$ remains negative becomes numerically
less reliable. It is therefore useful to reformulate the stability analysis
in terms of the possible existence of a marginal mode.

Following the static-mode criterion introduced immediately
before Sec.~8.1, we search for a nontrivial static solution
of the radial perturbation equations that is regular at the
event horizon and decays at spatial infinity. Such a solution
identifies a candidate threshold of instability and satisfies
\begin{align}
\operatorname{Im}(\omega)=0,
\qquad
\operatorname{Re}(\omega)=0,
\end{align}
see, for example, Ref.~\cite{Ganguly:2017ort}. Consequently,
if an instability were present, there would exist a value of
$\alpha$ for which the boundary-value problem admits a solution
with $\omega=0$. Instead of following the quasinormal frequency
until its imaginary part changes sign, we therefore fix $\omega=0$
and search directly for values of $\alpha$ satisfying the required
boundary conditions.

\begin{figure}[H]
\centering
\includegraphics[width=0.45\linewidth]{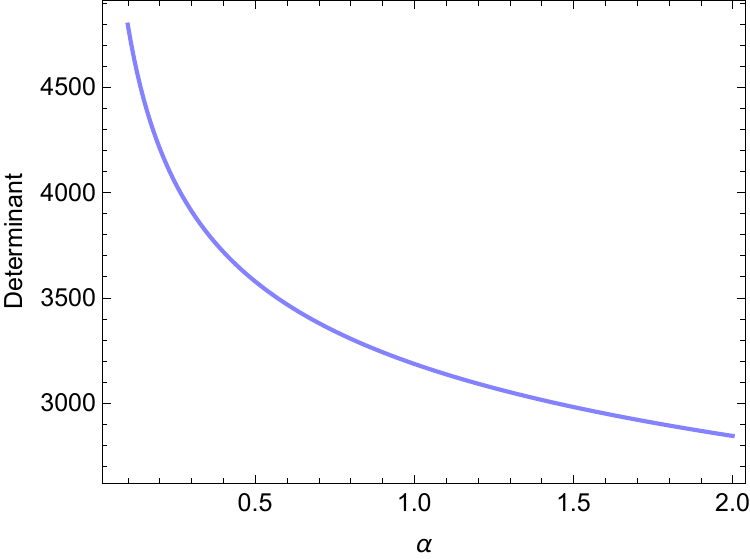}
    \caption{Determinant defined in Eq.~\eqref{det:A}, evaluated at
    $\omega=0$ as a function of $\alpha$ for $\ell=2$. A static mode
    satisfying the boundary conditions would correspond to a zero of
    the determinant. No such zero is found in the explored range.}
    \label{fig:vecSalpha}
\end{figure}

Using the pseudospectral collocation method introduced above, this
problem reduces to searching for zeros of the determinant defined
in Eq.~\eqref{det:A}. We have carried out this analysis down to
$\alpha=10^{-5}$ and found no value of $\alpha$ for which the
determinant vanishes, as shown in Fig.~\ref{fig:vecSalpha}. Hence,
no instability is found in the explored range.
In conclusion, the vector sector contains three QNM branches. One is
the standard massless spin-$2$ mode of GR, which decouples for
arbitrary values of $\alpha$. The other two correspond to the
spin-$2$ and spin-$1$ vector components of the massive graviton and
reduce, in the large-$\alpha$ limit, to the corresponding massless
spectra. All three branches are stable in the explored range. For
the two massive branches, increasing the graviton mass leads to
larger oscillation frequencies and longer damping times.

\subsubsection{Quasibound states for Schwarzschild background}
\label{sec88}

In this section, we study the QBSs, defined by solutions that decay
exponentially at spatial infinity. Numerically, we find that these
modes have an imaginary part extremely close to zero, which means
that they are very long-lived. As a result, it is difficult to draw a
firm conclusion about their stability from a direct computation of
the spectrum alone. We will return to this issue below.

\begin{figure}[H]
\centering
\includegraphics[width=0.85\linewidth]{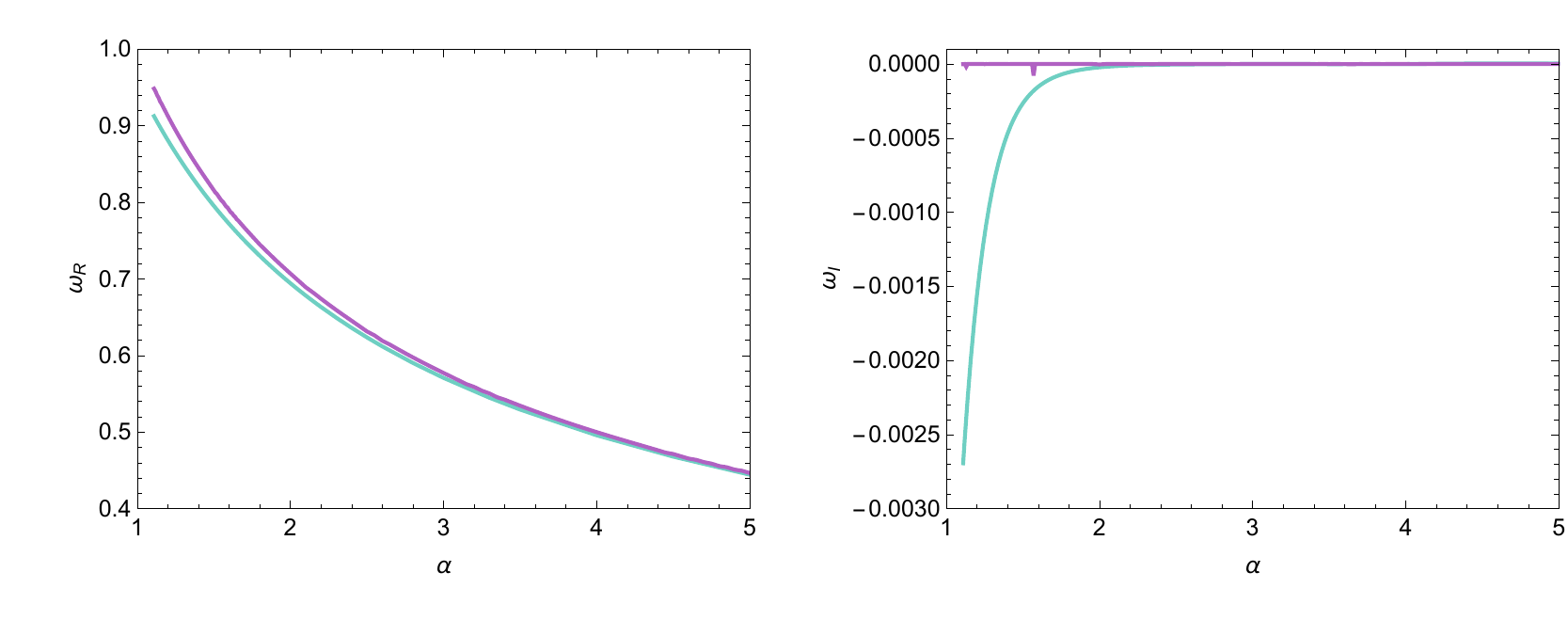}
\caption{Real and imaginary parts of the QBS frequencies for $\ell=2$
as functions of $\alpha$, with $\gamma=1$. The two real branches
converge to $\sqrt{\gamma/\alpha}$ in the large-$\alpha$ limit, while
the imaginary part tends to zero, as expected from the limiting
behaviour of the quasibound states \eqref{eq:limitQBS}.}
\label{fig:vecQBSalpha}
\end{figure}

For $\ell=2$, we find two QBS branches, shown in
Fig.~\eqref{fig:vecQBSalpha}. According to Eq.~\eqref{eq:decay},
the existence of a quasibound state requires
\begin{align}
\omega_R < m_2 = \sqrt{\frac{\gamma}{\alpha}} \, .
\end{align}
Moreover, in the small-mass regime, corresponding to large values
of $\alpha$, the QBS are expected to disappear continuously. This
means that their frequency should approach the threshold for the
existence of bound states, namely
\begin{align}
\label{eq:limitQBS}
\lim_{\alpha \to \infty} \frac{\omega}{m_2} = 1\,.
\end{align}
This is precisely what we observe numerically, as shown in
Fig.~\eqref{fig:vecQBSalpha}.
As can be seen in Fig.~\eqref{fig:vecQBSalpha}, two QBS branches are
present. We were able to compute them reliably down to $\alpha=1.1$.
For smaller values of $\alpha$, numerical instabilities in the code
become dominant, making the extraction of these modes difficult. On
the other hand, for larger values of $\alpha$, we were able to follow
the modes up to $\alpha=50$ without detecting any instability.
However, one of the two branches has an imaginary part so small that
determining its stability directly remains numerically challenging.

\begin{figure}[H]
\centering
\includegraphics[width=0.45\linewidth]{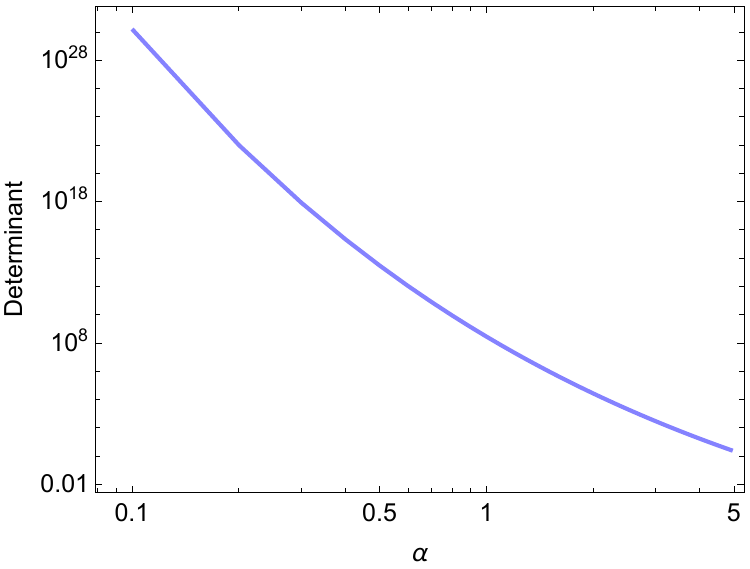}
\caption{Determinant of the matrix in Eq.~\eqref{det:A} evaluated at
$\omega=0$, as a function of $\alpha$ for $\ell=2$. A zero of the
determinant would indicate the existence of a marginally unstable mode.}
    \label{fig:vecQBSomega}
\end{figure}

As in the QNM analysis, a possible instability would appear when
the imaginary part of the frequency crosses zero. In the asymptotically
flat case, this also implies that the real part must vanish. Therefore, if
such an instability exists for some value of $\alpha$, it should be
associated with a static mode with $\omega = 0$.
We can therefore reformulate the problem by setting $\omega=0$
and studying the determinant of the matrix in Eq.~\eqref{det:A}.
An instability would be signaled by a value of $\alpha$ for which
this determinant vanishes. As shown in Fig.~\eqref{fig:vecQBSomega},
the determinant never reaches zero. We have carried out this analysis
up to $\alpha=50$ without finding any sign of instability.

\subsubsection{Schwarzschild--anti-de Sitter spacetime}
\label{sec89}

For the SAdS background, we consider the metric function
(\ref{Ar})
\begin{align}
A(r)\,=\,B(r)\,=\,1-\frac{r_s}{r}-\frac{\Lambda}{3\gamma}r^2\,,
\end{align}
where the parameter $r_s$ is fixed by specifying the position of the
event horizon, $A(r_{\mathrm H})=0$. Because of the asymptotically
AdS behaviour of the spacetime, the relevant modes are QNMs, defined
by imposing ingoing boundary conditions at the horizon and vanishing
perturbations at the AdS boundary.

We compute the QNM spectrum using the series method described in
Sec.~\ref{section:seriesAdS}, applied to the equation-level system
\eqref{eq-lvl-matrix}.
In the presence of a cosmological constant, the masses of the
additional scalar and spin-$2$ modes are given by
\cite{Tekin:2016vli}
\begin{align}
m_0^2 &=\frac{\gamma}{2(3\beta-\alpha)}
\\
m_2^2 & = \frac{\gamma}{\alpha}
- \frac{2\Lambda}{\gamma}\Bigl(1 - \frac{4\beta}{\alpha}\Bigr)\,.
\label{m02}
\end{align}
In the notation used here, the conserved Deser--Tekin energy of the
asymptotically SAdS black-hole solution relative to the AdS vacuum is
\begin{align}
E_{\mathrm{DT}}
    & =
8\pi \gamma r_s
\Big[1-\frac{2\Lambda}{\gamma^2}(\alpha-4\beta) \Big]
= 8\pi \alpha r_s m_2^2 \, .
\label{eq:E_DT}
\end{align}
Therefore, for $\alpha>0$ and $r_s>0$, the positivity of $m_2^2$ is
equivalent to the positivity of $E_{\mathrm{DT}}$ \cite{Deser:2002jk}.

The system in Eq.~\eqref{eq-lvl-matrix} shows that the fields
$(\Phi_2,\Phi_3)$ form a closed subsystem, independent of $\Phi_1$.
The mode associated with $\Phi_1$ corresponds to the Regge--Wheeler
mode of GR, as verified numerically. Therefore, the additional vector
modes associated with the massive graviton can be studied by
restricting the analysis to the two fields $(\Phi_2,\Phi_3)$,
satisfying
\begin{align}
\bm{\Phi}''(r_*)
+ \bigl[\omega^2 \mathbb{I}_{\,\,2} - \mathbf{V}(r)\bigr]
\,\bm{\Phi}(r_*) = 0\,,
\end{align}
where $\bm{\Phi}^T = (\Phi_2, \Phi_3)$ \ and \
$\mathbf{V}$ is given by the matrix
\begin{align}
\label{eq:V113}
\mathbf{V}(r)
= \Bigl(1-\frac{r_s}{r}-\frac{\Lambda r^2}{3\gamma}\Bigr)
\begin{pmatrix}
\frac{\lambda+4}{r^2}-\frac{8r_s}{r^3}
+ m_2^2-\frac{2\Lambda}{3\gamma} & (\lambda-2)\frac{2r-3r_s}{r^3}
\\
\frac{2}{r^2}   &    \frac{\lambda-2}{r^2}
+ \frac{r_s}{r^3}+m_2^2-\frac{2\Lambda}{3\gamma}
\end{pmatrix}\,,
\end{align}
with $\lambda=\ell(\ell+1)$. At the AdS boundary, the two equations
decouple, and the asymptotic potential is governed by the shifted
mass parameter
\begin{align}
m_2^2 - \frac{2\Lambda}{3\gamma}\,.
\label{m2La}
\end{align}
It is easy to see that this contribution follows directly from the
curvature-dependent term in the Lichnerowicz operator. Indeed, since
$\delta R=0$ in the odd-parity sector, the asymptotic perturbation
equation takes the form
\begin{align}
\Big(
\Box
- m_2^2-\frac{2\Lambda}{3\gamma}
\Big) \delta R^\mu{}_\nu
\,\simeq \,0\,.
\end{align}
Thus, the spectrum depends on the quadratic couplings only through
$m_2$.

\begin{figure}[H]
    \centering
\includegraphics[width=0.95\linewidth]{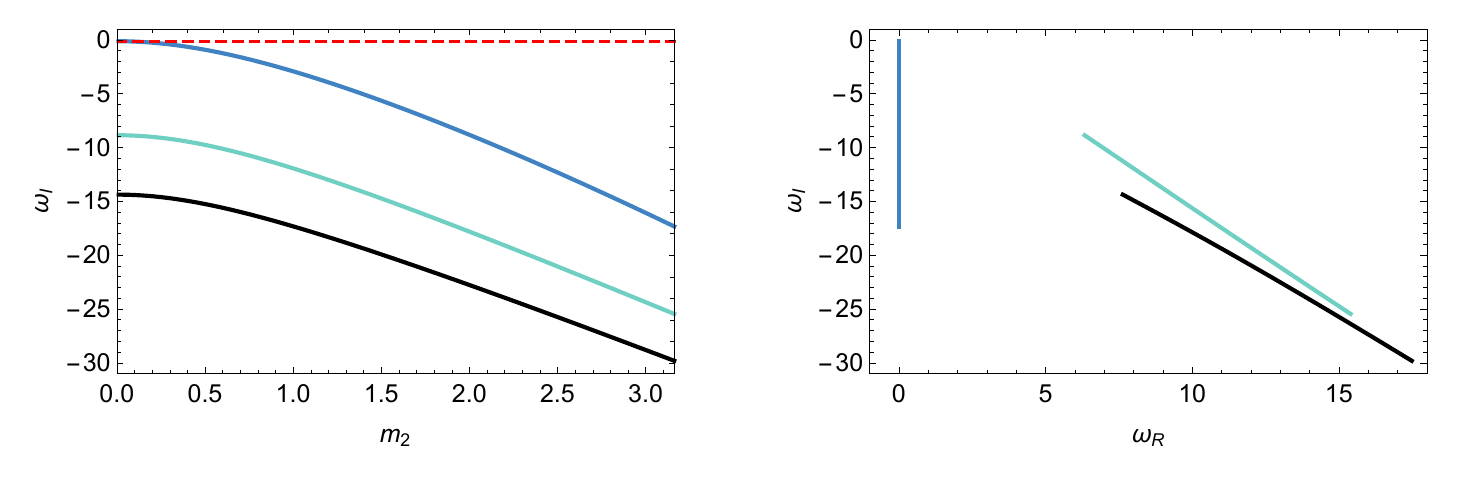}
\caption{Odd-parity QNM spectrum of the SAdS background for
$\ell=2$, $r_{\mathrm H}=10$, $\gamma=1$, and $\Lambda=-1$.
The dashed red curve denotes the Regge--Wheeler branch. The blue and green
branches approach the fundamental and first excited massless helicity-$2$
modes as $m_2^2\to0$, while the black branch approaches the fundamental
helicity-$1$ Proca mode. The right panel shows the corresponding trajectories
in the complex-frequency plane.}
\label{fig:vecAdS}
\end{figure}

The relevant QNM branches are shown in Fig.~\ref{fig:vecAdS}.
In all numerical computations, we set
\begin{align}
    \ell=2,
    \qquad
    r_{\mathrm H}=10,
    \qquad
    \gamma=1,
    \qquad
    \Lambda=-1 \, .
\end{align}
The Regge--Wheeler mode, corresponding to the GR branch, is displayed
together with three representative branches obtained from the coupled
subsystem in Eq.~\eqref{eq:V113}. Since the latter depend on $m_2$,
they are associated with the vector-sector degrees of freedom of the
massive graviton. Among the displayed massive branches, one is purely
damped, with $\omega_R=0$, while the others have non-vanishing real
parts. All of them satisfy $\omega_I<0$ in the investigated range,
and no odd-parity instability is found.

It is worth noting that
purely damped modes are not specific to the present theory. They
also occur in the gravitational spectrum of SAdS black holes in GR
\cite{Cardoso:2001bb}, in charged SAdS black holes
\cite{Berti:2003ud}, and in AdS black-brane backgrounds
\cite{Starinets:2008fb}.

The interpretation of the massive branches becomes particularly
clear in the massless limit,
$m_2^2 \rightarrow 0$.
Using the expression (\ref{m02}) for $m_2^2$, this limit corresponds
to
\begin{align}
\alpha
 = 4\beta+\frac{\gamma^2}{2\Lambda} \, .
 \label{eq:limit}
\end{align}
For $\alpha=3\beta$, the previous equation defines the critical gravity of Ref.~\cite{Lu:2011zk}, where the energy~\eqref{eq:E_DT} and the entropy of the SAdS black hole vanish and the massive spin-2 modes are replaced by logarithmic modes of spin-2 and Proca type~\cite{Bergshoeff:2011ri}; we do not study the critical theory itself, only the limit $m_2^2\to0^+$.

In the limit \eqref{eq:limit}, the
St\"uckelberg decomposition of the massive spin-$2$
field yields a massless spin-$2$ field together with a Proca field
with mass squared
\begin{align}
    \mu^2=-\frac{2\Lambda}{\gamma} \, ,
\end{align}
while the helicity-$0$ degree of freedom does not contribute to the
 vector sector \cite{Hinterbichler:2011tt}. In the notation used
 here, the corresponding decoupling-limit action takes the form
\begin{align}
  S   =  \int d^4x     \left[ \mathcal{L}_{m=0}  + \sqrt{-g}
 \left(-\frac{1}{4}F_{\mu\nu}F^{\mu\nu}
+ \frac{\Lambda}{\gamma}A^\mu A_\mu
 \right)    \right] \, .
\end{align}

Consequently, in the limit $m_2^2\rightarrow 0$, the vector-sector
spectrum associated with the massive graviton must approach the
union of the massless helicity-$2$ and helicity-$1$ spectra. However,
the ordering of these modes according to their damping rates cannot
be inferred without a direct numerical calculation. We find that two
of the branches represented in Fig.~\ref{fig:vecAdS} approach, in
the massless limit, the fundamental and first excited modes of the
massless helicity-$2$ sector. A further branch, which is more strongly damped, approaches
\begin{align}
    \omega_R\simeq 7.63407\,,\qquad  \omega_I\simeq - 14.3846 \, ,
\end{align}
corresponding to the fundamental mode of a Proca field propagating
on the SAdS background.

The vector perturbation equation for a Proca field on a SAdS
background is given by \cite{Ueda:2018xvl}
\begin{align}
\frac{d^2\psi}{dr_*^2} +
\Big[ \omega^2 - A(r) \Big(\frac{\ell(\ell+1)}{r^2} + \mu^2
\Big) \Big] \psi(r) =0 \, .
\end{align}
For the normalization used in our numerical analysis,
\begin{align}
    \mu^2=-\frac{2\Lambda}{\gamma}=2 \, ,
\end{align}
in agreement with the Proca mode identified in the massless limit.

\subsection{Stability of the scalar perturbations}
\label{sec810}

Let us analyse the stability of the  $\ell=0$ scalar modes in the
Schwarzschild and Schwarzschild -- AdS spacetimes.

\subsubsection{\texorpdfstring{Schwarzschild spacetime for $\ell=0$}
{Schwarzschild spacetime for ℓ=0}}
\label{sec8101}

We first consider the monopole sector, namely the mode with $\ell=0$, of Schwarzschild
perturbations governed by the equations derived in Sec.~\ref{secl=0}.
Although this sector belongs to the scalar decomposition of the
perturbations, its dynamics is controlled by the mass $m_2$ of the
additional spin-$2$ degree of freedom. The stability properties
depend crucially on the boundary conditions imposed at spatial
infinity.

\begin{figure}[H]
    \centering
\includegraphics[width=0.90\linewidth]{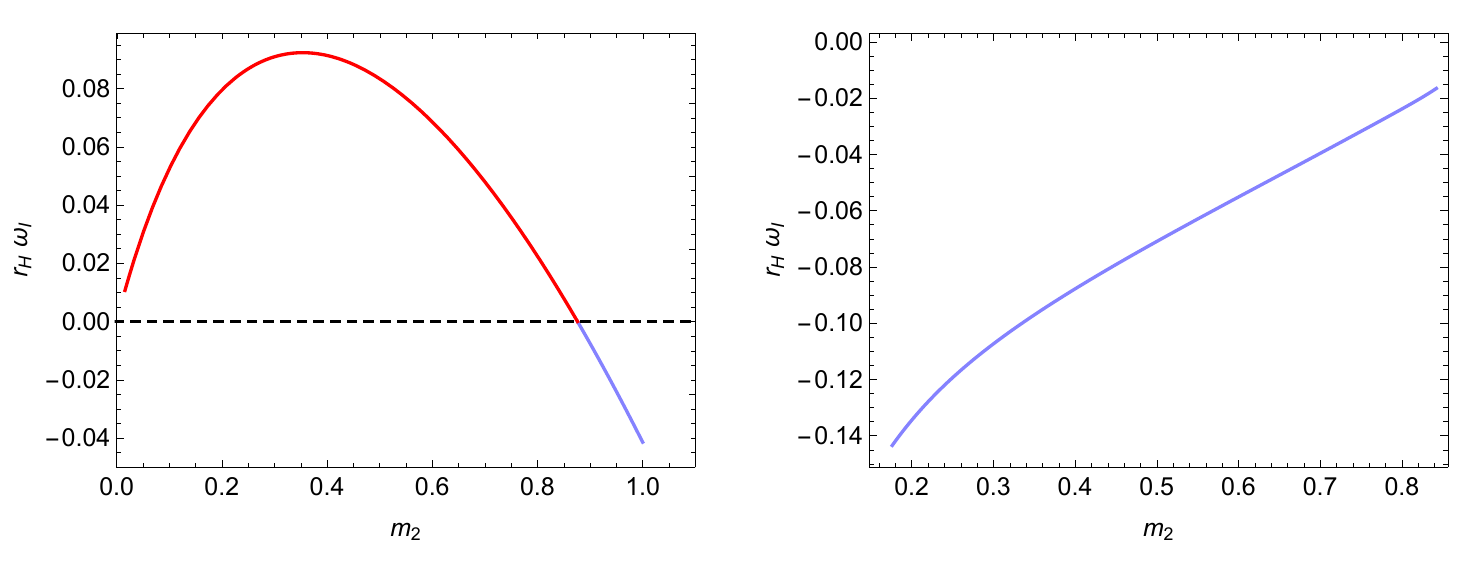}
\caption{Imaginary part of the frequency in the $\ell=0$ monopole
sector of the Schwarzschild background as a function of the
dimensionless mass parameter $r_{\mathrm H}m_2$. The left panel
corresponds to QBS boundary conditions and exhibits a purely
imaginary unstable branch for $r_{\mathrm H}m_2<0.876$, with
the threshold mode at $\omega=0$. The right panel corresponds to
QNM boundary conditions and shows a stable branch, with
$\omega_I<0$, throughout the investigated range.}
\label{fig:scal0}
\end{figure}

For QBS boundary conditions, the perturbation is required to be
ingoing at the horizon and exponentially decaying at infinity. As
shown in the left panel of Fig.~\ref{fig:scal0}, we find a purely
imaginary mode which becomes unstable for
\begin{align}
r_{\mathrm H}\, m_2 \,< \,0.876 \, .
\end{align}
As $m_2\rightarrow0$, the unstable mode approaches the frequency $\omega=0$ and disappears from the spectrum.

This instability is the monopole instability associated with the
massive spin-$2$ mode. It is the four-dimensional counterpart
of the Gregory--Laflamme instability \cite{gregory} and has been
previously found in the analysis of massive spin-$2$ fields around
Schwarzschild black holes and in fourth-order gravity
\cite{Brito:2013wya,Myung:2013doa}. In particular, the critical value
obtained numerically here agrees with the known threshold for the
onset of the spherically symmetric massive spin-$2$ instability.

The situation is different when QNM boundary conditions are imposed.
In this case, the perturbation is ingoing at the horizon and outgoing
at spatial infinity. As shown in the right panel of
Fig.~\ref{fig:scal0}, the corresponding mode remains stable
throughout the range considered, with $\om_I<0$ and a non-vanishing
real part. In the massless limit, this branch approaches the
fundamental QNM of a massless spin-$0$ field propagating on the
Schwarzschild background. This mode was first obtained in
Ref.~\cite{Ferrari:1984zz}; numerically, its frequency is
\cite{Berti:2009kk}
\begin{align}
r_{\mathrm H}\,\omega_R \,\simeq\, 0.22\,,\qquad r_{\mathrm H}\,\omega_I \,\simeq\,-0.21 \, .
\end{align}
Thus, the $\ell=0$ sector exhibits two distinct behaviours depending
on the boundary conditions. The QBS problem contains the unstable
massive spin-$2$ monopole branch, while the QNM problem yields
a stable oscillatory branch which continuously approaches the
massless spin-$0$ Schwarzschild mode as $m_2\rightarrow0$.

\subsubsection{\texorpdfstring{Schwarzschild--anti-de Sitter spacetime for $\ell=0$}
{Schwarzschild--anti-de Sitter spacetime for ℓ=0}}
\label{sec8102}

We now consider the monopole sector of the SAdS background.
The potential \eqref{eq:V2AdS} depends on the quadratic couplings
only through $m_2^2$
\begin{align}
V_2(r)
&
\,=\,
A(r)
\bigg[
m_2^2 - \frac{2 \Lambda}{3 \gamma}+\frac{6 r-17 r_s}{r^3}
- \frac{81\gamma^2 r_s^2\left(m_2^2 r^3-2 r
+ 3 r_s\right)}{r^3\left[
3\gamma\left(m_2^2 r^3+r_s\right)
- 2 \Lambda r^3 \right]^2}
+\frac{9  \gamma r_s
\left(2 m_2^2 r^3-8 r+15 r_s\right)}{r^3 [3 \gamma
\left(m_2^2 r^3+r_s\right) - 2 \Lambda r^3] }\bigg]\,.
\label{eq:V2Adsl=0}
\end{align}
At fixed $m_2^2$, the massive spin-2 monopole equation
coincides with that of the Einstein--Weyl specialization
$\alpha=3\beta$, allowing a direct comparison with
Ref.~\cite{Myung:2013bow}. The general quadratic theory
additionally contains the scalaron, whose contribution
to monopole stability is analyzed separately.

For the numerical determination of the modes by means of a Frobenius
expansion around the horizon, one must take into account the analytic
structure of the potential in the complexified radial coordinate. We
introduce
\begin{align}
    z=1-\frac{r_{\mathrm H}}{r},
    \label{eq:maprz}
\end{align}
so that the event horizon is located at $z=0$, whereas the AdS boundary
corresponds to $z=1$. Using $A(r_{\mathrm H})=0$, the SAdS mass
parameter is
\begin{align}
r_s = r_{\mathrm H}\Big(1 - \frac{\La r_{\mathrm H}^2}{3\ga} \Big).
\end{align}
The additional poles of the potential \eqref{eq:V2Adsl=0} originate from the factor
\begin{align}
\mathcal{D}(r)
 =   3\gamma\left(m_2^2r^3+r_s\right)-2\Lambda r^3.
\end{align}
In terms of $z$, this factor can be written as
\begin{align}
\mathcal{D}(z)  =
\frac{3\gamma r_{\mathrm H}}{(1-z)^3}
\left[ \Big(m_2^2-\frac{2\Lambda}{3\gamma}\Big)r_{\mathrm H}^2
+ \Big(1-\frac{\Lambda r_{\mathrm H}^2}{3\gamma}\Big)(1-z)^3
\right].
\end{align}
For $\Lambda<0$, $\gamma>0$ and $m_2^2>2\Lambda/(3\gamma)$, this
denominator does not vanish on the physical interval $0\leq z<1$.
Thus, it does not introduce any singularity in the exterior real
domain. Nevertheless, it possesses complex zeros which are relevant
for a series expansion centered at the horizon. Defining
\begin{align}
a^3 \, = \,
\Big(1 - \dfrac{\Lambda r_{\mathrm H}^2}{3\gamma}\Big)^{-1}
\Big(m_2^2-\dfrac{2\Lambda}{3\gamma}\Big)\,r_{\mathrm H}^2,
\end{align}
the three zeros of $\mathcal{D}(z)$ are
\begin{align}
z_0 = 1+a
\qquad
\mbox{and}
\qquad
z_{\pm} = 1 - \frac{a}{2}\pm \frac{\sqrt{3}i}{2}a \,.
\end{align}
The complex-conjugate pair is the closest one to the horizon
expansion point, with
\begin{align}
\left|z_{\pm}\right|^2=1-a+a^2.
\end{align}
Since the AdS boundary is located at unit distance from the expansion
point, a single Frobenius series around $z=0$ can be evaluated directly
at $z=1$ only if these additional singularities lie outside the unit
disk. This requires
\begin{align}
\left|z_{\pm}\right|>1
\qquad
\Longleftrightarrow
\qquad
a>1
\end{align}
or, equivalently,
\begin{align}
r_{\mathrm H}^2
\Big(m_2^2-\frac{\Lambda}{3\gamma} \Big)>1
\qquad
\Longrightarrow
\qquad
r_{\mathrm H} > \sqrt{\frac{3\gamma}{3\gamma m_2^2-\Lambda}}\,.
\label{eq:HHconvergence}
\end{align}

The remaining complex zeros associated with the SAdS  factor $A(r)$
do not impose an additional restriction.
Accordingly, whenever condition~\eqref{eq:HHconvergence} is
satisfied, we determine the modes by means of a Frobenius expansion
about the horizon. When this condition is violated, the
horizon-centered series cannot be continued up to the AdS boundary,
and we instead solve the radial equation by numerical integration
along the real exterior interval.

\begin{figure}[H]
    \centering
    \includegraphics[width=0.45\linewidth]{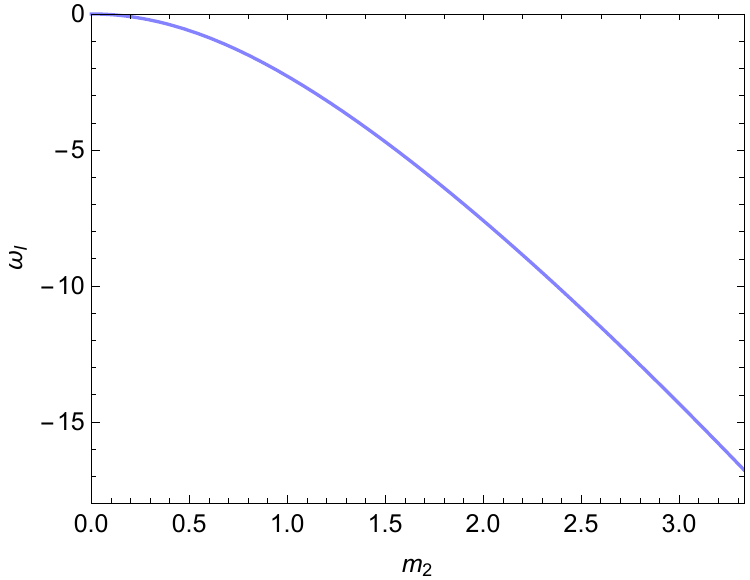}
\caption{
Imaginary frequency component $\omega_I$ of the nonoscillatory $\ell=0$ mode for the
SAdS background as a function of the mass parameter $m_2$, for
$r_{\mathrm H}=10$, $\gamma=1$, and $\Lambda=-1$. The mode
satisfies $\omega_I<0$ over the explored range; hence, no monopole
instability is found for this large-black-hole configuration.}
\label{fig:scaAdS}
\end{figure}

In Fig.~\ref{fig:scaAdS}, which was obtained by using the series
method, we display the imaginary part of the fundamental monopole
mode as a function of $m_2$ for a large SAdS black hole with
$r_{\mathrm H}=10$, setting $\Lambda=-1$ and $\gamma=1$.
Over the entire range considered, the frequency is purely imaginary,
with $\omega_R=0$ and $\omega_I<0$ for $m_2>0$. The mode is
therefore damped, and no monopole instability is present for this
large-black-hole configuration. Moreover, as $m_2\to0$, the imaginary
part approaches zero, consistently with the existence of the neutral
static mode at $m_2=0$.
Since the mode remains purely imaginary, the threshold between
stable and unstable configurations is reached when its imaginary
part vanishes, namely at $\omega=0$. This occurs because the
monopole instability found in this sector is of Gregory--Laflamme
type, for which the marginal configuration is static. We therefore
determine the threshold by restricting the following analysis to
static perturbations, $\omega=0$, and finding the marginal-stability curve in the parameter space $(r_{\mathrm H},m_2)$.

A marginal mode is identified as a nontrivial static solution that is
regular at the event horizon and satisfies the normalizable,
vanishing boundary condition at the AdS boundary. We begin by
analysing the special case $m_2=0$, for which the static radial
equation simplifies and can be solved analytically. We write
\begin{align}
\chi_2(t,r)=\psi(r)=\psi(z).
\end{align}
Using Eq. \eqref{eq:maprz} and setting $\Lambda=-1$, $\gamma=1$, the radial equation
\eqref{eq:chi2master} takes the form
\begin{align}
\label{eq:212}
p_2(z)\psi''(z)+p_1(z)\psi'(z)+p_0(z)\psi(z)=0\,.
\end{align}
The explicit form of the coefficients $p_i(z)$ can be found in
Appendix~\ref{app:coeffpi}.

Near the AdS boundary, namely $z\rightarrow 1$, the leading-order radial equation
admits solutions of the form
\begin{align}
\psi(z) \sim (1-z)^{-1},
\qquad
\psi(z) \sim (1-z)^2.
\end{align}
The first branch diverges at the AdS boundary and must be discarded,
while the second branch is regular and vanishes as $z\to1$. We
therefore impose the latter boundary condition and write
\begin{align}
\psi(z)  =  \sum_{n=0}^{\infty}a_n(1-z)^{n+2}.
\end{align}
Substitution into the radial equation gives
\begin{align}
& a_{3n}   =   a_0
\Big(  - \frac{3+r_{\mathrm{H}}^2}{2r_{\mathrm{H}}^2} \Big)^n,
\qquad n=0,1,2,\ldots,
\nn
\\
& a_{3n+1}=a_{3n+2}=0.
\end{align}
The series can then be resummed, yielding
\begin{align}
\psi(z)  =   a_0\,
    \frac{(1-z)^2}{
    1+\dfrac{3+r_{\mathrm{H}}^2}{2r_{\mathrm{H}}^2}(1-z)^3}\,\,.
\end{align}
Fixing the normalization at the horizon according to
\begin{align}
    \psi(0)=1,
\end{align}
we obtain
\begin{align}
\label{eq:218}
    \psi(z)
    =
    \frac{
    3\left(1+r_{\mathrm{H}}^2\right)(1-z)^2
    }{
    2r_{\mathrm{H}}^2+
    \left(3+r_{\mathrm{H}}^2\right)(1-z)^3
    }.
\end{align}
Equivalently, in the original radial coordinate,
\begin{align}
\psi(r) =   \frac{
    3\left(1+r_{\mathrm{H}}^2\right)r}{
    2r^3 + 3r_{\mathrm{H}} + r_{\mathrm{H}}^3}.
\label{eq:exactpsi}
\end{align}
This solution is regular at the event horizon and vanishes at the AdS
boundary for any $r_{\mathrm{H}}>0$.


The nature of this zero mode can be identified by considering an
infinitesimal variation of the Schwarzschild parameter $r_s$,
\begin{align}
r_s\rightarrow r_s+\delta r_s,
\qquad
\delta A(r)=-\frac{\delta r_s}{r}.
\end{align}
In the coordinates used here, this variation modifies only the
$tt$ and $rr$ components of the metric. Therefore,
\begin{align}
    H_0=H_2=\frac{\delta r_s}{rA},
    \qquad
    H_1=K=0,
    \qquad
    \delta R=0.
\end{align}
Using the definitions of the gauge-invariant variables (\ref{gaugeinv1},\ref{gaugeinv2},\ref{eq:gauge3}), one obtains
\begin{align}
    \phi=-\frac{2\delta r_s}{r^2A}.
\end{align}
At $m_2=0$, Eq.~\eqref{transformationXi} then gives, for
$\Lambda=-1$ and $\gamma=1$,
\begin{align}
\chi_2^{(\delta r_s)}  \,=\,  - \,
\frac{6 r \delta r_s}{\al \big[2r^3
+ r_{\mathrm{H}}(3+r_{\mathrm{H}}^2)\big]}.
\end{align}
This has the same radial dependence as the static solution obtained
above. Hence, the zero mode at $m_2=0$ corresponds to an
infinitesimal displacement along the SAdS family, rather than to the
onset of an instability. To determine how the marginal condition
($\omega=0$) is lifted for the massive monopole mode, we expand
the static radial equation for small $m_2$
\begin{align}
\psi\,=\, \psi_0+m_2^2\psi_1+\mathcal{O}(m_2^4),
\end{align}
Here $\psi_0$ is the exact zero mode in Eq.~\eqref{eq:218},
and the expansion is performed at fixed $r_{\mathrm H}$.
We denote by $\mathcal{L}_0$ the operator in Eq.~\eqref{eq:212}.
The mass dependence enters only through the coefficient
$p_0$, which follows from the potential in Eq.~\eqref{eq:V2Adsl=0}:
\begin{align}
p_0(z;m_2^2)
=
-\frac{9r_{\mathrm H}^2}{z}\,
V_2\!\left(\frac{r_{\mathrm H}}{1-z};m_2^2\right).
\end{align}
Its zero-mass value, $p_0(z;0)=p_0(z)$, is given in
Appendix~\ref{app:coeffpi}. The first-order source is therefore
\begin{align}
S(z)=
\psi_0(z)
\left.
\frac{\partial p_0(z;m_2^2)}{\partial m_2^2}
\right|_{m_2^2=0}.
\end{align}
At first order, the equation takes the form
\begin{align}
\label{eq:227}
\mathcal{L}_0[\psi_1] + \mathcal{S}(z)=0,
\end{align}
Introducing
\begin{align}
    q(z)
    =
    3(1-z)^2
    +r_{\mathrm H}^2\left(3-3z+z^2\right),
    \qquad
    \rho(z)=z\,q(z),
\end{align}
the zeroth-order operator can be brought to self-adjoint form,
\begin{align}
\frac{1}{q(z)}\mathcal{L}_0[\psi]
=   \frac{d}{dz}\left[\rho(z)\psi'(z)\right]
+ \frac{p_0(z)}{q(z)}\psi(z).
\end{align}
Since $\mathcal{L}_0[\psi_0]=0$, multiplying Eq.~\eqref{eq:227}
by $\psi_0(z)/q(z)$ and integrating by parts gives
\begin{align}
    \left[
    \rho\left(\psi_0\psi_1'-\psi_0'\psi_1\right)
    \right]_{0}^{1}
    +
    \int_0^1 dz\,
    \frac{\psi_0(z)\mathcal{S}(z)}{q(z)}
    =0.
\end{align}
The boundary term vanishes when $\psi_1$ is regular at the horizon
and normalizable at the AdS boundary. Therefore, the existence of a
first-order correction satisfying the same boundary conditions
requires
\begin{align}
    \int_0^1 dz\,
    \frac{\psi_0(z)\mathcal{S}(z)}{q(z)}
    =0.
\end{align}
Substituting the explicit solution $\psi_0$ and the source
$\mathcal{S}(z)$, this condition can be evaluated analytically and reduces to
\begin{align}
    \frac{1-r_{\mathrm H}^2}{12r_{\mathrm H}^2}=0.
\end{align}
This condition is satisfied only for
\begin{align}
    r_{\mathrm H}=1.
\end{align}
Hence, under the assumed perturbative expansion in $m_2^2$, the
static marginal branch reaches the limit $m_2\to0$ at
$r_{\mathrm H}=1$. To determine the behaviour of the mode on
either side of this point, we retain its frequency. Since the
relevant mode is purely imaginary, we write
\begin{align}
    \omega=i\Omega,
\end{align}
where $\Omega>0$ corresponds to an instability. Factoring out
the ingoing horizon behaviour according to
\begin{align}
    \chi_2(t,r)=e^{\Omega(t+r_\star)}\psi(r),
\end{align}
the radial equation becomes
\begin{align}
    \frac{d^2\psi}{dr_\star^2}
    +2\Omega\frac{d\psi}{dr_\star}
    -V_2(r;m_2)\psi=0.
\end{align}
Expanding around the exact zero mode $\psi_0$ obtained at
$m_2=\Omega=0$ and projecting the equation at first order onto
$\psi_0$ gives
\begin{align}
\Omega   =   - m_2^2
    \int_{r_{\mathrm H}}^{\infty}
    \frac{dr}{A(r)}
    \left.
    \frac{\partial V_2}{\partial m_2^2}
    \right|_{m_2=0}
    \psi_0^2(r).
\end{align}
For the potential \eqref{eq:V2AdS}, this integral can be evaluated
exactly:
\begin{align}
\int_{r_{\mathrm H}}^{\infty}
\frac{dr}{A(r)}
\left.
\frac{\partial V_2}{\partial m_2^2}
\right|_{m_2=0}
\psi_0^2(r)   =   \frac{r_{\mathrm H}^2-1}{4r_{\mathrm H}}.
\end{align}
Consequently,
\begin{align}
\omega   \, = \,  \frac{i m_2^2}{4r_{\mathrm H}}
\left(1-r_{\mathrm H}^2\right)
+ \mathcal{O}(m_2^4).
\label{omega}
\end{align}
Therefore, for sufficiently small but nonvanishing $m_2$, the
monopole mode is unstable for $r_{\mathrm H}<1$ and damped
for $r_{\mathrm H}>1$, while $r_{\mathrm H}=1$ corresponds to
the marginal limit.

\begin{figure}[H]
    \centering
\includegraphics[width=0.5\linewidth]{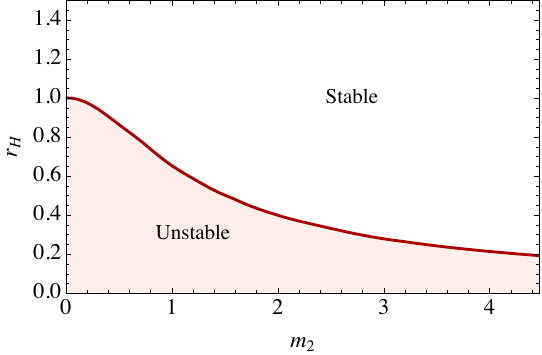}
\caption{Marginal-stability curve for the massive spin--2 monopole
sector of Schwarzschild--AdS, in units such that $-\Lambda/\gamma=1$.
For $m_2^2>0$, the region below the red curve is unstable, whereas
the region above it is stable. The marginal curve approaches
$r_{\mathrm H}=1$ in the limit $m_2^2\to0^{+}$, corresponding
 to $r_{\mathrm H}=\sqrt{-\gamma/\Lambda}$ in generic units.}
\label{fig:scalarSAdScrit}
\end{figure}

This limiting radius also separates the small and large
SAdS branches, whose horizon radii lie below and above it,
respectively. For finite $m_2$, the marginal-stability curve is obtained directly
from the static equation, rather than by computing the full
quasinormal-mode spectrum. For each value of $m_2$, we construct
the solution regular at the event horizon and the normalizable
solution at the AdS boundary, and integrate both solutions towards
an intermediate matching point (usually $z=1/2$). The existence of
a static mode is determined by the vanishing of their Wronskian.
This two-sided matching method is used throughout the parameter
space, since the Frobenius expansion about the horizon does not
converge up to the AdS boundary in part of the region of interest.
The resulting curve, shown in Fig.~\ref{fig:scalarSAdScrit},
separates the unstable and stable regions of the massive
spin-2 monopole sector and approaches $r_{\mathrm H}=1$
as $m_2\to0^{+}$. For finite $m_2$, the dynamical threshold
lies within the small-black-hole branch, so the stable
region also includes part of this branch.

Restoring the original units, the endpoint of the
marginal curve is
\begin{align}
\label{ourcondition}
r_{\mathrm H,\mathrm{crit}}(m_2\to 0)
=    \sqrt{-\frac{\gamma}{\Lambda}}.
\end{align}
The corresponding value of the SAdS mass parameter is
\begin{align}
r_{s,\mathrm{crit}}(m_2\to 0)
    =
    \frac{4}{3}
    \sqrt{-\frac{\gamma}{\Lambda}}.
\end{align}
The marginal curve obtained here can be compared with the instability
analysis of Ref.~\cite{Hirayama:2001bi}. Although their original
setting is a five-dimensional AdS black string foliated by
four-dimensional SAdS geometries, the radial equation determining
the threshold mass is the same massive Lichnerowicz equation that
governs the massive spin--2 monopole sector in the present theory.
For the AdS branch, they found that the threshold curve appears to
terminate at
\begin{align}
\label{Hirayama}
r_{\mathrm{H},c}=\frac{L}{\sqrt{3}},
\end{align}
where $L$ is the AdS radius. In their normalization, $L=10$, this
corresponds to $r_{\mathrm{H},c}\simeq 5.77$, or, equivalently, to
the mass parameter $r_{s,c}\simeq 7.7$. In our conventions,
the AdS radius is
\begin{align}
L=\sqrt{-\frac{3\gamma}{\Lambda}}.
\end{align}
Their proposed endpoint \eqref{Hirayama} therefore coincides with
Eq.~\eqref{ourcondition}, obtained here analytically as $m_2\to0$
and confirmed numerically along the marginal curve. This comparison
also shows that the estimate reported in Ref.~\cite{Myung:2013bow},
which considers instability in the range
\begin{align}
    m_2 < \frac{0.85}{r_S},
\end{align}
can describe only the small-black-hole part of the SAdS marginal
curve. It cannot be used as a global instability criterion, since
the AdS curve terminates at
\begin{align}
r_{\mathrm H}   =  \sqrt{-\frac{\gamma}{\Lambda}}.
\end{align}

It is interesting to compare the endpoint of the dynamical instability
with the local thermodynamic stability of the SAdS solution in the
quadratic theory. In the Einstein--Weyl specialization, the heat
capacity was computed in Ref.~\cite{Myung:2013uka}. For the SAdS solution of the general quadratic theory,
with both quadratic couplings retained, the same
calculation gives
\begin{align}
 C_{\mathrm{QG}}
 \,=\,  -\,32\pi^2 \alpha \, m_2^2 r_{\mathrm H}^2
\, \frac{\ga - \La r_{\mathrm H}^2}{\ga + \La r_{\mathrm H}^2}\,.
\end{align}
For the branch with $\alpha m_2^2>0$, its sign is therefore the same
as in Einstein gravity: the small SAdS black holes satisfy
\begin{align}
C_{\mathrm{QG}}<0
    \qquad\Longleftrightarrow\qquad
    r_{\mathrm H}<\sqrt{-\frac{\gamma}{\Lambda}},
\end{align}
whereas the large-black-hole branch has positive heat capacity.

Accordingly, the radius separating black holes with negative
and positive heat capacity,
$r_{\mathrm H}=\sqrt{-\gamma/\Lambda}$, coincides with the
endpoint of the dynamical marginal curve only in the limit
$m_2^2\to0^{+}$. For any
finite $m_2^2>0$, the dynamical instability occupies only a subregion
of the negative-heat-capacity branch,
\begin{align}
r_{\mathrm H}   <    r_{\mathrm H,\mathrm{crit}}(m_2^2)
<    \sqrt{-\frac{\gamma}{\Lambda}}.
\end{align}
Our results agree with Ref.~\cite{Myung:2013uka}, which
found that small SAdS black holes exhibit a massive spin-2
instability only below a finite upper mass at fixed horizon
radius. Here we determine the corresponding marginal curve
in the general quadratic theory and establish its zero-mass
endpoint analytically. This also clarifies the thermodynamic
comparison: for finite $m_2^2>0$, the dynamical threshold
lies below the heat-capacity divergence, so negative heat
capacity is not sufficient to imply instability of the
massive spin-2 monopole.

\subsection{\texorpdfstring{Eikonal stability of even-parity perturbations with $\ell\geq2$}{Eikonal stability of even-parity perturbations with ℓ  ≥ 2}}
\label{sec:even-eikonal-stability}

We now consider the large-$\ell$ limit of the four-field system
\eqref{eq:even-unit-principal-system}. Retaining the leading terms
in $\lambda=\ell(\ell+1)$, the equations reduce to
\begin{align}
&\mathcal D_\ell T = 0,
\label{eq:even-eikonal-T}
\\
&\mathcal D_\ell H
-2\frac{A\lambda}{r^2}
\left(2\widehat W-qT\right) =0,
\label{eq:even-eikonal-H}
\\
&\mathcal D_\ell\widehat W =0,
\label{eq:even-eikonal-W}
\\
&\mathcal D_\ell\widehat F
+\left(2-\frac{3r_s}{r}\right)
\frac{A\lambda}{r^2}
\left(2\widehat W-qT\right) = 0,
\label{eq:even-eikonal-F}
\end{align}
where
\begin{align}
\mathcal D_\ell
= - \partial_t^2+\partial_{r_*}^2
-\frac{A\lambda}{r^2},
\qquad
q = \frac{9(\alpha-2\beta)}{2\alpha}\,.
\label{eq:even-eikonal-operator}
\end{align}

The system has a triangular structure. The fields $T$ and $\widehat W$
evolve independently, whereas they enter the equations for $H$ and
$\widehat F$ only through the combination
\begin{align}
X \,=\, 2\widehat W\,-\,qT.
\label{eq:even-eikonal-X}
\end{align}
Since $T$ and $\widehat W$ satisfy the same homogeneous equation,
this combination also obeys
\begin{align}
\mathcal D_\ell X=0.
\label{eq:even-eikonal-X-equation}
\end{align}
The equations for the remaining two fields can therefore be written as
\begin{align}
\mathcal D_\ell H
& = \frac{2A\lambda}{r^2}\,X,
\label{eq:even-eikonal-H-source}
\\
\mathcal D_\ell\widehat F
&= - \left(2-\frac{3r_s}{r}\right) \frac{A\lambda}{r^2}\,X.
\label{eq:even-eikonal-F-source}
\end{align}
Thus $H$ and $\widehat F$ do not feed back into the evolution of $T$
and $\widehat W$. The same homogeneous operator acts on $H$ and
$\widehat F$, and both fields are sourced only by a combination
which itself obeys the corresponding homogeneous equation.

The common eikonal potential is
\begin{align}
V_{\mathrm{eik}}(r)
= \frac{A(r)\lambda}{r^2}.
\label{eq:even-eikonal-potential}
\end{align}
This potential is positive throughout the static exterior region. The
homogeneous equation
\begin{align}
\mathcal D_\ell\psi=0
\end{align}
therefore admits no exponentially growing mode under the standard
QNM boundary conditions. In particular, neither $T$ nor
$\widehat W$ possesses an unstable eikonal eigenmode.

Suppose that the complete four-field system admitted an exponentially
growing eigenmode. Equations~\eqref{eq:even-eikonal-T} and
\eqref{eq:even-eikonal-W} would then require
\begin{align}
T=0,
\qquad
\widehat W=0.
\end{align}
It follows that $X=0$, so the source terms in
Eqs.~\eqref{eq:even-eikonal-H-source} and
\eqref{eq:even-eikonal-F-source} vanish. The fields $H$ and $\widehat F$
would consequently satisfy the same stable homogeneous equation and must
also vanish. Hence the system admits no nontrivial exponentially growing
eigenmode and is mode-stable in the eikonal limit.

Because the same operator appears on the diagonal, the sourced equations may
admit generalized resonant solutions with polynomial prefactors, such as
$t e^{-i\omega t}$. Such contributions do not represent exponentially
growing eigenmodes and therefore do not affect the mode-stability conclusion
stated here.

The radial and angular parts of the operator $\mathcal D_\ell$ have the
standard relativistic form. The characteristic propagation speeds are
therefore
\begin{align}
c_r^2
=
c_\Omega^2
=
1.
\label{eq:even-eikonal-speeds}
\end{align}
The off-diagonal source terms do not change these characteristic roots
because of the triangular structure of the system. Thus all propagation
speeds are real and luminal, and there is neither a radial nor an angular
Laplacian instability.

The variables $\widehat W$ and $\widehat F$ were obtained from $W$ and $F$
through field redefinitions containing radial derivatives. For each fixed
radial Fourier component, the transformation from
$(T,H,W,F)$ to $(T,H,\widehat W,\widehat F)$ is triangular with unit
diagonal and is therefore locally invertible. Consequently, it does not
alter the eikonal dispersion relations or the characteristic propagation
speeds found above.

In the Einstein--Weyl case, the scalaron is absent and one sets $T=0$.
The remaining three curvature perturbations retain the same triangular
structure, the same positive eikonal potential and the same real and
luminal propagation speeds. They are consequently mode-stable in the
eikonal limit.

Our result differs from Ref.~\cite{DeFelice:2023kpl}, where negative and
complex squared propagation speeds were reported for even-parity
perturbations. Such branches are not present in
Eqs.~\eqref{eq:even-eikonal-T}--\eqref{eq:even-eikonal-F}. Instead, the
eikonal propagation speeds are real and luminal, and the triangular system
admits no exponentially growing eigenmode. We therefore do not reproduce
the high-frequency Laplacian instability reported in that work.

The luminal propagation found above is not an artifact of the
derivative-dependent definitions of $\widehat W$ and $\widehat F$.  It agrees
with the covariant characteristic analysis of Sec.~\ref{sec5},
which was performed directly before the spherical-harmonic reduction.

In particular, in the Einstein--Weyl case the scalar curvature perturbation
vanishes and the curvature perturbation $H_{\mu\nu}$ satisfies a Lichnerowicz-type
wave equation whose principal symbol is proportional to
$\bar g^{\mu\nu}k_\mu k_\nu$.  The only characteristic hypersurfaces are
therefore the null hypersurfaces of the background metric.

Our result is also consistent with the initial-value formulations of
quadratic gravity developed in
Refs.~\cite{Noakes:1983xd,Morales:2018imi}. After reduction to a
second-order system in harmonic coordinates, the equations can be written
as a quasilinear hyperbolic system whose principal operator is determined by
the spacetime metric. This independently supports the identification of the
metric null cone as the physical characteristic cone, in agreement with the
covariant analysis of Sec.~\ref{sec5}.

\section{Conclusions}
\label{sec9}

In this work, we have studied linear perturbations of Einstein
black-hole solutions in four-dimensional quadratic gravity, working
directly with the original higher-derivative metric formulation. Our
analysis keeps the two independent quadratic couplings and includes
a cosmological constant. This allows us to distinguish clearly
between two separate issues: the presence of ghost degrees of
freedom, which follows from the kinetic structure of the theory,
and classical instabilities, which require the existence of growing
solutions satisfying the appropriate black-hole boundary conditions.

We first analyzed the characteristic structure of the
linearized field equations around Einstein backgrounds,
$\bar R_{\mu\nu}=(\Lambda/\gamma)\bar g_{\mu\nu}$,
with arbitrary cosmological constant. For generic
values of the couplings $\al$ and $\be$ in the action
(\ref{actionHD}), the characteristic hypersurfaces coincide
with the null cone of the background metric. Therefore, although
quadratic gravity contains additional massive degrees of freedom
and a ghost mode, the linearized system considered here introduces
no characteristic cone distinct from the null cone of the background
metric.

The exponentially growing modes identified here belong
to the massive spin-2 monopole sector. Their occurrence
depends on the background and mass parameter; the ghost
kinetic sign alone is not sufficient to imply instability.
For fixed background and couplings, the growth rates are
determined by the perturbation operator, while the initial
data determine the excitation of its modes.

For odd-parity perturbations of the Schwarzschild background,
we derived the second-order action directly in terms of metric
perturbations and reduced it to its propagating degrees of freedom.
The usual Regge--Wheeler mode decouples, while the two
additional coupled modes belong to the massive spin--$2$ sector
and carry the ghost kinetic sign. We also obtained an equation-level
formulation of the odd-parity sector, valid for general static
spherically symmetric Einstein backgrounds. The QNM spectrum
contains the GR branch together with two additional massive-graviton
branches. For $\alpha>0$, $\gamma>0$ and $\ell\ge2$, the coupled
Schwarzschild odd-parity equations admit a positive conserved
quadratic norm, excluding exponentially growing finite-energy
modes independently of the frequency content of the initial
perturbation. The QNM branches computed numerically remain
damped throughout the investigated range. The corresponding QBSs become
increasingly long-lived in the small-mass limit, where their
frequencies approach the threshold $\omega=m_2$.

For SAdS, the odd-parity equations similarly reduce to the
Regge--Wheeler branch and a closed subsystem describing the vector
components of the massive graviton. For the configuration studied
numerically, $\ell=2$ and $r_{\mathrm H}=10$, the additional
QNM branches remain damped throughout the investigated range.
In the limit $m_2^2\rightarrow0$, the massive branches approach modes
associated with the helicity-$2$ and helicity-$1$ components of the
massless limit, including a purely damped branch. Thus, within the
domain analyzed here, the odd-parity sector does not produce a
classical instability, despite containing ghost degrees of freedom.

The even-parity monopole sector contains the relevant instability
of the Einstein black-hole branch. From the quadratic action, we
found that for generic couplings the $\ell=0$ sector propagates two
local degrees of freedom, one of which is necessarily a ghost. The
disappearance of the explicit higher-time-derivative square for $\alpha=2\beta$ does not remove this mode: the kinetic
Hessian remains nondegenerate and still has one negative eigenvalue.
For the Einstein--Weyl case $\alpha=3\beta$, the constraint
structure reduces the monopole sector to a single propagating
degree of freedom, consistently with the disappearance of the
scalaron.
The Einstein--Weyl version of the theory
(\ref{actiongamma})
has been considered throughout the paper for the sake of
comparison with the general version. This comparison is
useful, in particular, for identifying the role of the scalar
healthy mode, which is absent in the $3\be=\al$ case.

At the equation level, for generic parameters satisfying
Eq.~(\ref{eq:Xi}) i.e. \
$\Xi = 3\gamma^2+8\Lambda(3\beta-\alpha)\neq 0$, the monopole
system can be diagonalized into a scalaron mode and a massive
spin--$2$ mode. For $m_0^2>0$, the scalaron potential is positive on both
Schwarzschild and SAdS backgrounds and yields no
exponentially growing mode. At fixed $m_2^2$, the massive
spin-2 monopole equation coincides with that of the
Einstein--Weyl specialization $\alpha=3\beta$, where the
scalaron is absent. This comparison shows that the
additional scalaron does not alter the massive spin-2
monopole instability threshold. The exceptional case
$\Xi=0$, at which the generic diagonalization becomes singular, was
analyzed separately. The resulting monopole system is triangular,
and the homogeneous part of both equations is governed by the same
positive operator. Consequently, it admits no exponentially growing
eigenmode, although resonant generalized-mode contributions may
occur.

For the Schwarzschild background, we recovered the unstable
massive spin--$2$ QBS mode. This mode is purely imaginary
and becomes unstable for
\begin{align}
 r_{\mathrm H} m_2 < 0.876,
\end{align}
in agreement with the known Gregory--Laflamme-type monopole
instability. In contrast, the QNM branch studied in the same sector
remains damped throughout the range considered and approaches
the massless scalar Schwarzschild QNM as $m_2\rightarrow0$. The
instability of the Schwarzschild solution is therefore carried by the
bound monopole branch, rather than by the oscillatory QNM branch.

For SAdS, we determined the marginal-stability curve of the massive
spin--$2$ monopole sector. In the small-mass limit, the threshold can
be obtained analytically. In units such that $-\Lambda/\gamma=1$, the
marginal branch reaches $ r_{\mathrm H}=1$
as $m_2^2\rightarrow0^{+}$, and the frequency behaves as
(\ref{omega}) i.e.
$\omega = \frac{im_2^2}{4r_{\mathrm H}}
    \left(1-r_{\mathrm H}^2\right)
    +\mathcal{O}(m_2^4)$.
As a consequence, sufficiently small but nonvanishing $m_2$
destabilizes the small-black-hole branch, $r_{\mathrm H}<1$,
while the large-black-hole branch, $r_{\mathrm H}>1$, is damped.
Restoring dimensions, the endpoint of the marginal curve is
\begin{align}
r_{\mathrm H,\mathrm{crit}}(m_2\rightarrow0)
=  \sqrt{-\frac{\gamma}{\Lambda}}
=  \frac{L}{\sqrt{3}}.
\end{align}
For finite $m_2^2$, the marginal curve was obtained numerically
by matching the solution regular at the horizon to the normalizable
solution at the AdS boundary. The resulting curve separates the
unstable small-black-hole region from the stable large-black-hole
region within the massive spin-$2$ monopole sector.

The comparison with local thermodynamic stability shows that
the endpoint of the dynamical marginal curve coincides with
the change of sign of the heat capacity only in the limit
$m_2^2\rightarrow0^{+}$. At finite positive $m_2^2$, the
massive spin--$2$ instability occupies only part of the
negative-heat-capacity branch:
\begin{align}
    r_{\mathrm H}
    <
    r_{\mathrm H,\mathrm{crit}}(m_2^2)
    <
    \sqrt{-\frac{\gamma}{\Lambda}}.
\end{align}
Thus, for a fixed finite massive-graviton parameter, negative heat
capacity is not sufficient to imply a dynamical instability in the
monopole sector.

Finally, for even-parity perturbations with $\ell\geq2$, the massless
Zerilli mode decouples, while the scalaron and the three even-parity
polarizations of the massive spin-$2$ field obey a system of four
coupled wave equations. In the eikonal limit, this system acquires
a triangular structure, and all radial and angular propagation speeds
are real and luminal,
\begin{align}
    c_r^2=c_\Omega^2=1.
\end{align}
Moreover, no exponentially growing eigenmode is found in this
limit. A complete spectral analysis of this system at finite $\ell$,
including the possible existence of non-eikonal unstable modes
and the determination of its QNM spectrum, is left for future work. 

An initial-value study varying the frequency content of
the perturbations would allow a direct comparison with
the dependence on initial frequency investigated for
cosmological perturbations in
Refs.~\cite{Salles:2014rua,Peter:2017xxf}.
In particular, the evolution of Planckian and
higher-frequency initial perturbations has not been
investigated here.

\section*{Acknowledgments}

We thank Ilya L. Shapiro for many interesting discussions throughout this project.
The work of R.G. and M.R.R. was supported by ANID FONDECYT Regular
Grants Nos.~1220965 and 1262002 (Chile). M.R.R. acknowledges support
from ANID Beca de Doctorado Nacional, Folio No.~21240319. Y.R.B. was supported by ANID FONDECYT Postdoctorado No 3230445.

\section*{Appendix}
\appendix

\section{Coefficients of vector perturbations at action level}
\label{Appendix-vectorial}

The coefficients of the expression (\ref{L1}) are as follows:
\begin{align}
&
a_1 = \frac{4 \alpha  r}{r-r_s}\,,
\quad
a_2  = -\frac{4 \alpha  \left(r-r_s\right)}{r}\,,
\quad
a_3 =-\frac{4 \alpha  (\lambda -2)}{r^2}
\nn
\\
&
a_4 = \frac{\gamma  (\lambda -2)}{r \left(r-r_s\right)}
\,,\quad a_5 =-\frac{\gamma  (\lambda -2) \left(r-r_s\right)}{r^3}\,,
\quad
a_6 = \gamma
\nn
\\
&
b_{1} =-\frac{4 \alpha  \left(\gamma  r^3+\alpha  \lambda r
-2 \alpha  r_s\right)}{\gamma  r^2 \left(r-r_s\right)}
\,,\qquad
b_{2}=\frac{4 \alpha  \left(r-r_s\right) \left(\gamma  r^2
+ \alpha  (\lambda -2)\right)}{\gamma  r^3}\,,
\nn
\\
&
b_{3}=-\frac{16 \alpha ^2 (\lambda -2) \left(r-r_s\right)}{\gamma  r^4}\,,
\quad
b_{4} = \frac{4 \alpha  (\lambda -2)
\left(\gamma  r^3-2 \alpha  r+4 \alpha  r_s\right)}{\gamma  r^5}\,,
\nn
\\
&
b_{5}=-\frac{4 r_s-\lambda  r}{8 \gamma  r-4 \gamma  \lambda  r}\,,
\quad
b_{6}=-\frac{4 \alpha ^2}{\gamma }\,,
\quad
b_{7} =\frac{8 \alpha ^2 (\lambda -2) \left(r-r_s\right)}{\gamma  r^3}\,,
\nn
\\
&
b_{8} =\frac{4 \alpha ^2 (\lambda -2)
\left(r-r_s\right)}{\gamma  r^3}\,,
\quad
b_{9}=\frac{r^2-r r_s}{8 \gamma -4 \gamma  \lambda }\,,
\quad
b_{10}=\frac{8 \alpha ^2 (\lambda -2)}{\gamma  r \left(r-r_s\right)}
\nn
\\
&
b_{11} =-\frac{16 \alpha ^2}{\gamma  r}\,,
\quad
b_{12} =\frac{8 \alpha ^2}{\gamma }\,,
\quad
b_{13}=-\frac{4 \alpha ^2}{\gamma }\,,
\quad
b_{14}=-\frac{4 \alpha ^2 (\lambda -2)}{\gamma  r \left(r-r_s\right)}\,,
\nn
\\
&
b_{15}=\frac{r^3}{4 \gamma  (\lambda -2) \left(r-r_s\right)}\,,
\nn
\\
&
c_{1} =\frac{2 \alpha  (\lambda -2) \left(\alpha ^2 (\lambda -2) \lambda
+\gamma ^2 r^4+2 \alpha  \gamma
   (\lambda -3) r^2+4 \alpha  \gamma  r r_s\right)}{\left(\gamma  r^3
   +\alpha  (\lambda -2) r\right)^2}
   \nn
   \\
&
c_{2} =\frac{2 \alpha ^2 \left(\gamma ^2 r^5
+2 \alpha  \gamma  (\lambda +1) r^3-4 \alpha  r_s
\left(2 \gamma r^2+\alpha  (\lambda -2)\right)
   +\alpha ^2 (\lambda -2) \lambda  r\right)}{\gamma  r \left(\gamma
   r^2+\alpha  (\lambda -2)\right)^2}
   \nn
   \\
&
c_{3} =-\frac{4 r_s-\lambda  r}{16 \gamma  r
- 8 \gamma  \lambda  r}\,,
\quad
c_{4}=\frac{2 \alpha ^2 (\lambda -2)
\left(r-r_s\right)}{\gamma  r^3+\alpha  (\lambda -2) r}\,,
\quad
c_{5}=\frac{2 \alpha ^3 r \left(r-r_s\right)}{\gamma  \left(\ga r^2
+\alpha  (\lambda -2)\right)}
\nn
\\
&
c_{6} =\frac{r \left(r_s-r\right)}{8 \gamma  (\lambda -2)}\,,
\quad
c_{7}=\frac{8 \alpha ^3 (\lambda -2) r}{\left(\gamma  r^2
+\alpha  (\lambda -2)\right)^2}\,,
\quad
c_{8}=-\frac{2 \alpha ^2 (\lambda -2) r}{\left(r-r_s\right)
\left(\gamma  r^2+\alpha  (\lambda -2)\right)}
\nn
\\
&
c_{9} =-\frac{2 \alpha ^3 r^3}{\gamma
\left(r-r_s\right) \left(\gamma  r^2+\alpha  (\lambda -2)\right)}\,,
\quad
c_{10}=\frac{r^3}{8 \gamma  (\lambda -2) \left(r-r_s\right)}
\end{align}

\section{Evaluation of the constraint bracket in the Einstein–Weyl case}
\label{app:constraint-bracket}

In this appendix, we evaluate explicitly the Poisson bracket
$\{\Phi_2,\Phi_3\}$ when $\alpha=3\beta$. We use the canonical
convention
\begin{align}
\{\psi_I(r),\pi_J(r')\}
=
\delta_{IJ}\delta(r-r'),
\qquad
\{Q(r),\pi_Q(r')\}
=
\delta(r-r').
\end{align}
To avoid ambiguities associated with derivatives of Dirac delta functions,
we work with smeared constraints,
\begin{align}
\Phi_i[u]
=
\int dr\,u(r)\Phi_i(r),
\end{align}
where the test function $u(r)$ is assumed to have compact support, or to
satisfy boundary conditions such that all boundary terms vanish.

The secondary constraint can be written in the operator form
\begin{align}
\Phi_2
=
\mathcal L_1\psi_1
+
\mathcal L_2\psi_2
+
\mathcal L_Q Q,
\label{eq:Phi2-operator-form}
\end{align}
where only the operators acting on $\psi_1$ and $Q$ will be needed below:
\begin{align}
\mathcal L_1\psi_1
&=
\hat d_2\psi_1
-
\left(
c\,\psi_1
+
e\,\psi_1'
\right)',
\\
\mathcal L_Q Q
&=
-\left(fQ\right)'
+d_8Q.
\end{align}
The corresponding radial coefficients are
\begin{align}
c
&=
-\frac{\beta r}{2}
\left(
r^2A'^2+4A-4A^2
\right),
\\
e
&=
-2\beta r^2A^2,
\\
f
&=
2\beta r^3.
\end{align}
The remaining coefficients evaluated at $\alpha=3\beta$ are
\begin{align}
b
&=
\frac{\beta r^4}{A^2},
\\
d_8
&=
\beta
\left(
-2r^2+3r^3\frac{A'}{A}
\right),
\\
d_7
&=
\beta
\left(
7r^2
-3r^3\frac{A'}{A}
-\frac{2r^2}{A}
-\frac{r^4A'^2}{2A^2}
\right),
\\
\hat d_2
&=
-2\gamma r^2A
+\beta
\left(
4A^2+9rAA'-8A-r^2A'^2-3rA'
-\frac{3r^3A'^3}{4A}
\right).
\end{align}

After integrating by parts, the functional derivatives of the smeared
secondary constraint are
\begin{align}
\frac{\delta\Phi_2[u]}{\delta\psi_1}
&=
\mathcal L_1^\dagger u
=
\hat d_2u
+c\,u'
-\left(eu'\right)',
\label{eq:L1-adjoint}
\\
\frac{\delta\Phi_2[u]}{\delta Q}
&=
\mathcal L_Q^\dagger u
=
f\,u'+d_8u.
\label{eq:LQ-adjoint}
\end{align}
The explicit form of $\mathcal L_2$ is not required because the canonical
Hamiltonian is independent of $\pi_2$.

The momentum-dependent part of the canonical Hamiltonian is
\begin{align}
H_c^{(\pi)}
=
\int dr
\left(
\frac{\pi_1\pi_Q}{2b}
-\frac{d_7}{4b^2}\pi_Q^2
\right).
\end{align}
Consequently,
\begin{align}
\frac{\delta H_c}{\delta\pi_1}
=
\frac{\pi_Q}{2b},
\qquad
\frac{\delta H_c}{\delta\pi_Q}
=
\frac{\pi_1}{2b}
-\frac{d_7}{2b^2}\pi_Q,
\qquad
\frac{\delta H_c}{\delta\pi_2}
=
0.
\end{align}
The smeared tertiary constraint therefore takes the form
\begin{align}
\Phi_3[u]
&=
\{\Phi_2[u],H_c\}
=
\int dr
\left[
\left(\mathcal L_1^\dagger u\right)
\frac{\pi_Q}{2b}
+
\left(\mathcal L_Q^\dagger u\right)
\left(
\frac{\pi_1}{2b}
-\frac{d_7}{2b^2}\pi_Q
\right)
\right].
\label{eq:Phi3-smeared}
\end{align}

Using Eqs.~\eqref{eq:L1-adjoint}--\eqref{eq:Phi3-smeared}, the
Poisson bracket between the secondary and tertiary constraints is
\begin{align}
\{\Phi_2[u],\Phi_3[v]\}
=
\int dr\,
\Bigg[
&
\frac{1}{2b}
\left(\mathcal L_1^\dagger u\right)
\left(\mathcal L_Q^\dagger v\right)
+
\frac{1}{2b}
\left(\mathcal L_Q^\dagger u\right)
\left(\mathcal L_1^\dagger v\right)
-\frac{d_7}{2b^2}
\left(\mathcal L_Q^\dagger u\right)
\left(\mathcal L_Q^\dagger v\right)
\Bigg].
\label{eq:C23-before}
\end{align}
Substituting the explicit coefficients and integrating by parts to
remove all derivatives acting on $u$, the terms involving derivatives
of $v$ cancel identically. The result is therefore ultralocal:
\begin{align}
\{\Phi_2[u],\Phi_3[v]\}
=
\int dr\,u(r)\,\mathcal P(r)\,v(r),
\label{eq:C23-P}
\end{align}
where
\begin{align}
\mathcal P(r)
=
\frac{A^3}{r^2}
\Big[
&
3\beta r^3A'''
+11\beta r^2A''
-6\beta rA'
-10\beta A
+10\beta
+6\gamma r^2
\Big].
\label{eq:P-general}
\end{align}

For the Schwarzschild--(A)dS Einstein background, one has
\begin{align}
\mathcal P(r)
=
6\gamma A^3(r).
\end{align}
Hence,
\begin{align}
\{\Phi_2[u],\Phi_3[v]\}
=
6\gamma
\int dr\,A^3(r)u(r)v(r).
\end{align}
Equivalently, the unsmeared bracket is
\begin{align}
\{\Phi_2(r),\Phi_3(r')\}
=
6\gamma A^3(r)\delta(r-r')
.
\label{eq:C23-final}
\end{align}
For $\gamma\neq0$, this kernel is nonvanishing throughout the
open static exterior region, where $A(r)\neq0$.

\section{Monopole sector for \texorpdfstring{$\Xi=0$}{Xi=0}}
\label{app:Xi-zero}

When $\Xi=3\gamma^2+8\Lambda(3\beta-\alpha)=0$,
the field redefinition \eqref{transformationXi} becomes
singular, and the monopole equations must be analyzed
separately. This condition fixes
\begin{align}
3\beta-\alpha=-\frac{3\gamma^2}{8\Lambda},
\end{align}
and the corresponding masses satisfy
\begin{align}
m_0^2=-\frac{4\Lambda}{3\gamma},
\qquad
m_2^2=\frac{2\Lambda}{3\gamma}
=-\frac12 m_0^2.
\end{align}
The value of $m_2^2$ coincides with the partially massless
spin--2 value in maximally symmetric $(A)dS$
\cite{Deser:2001us}. This mass relation alone, however,
does not establish an additional gauge symmetry of the
coupled quadratic-gravity system.

For SAdS backgrounds, with $\Lambda<0$, $\gamma>0$ and
$\alpha\neq0$, we replace \eqref{transformationXi} by
\begin{align}
\phi
=
\Big[
8r^4(3\beta-\alpha)
\big(r^3\gamma-8(r-r_s)(\alpha-3\beta)\big)^2
\Big]^{-1/2}\chi_3.
\end{align}
The equation for $\chi_3$ then becomes
\begin{align}
&
-\frac{\partial^2\chi_3}{\partial t^2}
+\frac{\partial^2\chi_3}{\partial r_\star^2}
-A(r)\left(\frac{r_s}{r^3}-\frac{2\Lambda}{\gamma}\right)
\chi_3
=
\frac{A(r)}{\alpha}
\left(-\frac{3\gamma^2}{\Lambda}\right)^{3/2}
\left[
2\gamma r^3
-\frac{3\gamma^2}{\Lambda}r
+r_s\left(\frac{\alpha}{3}
+\frac{7\gamma^2}{4\Lambda}\right)
\right]\chi_1.
\label{eq:Xi-zero-chi3}
\end{align}
Using $m_0^2=-4\Lambda/(3\gamma)$, one finds
\begin{align}
m_0^2+\frac{A'}{r}
=
\frac{r_s}{r^3}-\frac{2\Lambda}{\gamma}.
\end{align}
The homogeneous operators governing $\chi_1=r\delta R$
and $\chi_3$ therefore coincide:
\begin{align}
\mathcal{L}\chi_1=0,
\qquad
\mathcal{L}\chi_3=S(r)\chi_1,
\end{align}
where
\begin{align}
\mathcal{L}
=
-\partial_t^2+\partial_{r_\star}^2
-A(r)\left(\frac{r_s}{r^3}-\frac{2\Lambda}{\gamma}\right),
\end{align}
and $S(r)$ denotes the coefficient multiplying $\chi_1$
on the right-hand side of \eqref{eq:Xi-zero-chi3}.

The potential of $\mathcal{L}$ is positive outside the
event horizon. With ingoing horizon conditions and the
normalizable AdS boundary condition, the homogeneous
problem therefore admits no exponentially growing mode.
This also excludes growing modes of the coupled system:
for $\operatorname{Im}\omega>0$, the first equation
requires $\chi_1=0$, and the second then reduces to the
same homogeneous problem, requiring $\chi_3=0$.

The repeated homogeneous operator may produce resonant
generalized modes with polynomial prefactors in time,
such as $t e^{-i\omega t}$. These remain decaying when
$\operatorname{Im}\omega<0$. Thus, the exceptional case
$\Xi=0$ admits no exponentially growing monopole mode
($\ell=0$) under the stated boundary conditions.

\section{Coefficients for the even-parity system}
\label{app:even-parity-coefficients}

In this appendix we give the explicit coefficient matrices used in
Sec.~\ref{sec:even-parity}. Unless stated otherwise, primes denote
derivatives with respect to $r$, and all matrix elements not displayed
below vanish.

\subsection{Five-field formulation}

For the five-component variable
\begin{align}
\bm{\Phi}=(T,Q,H,W,F)^T,
\end{align}
the equations are
\begin{align}
-\bm{K}\,\partial_t^2\bm{\Phi}
+\partial_{r_*}^2\bm{\Phi}
+A\bm{C}\,\partial_{r_*}\bm{\Phi}
-A\bm{M}\bm{\Phi}
=0.
\label{eq:app-five-field-system}
\end{align}
The kinetic and first-derivative matrices are
\begin{align}
\bm K
&=
\begin{pmatrix}
1 & 0 & 0 & 0 & 0 \\
0 & 1 & 0 & 0 & 0 \\
0 & 0 & 1 & 0 & 0 \\
0 & 0 & 0 & 1 & 0 \\
\displaystyle
9A\frac{\alpha-2\beta}{\alpha}
& 0 & 0 & 0 & 1
\end{pmatrix},
\quad
\bm C
=
\begin{pmatrix}
0 & 0 & 0 & 0 & 0 \\
0 & 0 & 0 & 0 & 0 \\
\displaystyle
18\frac{2\beta-\alpha}{\alpha r}
& 0 & 0 & 0 & 0 \\
\displaystyle
9\frac{2\beta-\alpha}{\alpha r}
& 0 & 0 & 0 & 0 \\
\displaystyle
\frac{
3\left[
12(\alpha-2\beta)A-(\alpha+6\beta)rA'
\right]
}{2\alpha r}
& 0 & 0 & 0 & 0
\end{pmatrix}.
\label{eq:app-KC}
\end{align}
The nonvanishing components of $\bm M$ are
\begin{align}
&
M_{11}
= m_0^2+\frac{A'}{r}+\frac{\lambda}{r^2},
\quad
M_{21}
=
9\frac{\alpha-2\beta}{\alpha r^2},
\quad
M_{22}
= m_2^2-\frac{2\Lambda}{3\gamma}
+\frac{r_s}{r^3}
+\frac{\lambda-2}{r^2},
\quad
M_{24}
= -\frac{4}{r^2},
\nn
\\
&
M_{31}
=
\frac{12r_s}{r^3}
-\frac{3(\lambda+2)}{r^2}
+\frac{3\gamma m_2^2-2\Lambda}
       {3\gamma m_0^2+4\Lambda}
\left[
3(m_0^2-m_2^2)
+\frac{12r_s}{r^3}
+\frac{3\lambda}{r^2}
-\frac{4\Lambda}{\gamma}
\right],
\nn
\\
&
M_{33}
= m_2^2-\frac{2\Lambda}{3\gamma}
+\frac{\lambda+2}{r^2}
-\frac{5r_s}{r^3},
\quad
M_{34}
= \frac{4\lambda}{r^2},
\qquad
M_{35}
= -\frac{4}{r^2},
\nonumber
\\
& M_{41}
=
\frac{3}{r^2}
\left[
\frac{3\beta}{\alpha}(rA'+2A)-4A
\right],
\qquad
M_{42}
=
\frac{(3r_s-2r)(\lambda-2)}{2r^3},
\nonumber
\\
& M_{43}
= \frac{2A-rA'}{2r^2},
\quad
M_{44} = m_2^2-\frac{2\Lambda}{3\gamma}
-\frac{8r_s}{r^3} +\frac{\lambda+4}{r^2},
\quad
M_{45}
= - \frac{2}{r^2},
\nonumber
\\
& M_{51}
= \frac{3}{2\alpha r^2}
\Bigl[
(6\beta-\alpha)(rA')^2
+(9\alpha-38\beta)rAA'
+A\bigl\{
(14\beta-\alpha)r^2A''
\nn
\\
&
\qquad \qquad
+4\alpha
+6(\alpha-2\beta)(\lambda+m_0^2r^2)
\bigr\}
\Bigr],
\end{align}
\begin{align}
& M_{53}
= -\frac{1}{2r^2}
\left[
\left(2-\frac{3r_s}{r}\right)^2
-\frac{6Ar_s}{r}
\right],
\qquad
M_{54}
=
\frac{2\lambda(rA'-2A)}{r^2},
\nonumber
\\
&M_{55}
=
m_2^2-\frac{2\Lambda}{3\gamma}
-\frac{5r_s}{r^3}
+\frac{\lambda+2}{r^2}.
\label{eq:app-M-components}
\end{align}

\subsection{Radial constraint and four-field reduction}

The five-field system is supplemented by the radial constraint 
\begin{align}
&
-2r^2 \frac{d^2 H}{dr_*^2}
+\left(3r_s-2r\right)\frac{d H}{dr_*}
+A\left(
\lambda-\frac{r_s}{r}
+2m_2^2r^2-\frac{4\Lambda r^2}{3\gamma}
\right)H
+4r\frac{d F}{dr_*}
\nonumber
\\
&
+ 2\left(\lambda+m_2^2r^2\right)F
+ A\lambda(\lambda-2)Q
- 4\lambda r \frac{d W}{dr_*}
+ 2\lambda\left(\frac{3r_s}{r}-2\right)W
\nonumber
\\
&\quad
-\frac{12A r(\alpha-3\beta)}{\alpha} \frac{d T}{dr_*}
-\frac{6A(\alpha-3\beta)}{\alpha}
\left(
\lambda+\frac{2r_s}{r}
-2m_2^2r^2-\frac{4\Lambda r^2}{3\gamma}
\right)T =0.
\label{eq:app-radial-constraint}
\end{align}
For $\ell\geq2$, this equation may be solved algebraically for $Q$.
Substitution into the evolution equations gives
\begin{align}
-\widetilde{\bm K}\,\partial_t^2\bm\Psi
+\widetilde{\bm P}\,\partial_{r_*}^2\bm\Psi
+A\widetilde{\bm C}\,\partial_{r_*}\bm\Psi
-A\widetilde{\bm M}\bm\Psi
=0,
\qquad
\bm\Psi=(T,H,W,F)^T.
\label{eq:app-four-field-system}
\end{align}
The principal matrices are
\begin{align}
\widetilde{\bm K}
&=
\begin{pmatrix}
1 & 0 & 0 & 0 \\
0 & 1 & 0 & 0 \\
0 & 0 & 1 & 0 \\
\displaystyle
9A\frac{\alpha-2\beta}{\alpha}
& 0 & 0 & 1
\end{pmatrix},
\qquad
\widetilde{\bm P}
=
\begin{pmatrix}
1 & 0 & 0 & 0 \\
0 & 1 & 0 & 0 \\
0 & \displaystyle\frac{2r-3r_s}{\lambda r} & 1 & 0 \\
0 & 0 & 0 & 1
\end{pmatrix}.
\label{eq:app-Ktilde-Ptilde}
\end{align}
The first-derivative matrix is
\begin{align}
\widetilde{\bm C}
=
\begin{pmatrix}
0 & 0 & 0 & 0 \\[3pt]
\displaystyle
18\frac{2\beta-\alpha}{\alpha r}
& 0 & 0 & 0 \\[7pt]
\displaystyle
\frac{
6(2r-3r_s)(\alpha-3\beta)
-9r\lambda(\alpha-2\beta)
}{
\alpha\lambda r^2
}
&
\displaystyle
\frac{(2r-3r_s)^2}{2r^3\lambda A}
&
\displaystyle
\frac{4r-6r_s}{r^2A}
&
\displaystyle
-\frac{4r-6r_s}{r^2\lambda A}
\\[9pt]
\displaystyle
\frac{
3\left[
12(\alpha-2\beta)A
-(\alpha+6\beta)rA'
\right]
}{2\alpha r}
& 0 & 0 & 0
\end{pmatrix}.
\label{eq:app-Ctilde}
\end{align}
Defining
\begin{align}
\mu_2^2
=
m_2^2-\frac{2\Lambda}{3\gamma},
\end{align}
the nonvanishing entries of $\widetilde{\bm M}$ are
\begin{align}
\widetilde M_{11}
&=
M_{11},
\qquad
\widetilde M_{21}
=
M_{31},
\qquad
\widetilde M_{22}
=
M_{33},
\qquad
\widetilde M_{23}
=
M_{34},
\qquad
\widetilde M_{24}
=
M_{35},
\nonumber\\
\widetilde M_{31}
&=
-\frac{12(\alpha-3\beta)A}{\alpha r^2}
-\frac{3(2r-3r_s)}{\lambda r^3}
\left[
\lambda
+\frac{2(\alpha-3\beta)}{\alpha}
\left(
\frac{r_s}{r}
-m_2^2r^2
-\frac{2\Lambda r^2}{3\gamma}
\right)
\right],
\nonumber\\
\widetilde M_{32}
&=
\frac{
(2r-3r_s)
\left(
2\mu_2^2r^3+2\lambda r-r_s
\right)
}{
2\lambda r^4
},
\qquad
\widetilde M_{33}
= M_{44}
-\frac{(2r-3r_s)^2}{r^4A},
\nonumber
\\
\widetilde M_{34}
& =
M_{45}
+\frac{
(2r-3r_s)(m_2^2r^2+\lambda)
}{
\lambda r^3A
},
\nonumber\\
\widetilde M_{41}
&=
M_{51},
\qquad
\widetilde M_{42}
=
M_{53},
\qquad
\widetilde M_{43}
=
M_{54},
\qquad
\widetilde M_{44}
=
M_{55}.
\label{eq:app-Mtilde}
\end{align}

\subsection{Diagonalization of the principal part}

Introducing \eqref{eq:even-hatted-variables}
\begin{align}
\widehat F
&=
F-\frac{9(\alpha-2\beta)}{2\alpha}\,
r\,\partial_{r_*}T,
\qquad
\widehat W
=
W+\frac{r}{2\lambda}\,\partial_{r_*}H
-\frac{9(\alpha-2\beta)}{2\alpha\lambda}\,
r\,\partial_{r_*}T,
\end{align}
and defining
\begin{align}
\widehat{\bm\Psi}
=
(T,H,\widehat W,\widehat F)^T.
\end{align}
The system then takes the form
\begin{align}
-\partial_t^2\widehat{\bm\Psi}
+\partial_{r_*}^2\widehat{\bm\Psi}
+A\widehat{\bm C}\,
\partial_{r_*}\widehat{\bm\Psi}
-A\widehat{\bm M}\widehat{\bm\Psi}
=0.
\label{eq:app-hatted-system}
\end{align}
The first-derivative matrix is
\begin{align}
\widehat{\bm C}
=
\begin{pmatrix}
0 & 0 & 0 & 0 \\[3pt]
\displaystyle
18\frac{2\beta-\alpha}{\alpha r}
&
\displaystyle\frac{2}{r}
& 0 & 0 \\[7pt]
\widehat C_{31}
&
\displaystyle\frac{3r_s-2r}{\lambda r^2}
&
\widehat C_{33}
&
\widehat C_{34}
\\[7pt]
\widehat C_{41}
&
\displaystyle\frac{3r_s-2r}{r^2}
& 0 & 0
\end{pmatrix},
\label{eq:app-Chat}
\end{align}
where
\begin{align}
\widehat C_{31}
={}&
\widetilde C_{31}
+\frac{9(\alpha-2\beta)}{2\alpha\lambda}
\Bigl(
r\widetilde M_{11}
+A\widetilde C_{33}
+\lambda A\widetilde C_{34}
+A'
-r\widetilde M_{33}
-\lambda r\widetilde M_{34}
\Bigr)
\nonumber
\\
&
\quad
+\frac{r}{2\lambda}
\frac{d}{dr}\left(A\widetilde C_{21}\right)
-\frac{r}{2\lambda}\widetilde M_{21},
\nonumber\\
\widehat C_{33}
={}&
-2\left(\frac{A'}{A}-\frac{1}{r}\right),
\qquad
\widehat C_{34}
={}
\frac{2}{\lambda}
\left(\frac{A'}{A}-\frac{1}{r}\right),
\nonumber\\
\widehat C_{41}
={}&
\widetilde C_{41}
+\frac{9(\alpha-2\beta)}{2\alpha}
\left(
A'
+r\widetilde M_{11}
-r\widetilde M_{44}
-\frac{r}{\lambda}\widetilde M_{43}
\right).
\label{eq:app-Chat-components}
\end{align}

The nonvanishing entries of $\widehat{\bm M}$ are
\begin{align}
\widehat M_{11}
&=
M_{11},
\qquad
\widehat M_{21}
=
M_{31},
\qquad
\widehat M_{22}
=
M_{33},
\qquad
\widehat M_{23}
=
M_{34},
\qquad
\widehat M_{24}
=
M_{35},
\nonumber\\
\widehat M_{31}
&=
\widetilde M_{31}
+\frac{r}{2\lambda}
\frac{d}{dr}\left(A\widetilde M_{21}\right)
-\frac{9(\alpha-2\beta)r}{2\alpha\lambda}
\frac{d}{dr}\left(A\widetilde M_{11}\right),
\qquad
\widehat M_{32}
=
\widetilde M_{32}
+\frac{r}{2\lambda}
\frac{d}{dr}\left(A\widetilde M_{22}\right),
\nonumber\\
\widehat M_{33}
&=
\widetilde M_{33}
+\frac{r}{2\lambda}
\frac{d}{dr}\left(A\widetilde M_{23}\right),
\qquad
\widehat M_{34}
=
\widetilde M_{34}
+\frac{r}{2\lambda}
\frac{d}{dr}\left(A\widetilde M_{24}\right),
\nonumber\\
\widehat M_{41}
&=
\widetilde M_{41}
-\frac{9(\alpha-2\beta)r}{2\alpha}
\frac{d}{dr}\left(A\widetilde M_{11}\right)
-\frac{9(\alpha-2\beta)}{\alpha}
A\widetilde M_{11},
\nonumber
\\
\widehat M_{42}
& =
\widetilde M_{42},
\qquad
\widehat M_{43}
=
\widetilde M_{43},
\qquad
\widehat M_{44}
=
\widetilde M_{44}.
\label{eq:app-Mhat}
\end{align}

\subsection{Removal of the first radial derivatives}

The first-derivative terms in Eq.~\eqref{eq:app-hatted-system}
can be removed by setting
\begin{align}
\widehat{\bm\Psi}=\bm S(r)\bm\chi,
\end{align}
with
\begin{align}
\bm S
=
\begin{pmatrix}
1 & 0 & 0 & 0 \\[4pt]
\displaystyle
9\left(1-2\frac{\beta}{\alpha}\right)
&
\displaystyle\frac{1}{r}
& 0 & 0 \\[8pt]
\displaystyle
\frac{u(r)}{\lambda}+q(r)
&
\displaystyle
\frac{1}{\lambda}
\left(
\frac{3r_s}{4r^2}-\frac{1}{r}
\right)
&
\displaystyle\frac{A(r)}{r}
&
\displaystyle\frac{1}{\lambda}
\\[10pt]
u(r)
&
\displaystyle
\frac{3r_s}{4r^2}-\frac{1}{r}
& 0 & 1
\end{pmatrix}.
\label{eq:app-S-matrix}
\end{align}
The functions entering this transformation are
\begin{align}
u(r)
={}&
\left[
\frac{2\Lambda}{\gamma}
\left(
1 - \frac{3\beta}{\alpha}
\right)
-\frac{9}{8}
\left(
1 - \frac{2\beta}{\alpha}
\right)
(m_0^2-m_2^2) \right]r^2
\nonumber
\\
&
\qquad
-\frac{9}{2}
\left(
1-2\frac{\beta}{\alpha}
\right)\ln r
+\frac{6r_s}{r}
\left(
1-3\frac{\beta}{\alpha}
\right),
\label{eq:app-u-function}
\\
q(r)
={}&
A(r)
\left[
\frac{3}{2\lambda}
+\frac{9(\alpha-2\beta)}
       {4\alpha\lambda A(r)}
\left(
\lambda-2+\frac{3r_s}{r}+m_2^2r^2
\right)
+\frac{9(\alpha-2\beta)}
       {2\alpha\lambda r}
\,\mathcal I(r)
\right],
\label{eq:app-q-function}
\end{align}
where
\begin{align}
\mathcal I'(r)=\frac{1}{A(r)}.
\label{eq:app-I-definition}
\end{align}
The transformed equations are
\begin{align}
-\partial_t^2\bm\chi
+\partial_{r_*}^2\bm\chi
-A(r)\bm V(r)\bm\chi
=0,
\end{align}
where
\begin{align}
\bm V
=
\bm S^{-1}
\left[
\widehat{\bm M}\bm S
-A'\bm S'
-A\bm S''
-A\widehat{\bm C}\bm S'
\right].
\end{align}
The determinant of the transformation is
\begin{align}
\det\bm S=\frac{A(r)}{r^2},
\end{align}
and hence this particular transformation is singular at a Killing
horizon where $A(r)=0$.

\section{\texorpdfstring{Coefficients $p_i$}
{Coefficients pᵢ}}
\label{app:coeffpi}

Let us list the coefficients used in Sec.~\ref{sec8102}.

Introducing $u=z-1$, we have
\begin{align}
&
p_2(z) = (u+1)
\left[ 3u^2+r_{\mathrm{H}}^2\left(u^2-u+1\right)
\right]^2  \,,
\nn
\\
& p_1(z)= 3u\left[2+\left(r_{\mathrm{H}}^2+3\right)u\right]
\left[
3u^2+r_{\mathrm{H}}^2\left(u^2-u+1\right)
\right]\,,
\nn
\\
& p_0(z)=
\frac{
\left[ r_{\mathrm{H}}^{2}\left(u^{2}-u+1\right)+3u^{2}
\right]}{u^{2}\left[
\left(r_{\mathrm{H}}^{2}+3\right)u^{3}-2r_{\mathrm{H}}^{2}\right]^2}
\Big[
27u^{9}
+27r_{\mathrm{H}}^{2}u^{5}\left(u^{4}-8u-8\right)
\nonumber
\\
&
\qquad
+9r_{\mathrm{H}}^{4}u^{2}
\left(
u^{7}-16u^{4}-8u^{3}-20u-8
\right)
+r_{\mathrm{H}}^{6}
\left(
u^{9}-24u^{6}-60u^{3}-8
\right)
\Big].
\end{align}


\end{document}